\documentclass[11pt]{article}

\usepackage[T1]{fontenc}
\usepackage{amsmath,amssymb,amsthm}
\usepackage{bm}
\usepackage{booktabs}
\usepackage{longtable}
\usepackage{xcolor}
\usepackage[margin=1in]{geometry}
\usepackage[round,authoryear]{natbib}
\usepackage{url}
\definecolor{linkblue}{rgb}{0.0,0.20,0.70}
\makeatletter\@ifundefined{nohyperref}{%
\usepackage[colorlinks=true,citecolor=linkblue,linkcolor=linkblue,urlcolor=linkblue]{hyperref}}{}\makeatother%

\newcommand{\E}{\mathrm{E}}
\newcommand{\Var}{\mathrm{Var}}
\newcommand{\Cov}{\mathrm{Cov}}
\newcommand{\Cor}{\mathrm{Cor}}
\newcommand{\SE}{\mathrm{SE}}
\newcommand{\SD}{\mathrm{SD}}

\renewcommand{\P}{\mathbb{P}}
\newcommand{\R}{\mathbb{R}}

\newcommand{\ind}{\mathbf{1}}

\newcommand{\convd}{\overset{d}{\to}}
\newcommand{\hmu}{\hat{\mu}}
\newcommand{\hsig}{\hat{\sigma}}

\theoremstyle{plain}
\newtheorem{theorem}{Theorem}
\newtheorem{lemma}{Lemma}
\newtheorem{proposition}{Proposition}
\newtheorem{corollary}{Corollary}
\newtheorem*{verification}{Numerical verification}

\theoremstyle{definition}
\newtheorem{remark}{Remark}

 \usepackage{graphicx}
\usepackage{caption}
\DeclareCaptionLabelFormat{web}{#2}%
\usepackage{lmodern}
\usepackage{setspace}%
\usepackage{pdflscape}
\usepackage{array}
\usepackage{placeins}
\usepackage{afterpage}%
\usepackage{tocloft}%
\hypersetup{bookmarksdepth=2}%
\newcommand{\alttext}[1]{}%

\newcommand{\cmu}{C_\mu(n)}
\newcommand{\csd}{C_\sigma(n)}
\newcommand{\kmu}{\kappa_\mu(n)}
\newcommand{\ksd}{\kappa_\sigma(n)}
\newcommand{\bS}{b_S(n)}
\newcommand{\wmu}{\bm w_\mu}
\newcommand{\wsig}{\bm w_\sigma}
\newcommand{\bX}{\bm X}
\newcommand{\bZ}{\bm Z}
\newcommand{\balpha}{\bm\alpha}
\newcommand{\bB}{\bm B}
\newcommand{\bSigma}{\bm\Sigma}
\newcommand{\code}[1]{\texttt{#1}}
\providecommand{\alttext}[1]{\par\noindent{\small Alt text: #1}}

\usepackage{refcount}
\makeatletter
\newcommand{\webnum}[1]{\begingroup\let~\relax\edef\web@ref{\getrefnumber{#1}}\expandafter\web@strip\web@ref~~\@nil}
\def\web@strip#1~#2~#3\@nil{\endgroup\if\relax\detokenize{#2}\relax#1\else#2\fi}
\makeatother
\usepackage{environ}%
\NewEnviron{sidewaystable}{%
  \edef\papersidewaysbody{\noexpand\afterpage{\noexpand\begin{landscape}\noexpand\begin{table}[p]\noexpand\vspace*{-20pt}\unexpanded\expandafter{\BODY}\noexpand\end{table}\noexpand\end{landscape}}}\papersidewaysbody}

\makeatletter
\let\densenormalsize\normalsize
\newcommand{\readingnormalsize}{\@setfontsize\normalsize\@xiipt{14.5}%
  \abovedisplayskip 12\p@ \@plus3\p@ \@minus7\p@ \abovedisplayshortskip \z@ \@plus3\p@
  \belowdisplayshortskip 6.5\p@ \@plus3.5\p@ \@minus3\p@ \belowdisplayskip \abovedisplayskip
  \let\@listi\@listI}
\newcommand{\readinglayout}{\let\normalsize\readingnormalsize\setstretch{1.8}\normalsize}
\newcommand{\denselayout}{\let\normalsize\densenormalsize\setstretch{1}\normalsize}
\makeatother

\begin{document}
\addtocontents{toc}{\protect\setcounter{tocdepth}{-1}}
\addtocontents{lot}{\protect\setcounter{lotdepth}{0}}
\addtocontents{lof}{\protect\setcounter{lofdepth}{0}}
\settowidth{\cftsecnumwidth}{\bfseries Supplementary A\quad}
\settowidth{\cftsubsecnumwidth}{Supplementary A.9\quad}
\settowidth{\cfttabnumwidth}{Supplementary Table 99\quad}
\settowidth{\cftfignumwidth}{Supplementary Figure 9\quad}

\thispagestyle{plain}
\vspace*{1.6em}
\begin{center}
{\LARGE Precision of the imputed mean and standard deviation from the five-number summary\par}
\vspace{1.1em}
{\large Zheyang Wu$^{1}$, Jiandong Shi$^{2}$, and Tiejun Tong$^{3}$\par}
\vspace{0.8em}
{\small
$^{1}$Department of Mathematical Sciences, Worcester Polytechnic Institute, Worcester, Massachusetts, U.S.A.\\[2pt]
$^{2}$Department of Statistics and Data Science, Guangdong Provincial Key Laboratory of Interdisciplinary Research and Application for Data Science, Beijing Normal-Hong Kong Baptist University, Zhuhai, China\\[2pt]
$^{3}$Department of Mathematics, Hong Kong Baptist University, Hong Kong, China\\[4pt]
Corresponding author: Zheyang Wu, \texttt{zheyangwu@wpi.edu}\par}
\end{center}

\vspace{2.2em}
\renewenvironment{abstract}{\begin{center}\bfseries Abstract\end{center}\vspace{-0.4em}\setstretch{1.8}\normalsize\ignorespaces}{\par\denselayout}
\begin{abstract}
\noindent
Meta-analyses often pool studies that report a median with quartiles or extremes rather than
the sample mean and standard deviation (SD).
The mean and SD estimated from these summaries are called the imputed mean and SD.
They are less precise than their sample counterparts, and this difference matters in
meta-analysis.
We calculate the exact standard deviation of the imputed mean and SD under normality for the
best linear unbiased estimator and some widely used estimators with closed-form weights.
We tabulate two factors for each imputed estimator: the standard deviation factor (SDF), its
exact standard deviation divided by the population SD, and the inflation factor, its exact
standard deviation divided by that of its sample counterpart.
We also derive their asymptotic limits as the sample size tends to infinity.
When the three quartiles are reported, with or without the extremes, the limiting inflation
is 7.8\% for the imputed mean and 65.0\% for the imputed SD.
When only the median and the extremes are reported, it is 25.3\% for the imputed
mean and infinite for the imputed SD.
The approximate calculations of recent studies lead to relative errors of up to
23.8\% in the SDF of the imputed SD.
Two real-data meta-analyses illustrate that accounting for the inflation can change the
estimated heterogeneity and the inference. 
We provide an R package, \texttt{meta5number}, for the related computations.
\end{abstract}

\vspace{1.2em}
 
\newpage%
\readinglayout

\let\origparagraph\paragraph
\renewcommand{\paragraph}[1]{\origparagraph{#1.}}

\newcommand{\GScholarTotal}{28,000}

\section{Introduction}
\label{sec:intro}

A meta-analysis of a continuous outcome often requires the study-specific sample mean and
standard deviation (SD), but many studies do not report these statistics.
In particular, studies with small sample sizes may report the median together with the
quartiles, the minimum and maximum, or both.
These values constitute the five-number summary or a subset of it.
To conduct meta-analysis, it is a common practice to impute the mean and SD from the five-number
summary to replace the missing sample mean and SD.
This practice was first introduced by \citet*{hozo2005estimating}.
\citet{wan2014estimating}, \citet{luo2018optimally}, and \citet{shi2020optimally} subsequently
developed estimators optimized under normality.
For brevity, we refer to these optimized estimators collectively as the Wan--Luo--Shi estimators.
The Cochrane Handbook presents the formulas of \citet{wan2014estimating} for imputing a missing
mean and SD from the quartiles \citep*{higgins2024choosing}.
As one indication of the influence of this line of work, the four papers have collectively
received more than \GScholarTotal{} citations on Google Scholar as of December 2026.

Following \citet{mcgrath2023standard}, we denote the estimators of the population mean $\mu$
and SD $\sigma$ from the five-number summary as the \emph{imputed mean} $\hat\mu$ and
\emph{imputed SD} $\hat\sigma$, respectively.
These terms distinguish them from the sample mean $\bar X$ and sample SD $S$, which are computed
from all $n$ observations.
New developments on $\hat\mu$ and $\hat\sigma$ have also been made in recent years.
Among them, \citet{balakrishnan2022unified} and \citet*{yang2022generalized} proposed the best
linear unbiased estimator (BLUE), a classical type of estimator that goes back to
\citet{lloyd1952least}.
Other studies have proposed estimators of $\mu$ and $\sigma$ under non-normal
distributions, including \citet{mcgrath2020estimating} and \citet{shi2020estimating}.

Despite these developments, the precision of $\hat\mu$ and $\hat\sigma$ remains insufficiently
studied, even under normality.
In practice, $\hat\mu$ and $\hat\sigma$ often enter the meta-analysis as if they were $\bar X$ and $S$.
Specifically, since the standard deviation of $\bar X$ is $\sigma/\sqrt n$, this value has been
used as the ``naive'' standard deviation of $\hat\mu$.
Throughout the paper, we define the standard error (SE) of an estimator as its estimated
standard deviation, obtained by replacing $\sigma$ with $\hat\sigma$.
Thus, the naive SE of $\hat\mu$ is given as $\hat\sigma/\sqrt n$.
However, $\bar X$ and $\hat\mu$ are different estimators and generally have different precisions.
The same issue arises when the standard deviation of $S$ is used as the naive standard
deviation of $\hat\sigma$.
These naive SEs can understate the uncertainty, reducing the coverage of the pooled confidence
interval (CI) and distorting the estimate of the between-study heterogeneity \citep{mcgrath2023standard}.

The issue has been partially addressed through approximate variance calculations for
$\hat\mu$ and $\hat\sigma$ \citep{balakrishnan2022unified, yang2022generalized}, but three
important gaps remain.
First, some widely used statistical software still uses the naive values.
In the R package \texttt{metamedian} (version 1.2.2), the Wan--Luo--Shi estimators are assigned the
naive SE $\hat\sigma/\sqrt n$ \citep[Table 1]{mcgrath2024metamedian}.
The R package \texttt{metafor} \citep[version 5.2-1]{viechtbauer2010conducting} also computes the sampling
variances as if $\hat\mu$ and $\hat\sigma$ were the sample mean and SD.
Second, the current calculations of the variances of $\hat\mu$ and $\hat\sigma$ are based on
approximations of the moments of order statistics.
In particular, the covariances of order statistics have been approximated using the large-sample
covariances of the sample quantiles \citep{luo2018optimally}, the Taylor expansions
\citep{david1954statistical, yang2022generalized}, and the functions fitted to simulated
values \citep{balakrishnan2022unified}.
As we will show, these approximations yield relative errors of up to $23.8\%$ in the
calculated standard deviation of $\hat\sigma$, and some errors from the Taylor expansions and
fitted functions do not vanish as $n$ grows.
Third, there is a lack of comprehensive study of the precisions of $\hat\mu$ and $\hat\sigma$,
especially their ``inflation'', the relative increase of their standard deviations over
those of $\bar X$ and $S$.
For example, the asymptotic limits of the inflation, which characterize the limiting impact of
using the naive values, have not been rigorously studied.

The main contribution of this study lies in filling the above gaps.
As a first step, we clarify the practically important relationships among the estimators.
By completing the result of \citet{balakrishnan2022unified}, we show that the
exact-optimal version of the Wan--Luo--Shi estimators, whose weights are computed from the
exact moments of order statistics, coincides with the BLUE.
The shortcut version of these estimators, with closed-form approximate weights for practical
convenience, differs very little from the BLUE, both as estimators and in terms of their
inflation.

We then measure the precisions of $\hat\mu$ and $\hat\sigma$ using two factors: the
\emph{standard deviation factor} (SDF), defined as the standard deviation of each estimator
divided by the population SD, and the \emph{inflation factor}, defined as the true standard
deviation divided by the corresponding naive value.
To address the first gap, we provide these factors for practical use as tabulated values,
through the R package \texttt{meta5number} \citep*{wu2026fivenummeta}, and as shortcut formulas.
To address the second gap, we compute the factors exactly and quantify the errors of the
approximation methods.
To address the third gap, we determine the exact magnitude of the inflations across the
scenarios, and rigorously study their asymptotic limits for both the BLUE and the Wan--Luo--Shi
shortcut estimators.
These tools and analyses extend beyond the five-number summary: they cover the BLUE based on any
specific set of sample quantiles under any quantile definition, including the types implemented
in R's \code{quantile()} function.

The rest of the paper is organized as follows.
Section~\ref{sec:setup} specifies the reporting scenarios and reviews the estimators of $\mu$ and $\sigma$ in detail.
Section~\ref{sec:computation} defines the SDFs and inflation factors, explains their exact
computation, and gives their asymptotic limits.
Section~\ref{sec:numerical} presents the numerical results and practical tools.
Section~\ref{sec:illustration} illustrates the practical impact of using the naive values in
two real meta-analyses.
Section~\ref{sec:discussion} concludes the paper with a discussion.
The Supplementary Material contains the proofs, full tables, and further details.

\section{The imputed mean and SD from the five-number summary}
\label{sec:setup}

This section sets up the problem and introduces the estimators studied in the paper.
Section~\ref{sec:model} specifies the normal model and the data-reporting scenarios,
Section~\ref{sec:estimators} reviews the Wan--Luo--Shi estimators and the BLUE, and
Section~\ref{sec:equivalence} shows that the exact-optimal version of the Wan--Luo--Shi
estimators coincides with the BLUE.

\subsection{The reported summaries}
\label{sec:model}

We consider the problem of estimating the population mean and SD based on the reported
five-number summary, or a subset of it, under the normal model.
Let $X_1,\ldots,X_n$ be independent $N(\mu,\sigma^2)$ observations, where
$\mu\in\R$ and $\sigma>0$, and let $X_{(1)}\le\cdots\le X_{(n)}$ be their order statistics.
Following \citet{wan2014estimating}, we let $n=4Q+1$ with integer $Q\ge1$, so that each
quartile is a single order statistic.
The minimum $a$, the first quartile $q_1$, the median $q_2$, the third quartile $q_3$, and the
maximum $b$ of the sample can then be written as
\begin{equation}\label{eq:fivenumbers}
(a,q_1,q_2,q_3,b)
  = (X_{(1)},X_{(Q+1)},X_{(2Q+1)},X_{(3Q+1)},X_{(n)}).
\end{equation}
We mainly consider the following three data-reporting scenarios:
\begin{equation}\label{eq:scenarios123}
S_1:\bX=(a,q_2,b)', \quad
S_2:\bX=(q_1,q_2,q_3)', \quad
S_3:\bX=(a,q_1,q_2,q_3,b)'.
\end{equation}

Note that sample quantiles can be defined in various ways.
Equation~\eqref{eq:fivenumbers} corresponds to type 7, the default definition used by R's
\code{quantile()} function and one of the nine definitions by \citet{hyndman1996sample}.
We refer to the reporting scheme in \eqref{eq:fivenumbers} as exact-rank reporting.
Under other definitions, or for sample sizes not covered by \eqref{eq:fivenumbers}, each
sample quantile can be expressed as a fixed linear combination,
$(1-\gamma)X_{(r)}+\gamma X_{(r+1)}$, of two neighboring order statistics, where $r$ and
$\gamma$ are determined by the sample size, quantile level, and the definition.
Our computing methods, implemented in the R package \texttt{meta5number}, enable exact
computation under any of these definitions and for every sample size.
For simplicity, we present the theoretical results, tables, and figures using the
definition given in \eqref{eq:fivenumbers}.

\subsection{The Wan--Luo--Shi estimators and the BLUE}
\label{sec:estimators} 

We focus on the linear estimators of $\mu$ and $\sigma$, each defined as
a fixed linear combination of the reported values in $\bX$:
\begin{equation}\label{eq:linear}
\hmu=\wmu'\bX,\qquad \hsig=\wsig'\bX,\qquad
\wmu'\ind=1,\qquad \wsig'\ind=0,
\end{equation}
where $\ind$ is the $k$-dimensional vector of ones and $k$ is the length of $\bX$: $k=3$,
$3$, and $5$ under $S_1$, $S_2$, and $S_3$, respectively.
Estimators of this form are also known as $L$-estimators, i.e., linear combinations of order
statistics \citep[Chapter 8]{serfling1980lestimates}.
The weight vectors $\wmu$ and $\wsig$ depend on $n$ and the reporting scenario, but not on
$\bX$.
The constraint $\wmu'\ind=1$ ensures that adding a constant $c$ to every observation adds $c$
to $\hmu$, while $\wsig'\ind=0$ ensures that such a shift leaves $\hsig$ unchanged.
These are natural equivariance requirements for the two estimators.

Let $Z_i=(X_i-\mu)/\sigma$, $i=1,\ldots,n$, be the standardized observations, which are
independent standard normal random variables.
Also let $Z_{(r)}$ be their $r$th order statistic, and let $\bZ=(\bX-\mu\ind)/\sigma$ be the
reported vector corresponding to \eqref{eq:scenarios123}.
Define the vector of expected values and the variance-covariance matrix of $\bZ$ as
\begin{equation}\label{eq:alphaB} 
\balpha=\E\bZ,\qquad \bB=\Cov(\bZ).
\end{equation}
Both depend only on $n$ and the reporting scenario, but not on $\mu$ and $\sigma$.
In the following, we review the optimized estimators that have been widely used.

\paragraph{The Wan--Luo--Shi estimators}
We summarize in Table~\ref{tab:T1} two versions of six estimators for $\mu$ and $\sigma$
under the three scenarios, proposed by \citet{wan2014estimating}, \citet{luo2018optimally},
and \citet{shi2020optimally}.
Specifically, \citet{wan2014estimating} estimated $\sigma$ by dividing the range $b-a$ by
$\xi(n)$ under $S_1$ and the interquartile range $q_3-q_1$ by $\eta(n)$ under $S_2$, where
\begin{equation}\label{eq:divisors}
\xi(n)=2\,\E Z_{(n)},\qquad \eta(n)=2\,\E Z_{(3Q+1)}
\end{equation}
are the expected range and expected interquartile range of $Z_1,\ldots,Z_n$
\citep[equations (7) and (15)]{wan2014estimating}.
The factor of 2 arises because $\E Z_{(1)}=-\E Z_{(n)}$ and $\E Z_{(Q+1)}=-\E Z_{(3Q+1)}$, by
the symmetry of the normal distribution.
\citet{luo2018optimally} estimated $\mu$ by a weighted combination of the mid-range
$(a+b)/2$, the median $q_2$, and the mid-quartile range $(q_1+q_3)/2$ reported under all
three scenarios, with the weights that minimize the respective variance.
\citet{shi2020optimally} estimated $\sigma$ under $S_3$ by a weighted combination of the two
estimators of Wan et al.\ with the weight minimizing the variance.
We refer to these six estimators as the \emph{exact-optimal version} of the Wan--Luo--Shi
estimators.
They can be written in the form \eqref{eq:linear}, with the weight vectors $\wmu$ and
$\wsig$ obtained exactly by their optimization procedures as functions of $\balpha$ and
$\bB$ in \eqref{eq:alphaB}.

For the practitioner's convenience, \citet{wan2014estimating}, \citet{luo2018optimally}, and
\citet{shi2020optimally} proposed a \emph{shortcut version} of the weights with simple
formulas in $n$.
These are listed in the shortcut version column in Table~\ref{tab:T1}.
\citeauthor{shi2020optimally} used the term ``shortcut'', whereas
\citeauthor{luo2018optimally} called theirs ``approximation formulas''.
In particular, $\xi(n)$ and $\eta(n)$ in \eqref{eq:divisors}
are replaced by $\xi_B(n)$ and $\eta_B(n)$ \citep[equations (9) and (16)]{wan2014estimating},
based on the approximation of \citet{blom1958statistical}.
These shortcut estimators are very close to the exact-optimal ones, both as estimators, as
demonstrated by these authors, and in terms of their standard deviations, as demonstrated
by our asymptotic and numerical studies in Sections~\ref{sec:limits} and \ref{sec:audit}.
  
\begin{sidewaystable}\centering\small%
\caption{The Wan--Luo--Shi estimators of $\mu$ and $\sigma$ in two versions: the
exact-optimal version, with the weights of their optimization, and the shortcut version,
with closed-form formulas in $n$ for practical convenience.
The equation numbers are those of \citet{luo2018optimally}, \citet{wan2014estimating},
and \citet{shi2020optimally}.
For clarity, we use $\xi=\xi(n)$ and $\eta=\eta(n)$ in \eqref{eq:divisors} for the
exact-optimal version, and $\xi=\xi_B(n)$ and $\eta=\eta_B(n)$, from the approximation of
\citet{blom1958statistical}, for the shortcut version.}
\label{tab:T1}
\renewcommand{\arraystretch}{2.4}
\begin{tabular}{@{}llllll@{}}
\toprule
 & & \multicolumn{2}{l}{Exact-optimal version (BLUE)} & \multicolumn{2}{l}{Shortcut version} \\
\cmidrule(lr){3-4}\cmidrule(l){5-6}
Scenario & Estimator & formula & source & formula & source \\
\midrule
$S_1$ & $\hmu=w\,\dfrac{a+b}{2}+(1-w)\,q_2$ & $w=w_{\rm opt}$ & Luo (5) & $w=\dfrac{4}{4+n^{0.75}}$ & Luo (7) \\
 & $\hsig=\dfrac{b-a}{\xi}$ & $\xi=\xi(n)=2\,\E Z_{(n)}$ & Wan (7) & $\xi=\xi_B(n)=2\Phi^{-1}\!\left(\dfrac{n-0.375}{n+0.25}\right)$ & Wan (9) \\
\addlinespace
$S_2$ & $\hmu=w\,\dfrac{q_1+q_3}{2}+(1-w)\,q_2$ & $w=w_{\rm opt}$ & Luo (9) & $w=0.7+\dfrac{0.39}{n}$ & Luo (11) \\
 & $\hsig=\dfrac{q_3-q_1}{\eta}$ & $\eta=\eta(n)=2\,\E Z_{(3Q+1)}$ & Wan (15) & $\eta=\eta_B(n)=2\Phi^{-1}\!\left(\dfrac{0.75n-0.125}{n+0.25}\right)$ & Wan (16) \\
\addlinespace
$S_3$ & $\hmu=w_1\,\dfrac{a+b}{2}+w_2\,\dfrac{q_1+q_3}{2}+(1-w_1-w_2)\,q_2$ & $(w_1,w_2)=(w_{1,\rm opt},w_{2,\rm opt})$ & Luo (13) & $w_1=\dfrac{2.2}{2.2+n^{0.75}}$,\quad $w_2=0.7-\dfrac{0.72}{n^{0.55}}$ & Luo (15) \\
 & $\hsig=w\,\dfrac{b-a}{\xi}+(1-w)\,\dfrac{q_3-q_1}{\eta}$ & $w=w_{\rm opt}$,\quad $\xi$, $\eta$ as above & Shi (6) & $w=\dfrac{1}{1+0.07n^{0.6}}$,\quad $\xi$, $\eta$ as above & Shi (10) \\
\bottomrule
\end{tabular}
 \par\bigskip
\begin{minipage}{\linewidth}\small
\renewcommand{\arraystretch}{1.2}%
The exact-optimal weights in each scenario:
\begin{align*}
S_1,\ \hmu:&\quad
 w_{\rm opt}=\frac{4\Var(q_2)-2\Cov(a+b,q_2)}
 {\Var(a+b)+4\Var(q_2)-4\Cov(a+b,q_2)}
 &&\text{Luo (5), (17)}\\[4pt]
S_2,\ \hmu:&\quad
 w_{\rm opt}=\frac{4\Var(q_2)-2\Cov(q_1+q_3,q_2)}
 {\Var(q_1+q_3)+4\Var(q_2)-4\Cov(q_1+q_3,q_2)}
 &&\text{Luo (9)}\\[4pt]
S_3,\ \hmu:&\quad
 \begin{pmatrix}w_{1,\rm opt}\\ w_{2,\rm opt}\end{pmatrix}
 =\begin{pmatrix}A+4C-4E&4C+D-2E-2F\\ 4C+D-2E-2F&B+4C-4F\end{pmatrix}^{-1}
 \begin{pmatrix}4C-2E\\ 4C-2F\end{pmatrix}
 &&\text{Luo (13)}\\[4pt]
S_3,\ \hsig:&\quad
 w_{\rm opt}=\frac{\Var(q_3-q_1)/\eta^2-\Cov(b-a,q_3-q_1)/(\xi\eta)}
 {\Var(b-a)/\xi^2+\Var(q_3-q_1)/\eta^2-2\Cov(b-a,q_3-q_1)/(\xi\eta)}
 &&\text{Shi (6)}
\end{align*}
In Luo (13), $A=\Var(a+b)$, $B=\Var(q_1+q_3)$, $C=\Var(q_2)$,
$D=\Cov(a+b,q_1+q_3)$, $E=\Cov(a+b,q_2)$ and $F=\Cov(q_1+q_3,q_2)$.
\end{minipage}

\end{sidewaystable}

\paragraph{The BLUE}
The BLUEs of $\mu$ and $\sigma$ are the estimators with the smallest variance among the
linear estimators in \eqref{eq:linear} that are unbiased for every $(\mu,\sigma)$.
They are the least-squares estimators of \citet{lloyd1952least} applied to the reported
order statistics, and \citet{balakrishnan2022unified} and \citet{yang2022generalized}
developed them again in the context of meta-analysis.
Because $\E\bX=\mu\ind+\sigma\balpha$ and $\Cov(\bX)=\sigma^2\bB$, the reported values
follow a linear regression on $\balpha$ with intercept $\mu$, slope $\sigma$, and correlated
errors.
The BLUE is the least-squares fit of this regression that accounts for the correlation \citep[equations (2.3) and (3.1)]{lloyd1952least}.
When the reported quantiles are symmetric, that is, when the reported data include both the
order statistics of ranks $r$ and $n+1-r$, as with the minimum and maximum and with $q_1$ and
$q_3$ in all three scenarios, the BLUE weights take the simple form
\begin{equation}\label{eq:blue-weights}
\wmu^\star=\frac{\bB^{-1}\ind}{\ind'\bB^{-1}\ind},\qquad
\wsig^\star=\frac{\bB^{-1}\balpha}{\balpha'\bB^{-1}\balpha}.
\end{equation}
These are given in equation (5.1) of \citet{lloyd1952least} and Theorem 2.2 of
\citet{balakrishnan2022unified}.
 
\subsection{The exact-optimal versions are the BLUEs}
\label{sec:equivalence}

The Wan--Luo--Shi exact-optimal estimators minimize the variance among the unbiased estimators
of a given form, such as $\hmu=w(a+b)/2+(1-w)q_2$ under $S_1$, rather than among all
linear unbiased estimators. However, they are indeed the BLUEs in all three scenarios.
\citet{balakrishnan2022unified} showed this under $S_1$ and $S_2$ by matching the formulas
(their equations (25), (31), and (32)).
Under $S_3$ they stated it for the imputed SD of \citet{shi2020optimally} by the uniqueness
of the optimal estimator, without giving the formulas, and did not mention the imputed
mean of \citet{luo2018optimally}.
Proposition~\ref{prop:blue-s3} below completes the statement for both estimators under $S_3$.
Its proof, in \ref{app:blue-s3}, shows that the characterizing property of the BLUE leads to the
formulas of \citet{luo2018optimally} and \citet{shi2020optimally}, and \ref{tab:Scoincide}
confirms their equivalence numerically.
Therefore, the standard deviations (and SEs) of the Wan--Luo--Shi exact-optimal estimators
are identical to those of the BLUEs, and those of the shortcut versions are very close, as
will be demonstrated in Section~\ref{sec:audit}.

\begin{proposition}\label{prop:blue-s3}
Let $X_1,\ldots,X_n$ be independent $N(\mu,\sigma^2)$ observations with $\mu\in\R$,
$\sigma>0$, and $n=4Q+1$ with integer $Q\ge1$, reported under $S_3$ at the ranks specified
in \eqref{eq:fivenumbers}.
Then the exact-optimal versions in Table~\ref{tab:T1} of the imputed mean of
\citet{luo2018optimally} and the imputed SD of \citet{shi2020optimally} are the BLUEs, with
weight vectors $\wmu^\star$ and $\wsig^\star$ in \eqref{eq:blue-weights}, respectively.
\end{proposition}

\section{Precision of the imputed mean and SD}
\label{sec:computation}
All the imputed mean and SD estimators in Section~\ref{sec:setup} are linear
combinations of the reported order statistics.
Their variances can therefore be computed in the same way, as quadratic forms involving
the covariance matrix of the reported order statistics.
We define their SDFs and inflation factors, describe the exact computation, and
derive their limits as $n\to\infty$.

\subsection{Standard deviation factors and inflation factors}
\label{sec:identity}

We first define the standard deviation factors (SDFs), denoted $\cmu$ for the imputed mean and $\csd$ for the
imputed SD, to express sampling uncertainty in units of the population SD $\sigma$.
Specifically, since $\Cov(\bX)=\sigma^2\bB$, any linear estimator in \eqref{eq:linear}
satisfies
\begin{equation}\label{eq:identity}
\SD(\hmu)=\cmu\,\sigma,\qquad
\SD(\hsig)=\csd\,\sigma,
\end{equation}
where $\cmu=\sqrt{\wmu'\bB\wmu}$ and $\csd=\sqrt{\wsig'\bB\wsig}$.
For the BLUE in \eqref{eq:blue-weights}, a straightforward derivation gives
\begin{equation}\label{eq:sdf-blue}
C_\mu(n) = \frac{1}{\sqrt{\ind'\bB^{-1}\ind}}, \qquad
C_\sigma(n) = \frac{1}{\sqrt{\balpha'\bB^{-1}\balpha}}.
\end{equation}
The SDFs yield the SEs in practice, such as
$\SE(\hmu)=\widehat{\SD}(\hmu)=\cmu\,\hsig$ for the imputed mean.
When the scenario matters, we write $C_{\mu,j}(n)$ and $C_{\sigma,j}(n)$ for scenario
$S_j$, $j=1,2,3$.

We next define the inflation factors to express the relative uncertainty compared with
the standard deviation of the sample mean $\bar X=n^{-1}\sum_iX_i$ or of the sample SD
$S=\{\sum_i(X_i-\bar X)^2/(n-1)\}^{1/2}$, computed from all $n$ observations.
An inflation factor of $1.2$ indicates a 20\% larger standard deviation than that of the
corresponding full-sample statistic, i.e., a 20\% ``inflation''.
Specifically, the inflation factors of the imputed mean and the imputed SD are defined as
\begin{equation}\label{eq:kmu}
\kmu=\frac{\SD(\hmu)}{\SD(\bar X)}=\cmu\sqrt n,\qquad
\ksd=\frac{\SD(\hsig)}{\SD(S)}=\frac{\csd}{\sqrt{1-\bS^2}}.
\end{equation}
The second equalities above follow from $\SD(\bar X)=\sigma/\sqrt n$ and, under normality,
$\SD(S)=\sigma\sqrt{1-\bS^2}$ (see Lemma~\ref{lem:bS} in \ref{app:lemmas} for details), where $\bS$ denotes
the bias factor of $S$:
\begin{equation}\label{eq:bS}
\E[S]=\bS\,\sigma,\qquad
\bS=\sqrt{\frac{2}{n-1}}\,\frac{\Gamma(n/2)}{\Gamma\{(n-1)/2\}}.
\end{equation}

Since $S$ is biased at finite $n$ but the bias vanishes at large $n$, we also consider two
alternative versions of the inflation factor for $\hsig$: it equals $\bS\,\ksd$ when compared against the unbiased estimator $S/\bS$, and it equals $\csd\sqrt{2n}$ when compared against the
common large-sample approximation $\SD(S)\approx\sigma/\sqrt{2n}$, which is consistent with
\citet[equation (19)]{shi2020optimally} using $\sigma^2/(2n)$ as the leading term of the mean
squared error of $S$.
With $\bS\to1$ and $2n\{1-\bS^2\}\to1$ (Lemma~\ref{lem:bS}), the three versions have the same
limit as $n\to\infty$.

\subsection{Computation}
\label{sec:moments}

The essential computing problem is to calculate the expected values $\balpha$ and the
covariance matrix $\bB$ of the standard normal order statistics in \eqref{eq:alphaB}, which
enter the BLUE imputed mean and SD, as well as the SDFs and inflation factors of every imputed mean and SD, in
\eqref{eq:blue-weights} to \eqref{eq:kmu}.
The computing is nontrivial, and recent studies in meta-analysis have turned to approximations of these moments instead, because the integrals were considered costly \citep{balakrishnan2022unified, yang2022generalized}.
The classical literature provided exact computations of the variances and covariances of normal order statistics, but only in printed tables for $n \le 50$ \citep{teichroew1956tables, tietjen1976variances}.

To address this challenge, a computing engine has been created to calculate $\balpha$ and $\bB$ exactly by computing the defining integrals, which the R package
\code{orderStatMoments} implements for any $n$.
This provides fast and highly accurate computation \citep{wu2026osmoments}.
Section~\ref{sec:audit} demonstrates that the above approximations can change the SDFs substantially.
\ref{sec:supp-moments} provides a detailed review of the computing problem, the approximations, and the tabulated calculations in the literature.
\ref{sec:supp-simulation}, with \ref{fig:FS1}, also provides an extra end-to-end check of our computing, by a simulation of $10^{7}$ samples per sample size, confirming the correctness of the calculations.

\subsection{Asymptotic inflation factors}
\label{sec:limits}

This section studies the limits of the inflation factors as $n\to\infty$.
The limiting behavior characterizes how the extra sampling variation of the imputed mean and SD,
relative to the sample mean and SD, changes as the sample size grows, and,
together with the finite-sample results in Section~\ref{sec:results}, how close the inflation factors are
to their limits at a given $n$.
Theorem~\ref{thm:blue-limits} derives the limits for the BLUE: the inflation factor of $\hat\mu$ has
a finite limit in all scenarios, and the inflation factor of $\hat\sigma$ has a finite limit when the three
quartiles are reported but diverges for the range-based estimator under $S_1$.

To present the asymptotic results, let $\Phi$ and $\phi$ be the distribution function and the density of
$N(0,1)$, $z=\Phi^{-1}(3/4)$ be the upper quartile, $f=\phi(z)$, and $f_0=\phi(0)$.
Also let
\begin{equation}\label{eq:Sigma}
\bSigma=\begin{pmatrix}
3/(16f^2)&1/(8ff_0)&1/(16f^2)\\
1/(8ff_0)&\pi/2&1/(8ff_0)\\
1/(16f^2)&1/(8ff_0)&3/(16f^2)
\end{pmatrix}
\end{equation}
be the limit of $n$ times the covariance matrix of the three standardized quartiles,
$n\Cov\{(Z_{(Q+1)},\allowbreak Z_{(2Q+1)},\allowbreak Z_{(3Q+1)})'\}$, and
\begin{equation}\label{eq:vh-main}
v=\frac{1}{\ind'\bSigma^{-1}\ind}=\frac{1}{8\{f^2+(f_0-f)^2\}},\qquad
h=\frac{1}{16f^2z^2}.
\end{equation}
We write $x_n\asymp y_n$ when $x_n/y_n$ stays between two positive constants for all
sufficiently large $n$, and use $\log$ to denote the natural logarithm.
\newcommand{\thmconsequently}[1]{\makebox[\dimexpr\linewidth-6em\relax][l]{and consequently\quad$\displaystyle #1$}}%
\begin{theorem}\label{thm:blue-limits}
Assume the normal model with $n=4Q+1$, and let $C_{\mu,j}(n)$, $C_{\sigma,j}(n)$,
$\kappa_{\mu,j}(n)$, and $\kappa_{\sigma,j}(n)$ in \eqref{eq:identity} to \eqref{eq:kmu} be
the SDFs and the inflation factors of the BLUE for scenario $S_j$, $j=1,2,3$.

(a) Under $S_1$, as $n\to\infty$, we have
\begin{equation}\label{eq:blue-limits-s1}
\begin{gathered}
n\,C^2_{\mu,1}(n) \to \frac{\pi}{2}, \qquad C^2_{\sigma,1}(n) \asymp (\log n)^{-2},\\
\thmconsequently{\kappa_{\mu,1}(n)\to\sqrt{\pi/2}\approx1.2533,\qquad \kappa_{\sigma,1}(n)\to\infty.}
\end{gathered}
\end{equation}

(b) Under $S_j$, $j=2,3$, as $n\to\infty$, we have
\begin{equation}\label{eq:blue-limits-s23}
\begin{gathered}
n\,C^2_{\mu,j}(n) \to v, \qquad n\,C^2_{\sigma,j}(n) \to h,\\
\thmconsequently{\kappa_{\mu,j}(n)\to\sqrt v\approx1.0780,\qquad
\kappa_{\sigma,j}(n)\to\sqrt{2h}\approx1.6495.}
\end{gathered}
\end{equation}
\end{theorem}
\medskip%

Theorem~\ref{thm:blue-limits} shows that the extra sampling variation of the BLUE imputed
mean $\hat{\mu}$ and SD $\hat{\sigma}$, relative to the sample mean $\bar{X}$ and SD $S$, does not disappear as the sample
size grows.
The inflation factors converge to the constants in \eqref{eq:blue-limits-s1} and \eqref{eq:blue-limits-s23}, all strictly greater than one, or diverge,
although the standard deviations themselves still shrink to zero.
Under $S_1$, the inflation factor for $\hat{\mu}$ tends to $\sqrt{\pi/2}$, the limiting ratio of the standard deviation of the sample median to that of $\bar{X}$. This is because the precision (the reciprocal
of the variance) contributed by the two extremes is of order $\log n$, compared with order $n$
from the median.
At the same time, $\hat{\sigma}$ is based on the range, with $C_{\sigma,1}(n)\asymp(\log n)^{-1}$
against the standard deviation of $S$ close to $\sigma/\sqrt{2n}$, so the inflation factor grows
without bound.
The limits under $S_2$ and $S_3$ are equal for a similar reason: the quartiles, with precision
of order $n$, dominate the minimum and maximum, whose precision is of order $\log n$ for
$\hat\mu$ and $(\log n)^2$ for $\hat\sigma$ (for details, see equation~\eqref{eq:extreme-orders} in
\ref{sec:supp-blue-proof}). Lastly, the finite-$n$ computation in \ref{tab:Swext} confirms that the weight of the two extremes in $\hat{\mu}$
decreases toward zero as $n$ increases.

Corollary~\ref{cor:more-quantiles} in \ref{app:blue-limits} extends
Theorem~\ref{thm:blue-limits} to scenarios that report additional quantiles: the limits follow the same expressions except that $\bSigma$ becomes the limiting covariance matrix
of the reported quantiles. For example, when the 10th
and 90th percentiles are included for estimation, the limits of $\kappa_\mu(n)$ and $\kappa_\sigma(n)$ are approximately
$1.0322$ and $1.2036$, respectively, with or without the minimum and the maximum included.

The Wan--Luo--Shi shortcut estimators of $\mu$ and $\sigma$ have limits that are identical to
those of the BLUE or very close to them (formally, Proposition~\ref{prop:limits} in \ref{app:limits}).
For the imputed mean under $S_1$ and for the imputed SD, the shortcut versions reach exactly the same
limits as the BLUE.
Under $S_2$ and $S_3$ the inflation factor of the shortcut imputed mean tends to $\sqrt{\tilde v}$ instead of
$\sqrt v$, where $\tilde v$ is the counterpart of $v$ for the limiting shortcut weights
and $\tilde v - v$ is only $8.7 \times 10^{-7}$, so for large $n$ the shortcut
imputed mean is as precise as the BLUE for practical purposes.

Theorem~\ref{thm:blue-limits} and Corollary~\ref{cor:more-quantiles} are proved in
\ref{sec:supp-blue-proof} and Proposition~\ref{prop:limits} in \ref{sec:supp-shortcut-proof},
from the lemmas stated in \ref{app:lemmas} and proved in \ref{sec:supp-lemmas}.
Remarks~\ref{rem:limits-literature} and \ref{rem:prop-interp-v} in \ref{app:limits} relate
the limits to the literature and interpret $v$, and Remark~\ref{rem:sdf-versions} compares the SDFs of the two versions at finite $n$.

\section{Numerical results and practical tools}
\label{sec:numerical}

We first present and interpret the SDFs and the inflation factors of the BLUE over a grid of sample sizes, based on the exact calculation in Section~\ref{sec:computation}.
We then assess how the SDFs change under the covariance approximations and under the
shortcut weights: the approximations lead to relative errors of up to $23.8\%$ in the
SDF of $\hat\sigma$, whereas the shortcut weights have little effect.
Finally, we provide shortcut formulas and software for practical use.

\subsection{Finite-sample results and their interpretation}
\label{sec:results}\label{sec:mean}\label{sec:sd}\label{sec:sdfactor}

\begin{figure}[htbp]\centering
\includegraphics[width=\textwidth]{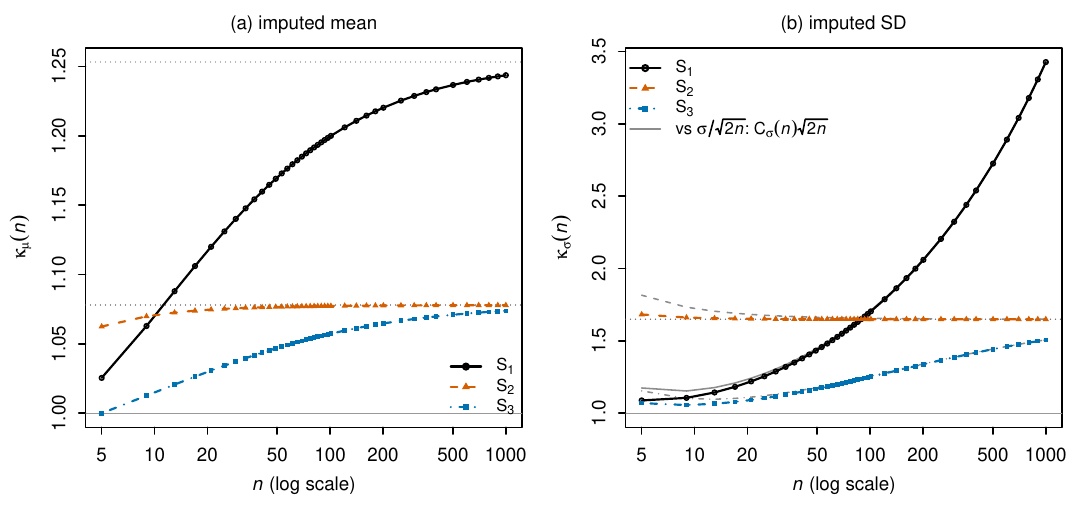}
\caption{Inflation factors of the BLUE on the 40-point grid from $n=5$ to
$n=1{,}001$.
Panel (a) shows $\kmu$ and panel (b) shows $\ksd$, with one curve per scenario.
The horizontal reference line is at 1.
Dotted lines give the finite limits in Theorem~\ref{thm:blue-limits}.
The gray curves in panel (b) use $\sigma/\sqrt{2n}$ in place of $\SD(S)$, giving the
large-sample version $\csd\sqrt{2n}$ in Section~\ref{sec:identity}.}
\label{fig:F1}
\alttext{Line plots of the inflation factors against the sample size. In panel (a), all three curves rise with the sample size and level off: the curve of $S_1$ rises the most, to $1.2437$ at $n=1{,}001$, the curve of $S_2$ is nearly flat, and the curve of $S_3$ starts at 1 and stays the lowest. In panel (b), the curve of $S_1$ keeps rising, to $3.4266$ at $n=1{,}001$, the curve of $S_2$ stays near $1.6496$, and the curve of $S_3$ rises slowly to $1.5070$.}
\end{figure}

The grid consists of $40$ sample sizes of the form $n=4Q+1$: the initial
$25$ values up to $n=101$ with $Q=1,\ldots,25$, followed by
$15$ larger values at $n=$ 121, 141, 161, 181, 201, 253, 301, 353, 401, 501, 601, 701, 801, 901, and 1{,}001.
The results quantify the extra sampling variation of the imputed mean and SD relative to the
sample mean and SD, and we discuss the patterns and their interpretations across the scenarios.
Table~\ref{tab:T2} gives the inflation factors at selected sample sizes,
and Figure~\ref{fig:F1} displays them over the whole grid.
The inflation factors exhibit different patterns for $\hat\mu$ and $\hat\sigma$ and across
the scenarios.

\begin{table}[htbp]\centering
\caption{Inflation factors of the BLUE at selected $n$ values.
The inflation factors $\kmu$ of $\hat\mu$ and $\ksd$ of $\hat\sigma$ are defined in \eqref{eq:kmu}.
The limit row is Theorem~\ref{thm:blue-limits} ($\ksd$ has no finite limit under $S_1$).}
\label{tab:T2}
\begin{tabular}{r ccc c ccc}
\toprule
$n$ & \multicolumn{3}{c}{$\kappa_\mu(n)$, the imputed mean} &  & \multicolumn{3}{c}{$\kappa_\sigma(n)$, the imputed SD} \\
\cmidrule(lr){2-4}\cmidrule(lr){6-8}
 & $S_1$ & $S_2$ & $S_3$ &  & $S_1$ & $S_2$ & $S_3$ \\
\midrule
5 & 1.0255 & 1.0625 & 1.0000 &  & 1.0888 & 1.6828 & 1.0701 \\
13 & 1.0880 & 1.0726 & 1.0207 &  & 1.1438 & 1.6562 & 1.0657 \\
41 & 1.1598 & 1.0764 & 1.0437 &  & 1.3791 & 1.6510 & 1.1495 \\
101 & 1.2000 & 1.0774 & 1.0574 &  & 1.7045 & 1.6501 & 1.2528 \\
401 & 1.2336 & 1.0778 & 1.0698 &  & 2.5392 & 1.6497 & 1.4191 \\
1{,}001 & 1.2437 & 1.0779 & 1.0738 &  & 3.4266 & 1.6496 & 1.5070 \\
\midrule
$\infty$ & 1.2533 & 1.0780 & 1.0780 &  & diverges & 1.6495 & 1.6495 \\
\bottomrule
\end{tabular}
 
\end{table}

For $\hat\mu$, the inflation factors increase monotonically with $n$ toward their limits in
all three scenarios.
Under $S_1$, the inflation factor increases from $1.0255$ at $n=5$ to
$1.2437$ at $n=1{,}001$, indicating that the standard deviation of the imputed mean is
$2.6\%$ to $24.4\%$ larger than that of the sample mean.
Under $S_2$, the inflation factor is nearly constant over the grid, ranging from
$1.0625$ at $n=5$ to $1.0779$ at $n=1{,}001$.
It is larger than the inflation factor under $S_1$ for $n\le9$,
but smaller for $n\ge13$, where reporting the three quartiles yields a
more precise $\hat\mu$ than reporting the median with the minimum and maximum.
Under $S_3$, the inflation factor is uniformly smaller than those under $S_1$ and $S_2$, and its difference
from that under $S_2$ vanishes as $n$ increases.
Hence, the advantage of including the minimum and maximum disappears in large samples.

For $\hat\sigma$, the inflation factors are much larger than those of $\hat\mu$, and they
are more sensitive to the scenario.
Under $S_1$, the inflation factor increases from $1.0888$ at $n=5$ to $3.4266$ at
$n=1{,}001$, indicating that the standard deviation of the imputed SD is $8.9\%$ to
$242.7\%$ larger than that of the sample SD, and it diverges as $n\to\infty$.
Under $S_2$, the inflation factor is again nearly constant, ranging from $1.6828$ at
$n=5$ to $1.6496$ at $n=1{,}001$.
Under $S_3$, the inflation factor is again uniformly smaller than those under $S_1$ and $S_2$.
Although $S_2$ and $S_3$ share the same limit, their finite-sample inflation factors of
$\hat\sigma$ remain clearly different, which has two implications.
First, adding the minimum and maximum is more beneficial for estimating $\sigma$ than for
estimating $\mu$ (\ref{fig:F2} shows the exact differences).
Second, under $S_3$, the limit $1.6495$ is a poor substitute for the finite-sample inflation factor
of $\hat\sigma$, which is $1.5070$ even at $n=1{,}001$.

Note that under $S_3$ with $n=5$, the whole sample is reported.
Hence, the BLUE $\hat\mu$ is the sample mean $\bar X$, and $\kmu=1$ exactly.
In contrast, the inflation factor of $\hat\sigma$ is $1.0701$ rather than one, because $\hat{\sigma}$ is a linear
estimator whereas the sample SD $S$ is not.
This difference is largely due to the bias of $S$: relative to the unbiased estimator $S/b_S(5)$,
with $b_S(5)\approx0.9400$, the inflation factor of the BLUE at $n=5$ is only
$b_S(5)\,\kappa_{\sigma,3}(5)=1.0059$.
The complete results for $S_1$, $S_2$, and $S_3$ are given in \ref{tab:Sgrid-mu} for $\hat{\mu}$ and \ref{tab:Sgrid-sd} for $\hat{\sigma}$, with the three versions of its inflation factor in Section~\ref{sec:identity}.

Adding the 10th and 90th percentiles to the reported data reduces the inflation further: over
the grid, the two percentiles reduce the inflation $\kappa(n)-1$ by $58.8\%$--$61.7\%$ for $\hat\mu$ and by $63.9\%$--$69.6\%$ for $\hat\sigma$,
relative to $S_2$ and $S_3$ (see \ref{sec:extra-quantiles}, with \ref{fig:F4} and \ref{tab:Sextra} for details).
It is therefore beneficial to report these two percentiles whenever feasible.

\subsection{Covariance approximations and shortcut weights}
\label{sec:audit}

We assess numerically how the SDFs change when replacing the exact $\bB$ by its approximations given in earlier papers, or when replacing the BLUE weights by the
Wan--Luo--Shi shortcut weights with $\bB$ still calculated exactly.

\begin{figure}[htbp]\centering
\includegraphics[width=\textwidth]{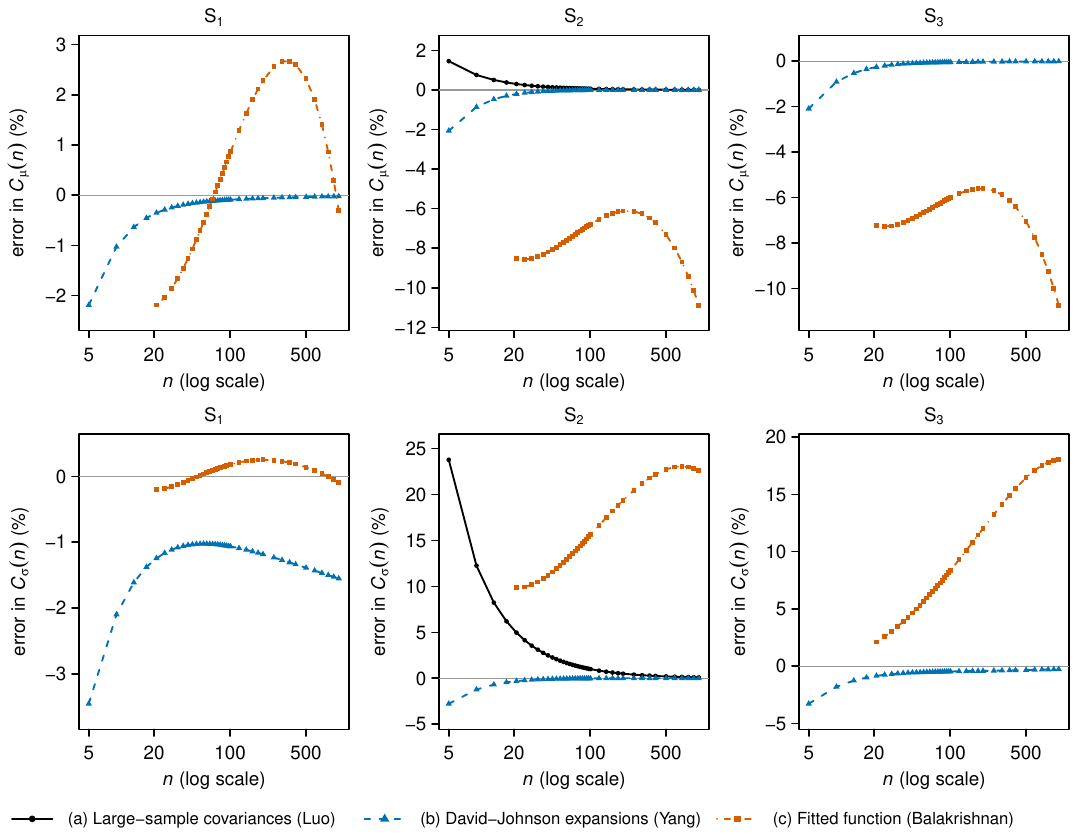}
\caption{Signed error in percent, $\{C_{\rm approx}(n)/C(n)-1\}100\%$, in the SDF $C_\mu(n)$ (top
row) and $C_\sigma(n)$ (bottom row) of the BLUE, caused by each covariance approximation.
Columns give the data-reporting scenarios.
Approximation (a) is for scenario $S_2$ considered by \citet{luo2018optimally}.
Approximation (c) is for $n \geq 21$, the range considered by
\citet{balakrishnan2022unified}.
The zero lines indicate agreement, and the vertical scales differ between panels.
The largest errors in absolute value of Approximations (a), (b), and (c) are $23.8\%$,
$3.5\%$, and $23.1\%$, respectively.}
\label{fig:F3}
\alttext{Six panels of error curves against the sample size, in two rows (the imputed mean above, the imputed SD below) and three columns (scenarios $S_1$, $S_2$, $S_3$). The errors of Approximation (a) shrink toward zero as the sample size grows. The errors of Approximation (b) also shrink toward zero, except for the imputed SD under $S_1$, where they stay below zero. The errors of Approximation (c) are small for the imputed SD under $S_1$ and do not shrink with the sample size under $S_2$ and $S_3$.}
\end{figure}

The covariance approximations change the SDFs substantially.
We consider three approximation methods: (a) the large-sample covariances of \citet[Theorem 2 and equation
(19)]{luo2018optimally}; (b) the David--Johnson expansions as in
\citet[Lemma 3.1]{yang2022generalized}; and (c) the functions fitted by
\citet[equations (43)--(46)]{balakrishnan2022unified} at $n=21,41,\ldots,1001$, with a sign typo 
in their equation (45) corrected to agree with their Figure 7 (\ref{sec:approximation-entries} gives details).
Figure~\ref{fig:F3} shows the
signed error $\{C_{\rm approx}(n)/C(n)-1\}100\%$ of the SDFs of the BLUE over $n$, computed with the approximate $\bB$ and the exact $\balpha$. The errors reach $23.8\%$, $3.5\%$, and
$23.1\%$ in absolute value.

The relative errors of the entries of the approximate $\bB$ reach $19.2\%$, $6.0\%$, and
$59.6\%$, respectively. Some errors of (b) and (c) do not vanish as $n$ grows to
$1{,}001$ (\ref{fig:F-entries} and Supplementary Tables~\webnum{tab:entry-audit} to \webnum{tab:Saudit-bal} give details).
The errors of the SDFs in Figure~\ref{fig:F3} are also tabulated in \ref{tab:factor-audit}, and the
SDFs of the Wan--Luo--Shi shortcut estimators change by nearly the same amounts (see \ref{tab:Saudit-shortcut} for details).
Note that the approximations have much less impact on the point estimators: the BLUEs built from the approximate $\balpha$ and
$\bB$ of (b) and (c), and the shortcut versions, lose at most $0.77\%$ for $\hat\mu$ and $4.0\%$ for $\hat\sigma$ in mean squared error relative to the exact BLUE (\ref{tab:Sinputs} gives details).
Hence, the exact calculation is more critical for obtaining accurate SEs than for the point estimation.

In contrast, the shortcut weights have little effect on the SDFs.
Writing $\tilde C(n)$ for the SDF of the shortcut version and $C(n)$ for that of the BLUE,
$\tilde C_\mu(n)$ exceeds $C_\mu(n)$ by at most $0.014\%$ on the grid of $n$ studied, and
$\{\tilde C_\sigma(n)/C_\sigma(n)-1\}100\%$ ranges from $-1.42\%$ to $+0.44\%$,
with the negative values due to the bias of the shortcut imputed SDs (see \ref{fig:versions},
\ref{tab:Sshortcut-bias}, and Remark~\ref{rem:sdf-versions} in \ref{app:limits} for details).
The comparisons are given in full in Supplementary~\webnum{sec:approximation-entries} to \webnum{sec:versions}
with Supplementary Tables~\webnum{tab:entry-audit} to \webnum{tab:Sshortcut-bias}.

\subsection{Shortcut formulas and software}
\label{sec:formulas}\label{sec:practitioner}

For convenience in practical use, we provide two tools for practitioners.
The first is a set of shortcut formulas for each SDF under $S_1$, $S_2$, and $S_3$, which can
be used without numerical integration.
The second is the R package \code{meta5number} \citep{wu2026fivenummeta}, which implements the
exact calculation and also allows for more general scenarios.

We construct shortcut formulas for the SDFs of the BLUE and the Wan--Luo--Shi shortcut estimators based on both theoretical properties and
numerical calculations.
The form and the leading constant of each formula come from Theorem~\ref{thm:blue-limits} and
the rates in its proof.
Specifically, $1/C^2(n)$ can be split into a part from the central order statistics and a part that the two
extremes add under $S_1$ and $S_3$.
The first part is asymptotically equivalent to $n/L$ when $n\,C^2(n)$ has a finite limit $L$,
and the second is of order $\log n$ for $\hat\mu$ and $(\log n)^2$ for $\hat\sigma$ (see equations~\eqref{eq:block} and \eqref{eq:extreme-orders} in \ref{sec:supp-blue-proof} for details).
These asymptotic rates suggest the following forms:
\begin{equation}\label{eq:CnForm}
\begin{aligned}
C_{\mu,1}(n)&\approx\frac{\sqrt{\pi/2}}{\sqrt{n+c_1\log n+c_2}},
 &\qquad C_{\sigma,1}(n)&\approx\frac{c_1}{(\log n+c_2)^{c_3}},\\
C_{\mu,2}(n)&\approx\frac{\sqrt{v}}{\sqrt{n+c_1}},
 &\qquad C_{\sigma,2}(n)&\approx\frac{\sqrt{h}}{\sqrt{n+c_1}},\\
C_{\mu,3}(n)&\approx\frac{\sqrt{v}}{\sqrt{n+c_1\log n+c_2}},
 &\qquad C_{\sigma,3}(n)&\approx\frac{\sqrt{h}}{\sqrt{n+c_1(\log n)^2+c_2\log n+c_3}},
\end{aligned}
\end{equation}
where $v$ and $h$ are given in \eqref{eq:vh-main}, and $c_1$, $c_2$, and $c_3$ are constants
to be fitted for each SDF based on numerical calculations.
Under $S_1$, where $C_{\sigma,1}(n)\asymp(\log n)^{-1}$, we fit a power of $\log n$.

We fitted the constants by minimizing the maximum relative error over the
40-point grid in Section~\ref{sec:results}.
We rounded the leading constants $\sqrt{\pi/2}$, $\sqrt v$, and $\sqrt h$ to four decimals and the fitted constants to two decimals.
Table~\ref{tab:T3} reports the fitted formulas in \eqref{eq:CnForm}, and \ref{tab:Sshortcut}
gives formulas for the Wan--Luo--Shi shortcut estimators.

These shortcut formulas are accurate overall.
Table~\ref{tab:T3} reports their errors on the fitting grid, where the largest error of the six
formulas is $0.42\%$.
The five formulas anchored at a limit match the correct asymptotic rates and limits, so we
expect them to remain accurate for larger $n$, which is supported by their errors of at most
$0.32\%$ at $n=$ 2{,}001, 5{,}001, and 10{,}001, beyond the grid.
The formula for $C_{\sigma,1}(n)$ is not anchored at a limit, and its fitted exponent
$1.21$ differs from the asymptotic exponent $1$, so its error grows to
$2.06\%$ beyond the grid.
A closer fit is possible with an added term in $\log\log n$, but we retain the simpler form.

\begin{table}[htbp]\centering\caption{Shortcut formulas for the SDFs of the BLUE under scenarios $S_1$, $S_2$, and $S_3$.
The leading constants $1.2533$, $1.0780$, and $1.1664$ are $\sqrt{\pi/2}$, $\sqrt v$, and
$\sqrt h$ in Theorem~\ref{thm:blue-limits}, rounded to four decimals, and the other constants
are fitted and rounded to two decimals.
Errors are the maximum absolute relative errors against the exact calculations in
Section~\ref{sec:moments}.
The first error column uses the 40-point grid from $n=5$ to $n=1{,}001$, on which
the formulas were fitted, and the second uses $n=$ 2{,}001, 5{,}001, and 10{,}001 beyond it.}
\label{tab:T3}
\setlength{\tabcolsep}{4pt}%
\begin{tabular}{l l r r}
\toprule
SDF & shortcut formula & max.\ error, grid & beyond the grid \\
\midrule
$C_{\mu,1}(n)$ & $1.2533/\sqrt{n + 2.00\log n - 0.80}$ & 0.34\% & 0.078\% \\
$C_{\mu,2}(n)$ & $1.0780/\sqrt{n + 0.14}$ & 0.065\% & 0.002\% \\
$C_{\mu,3}(n)$ & $1.0780/\sqrt{n + 0.84\log n - 0.58}$ & 0.33\% & 0.081\% \\
\midrule
$C_{\sigma,1}(n)$ & $0.84/(\log n + 0.35)^{1.21}$ & 0.38\% & 2.06\% \\
$C_{\sigma,2}(n)$ & $1.1664/\sqrt{n - 0.87}$ & 0.16\% & 0.002\% \\
$C_{\sigma,3}(n)$ & $1.1664/\sqrt{n + 5.26(\log n)^2 - 10.33\log n + 8.29}$ & 0.42\% & 0.32\% \\
\bottomrule
\end{tabular}
 
\end{table}

The second tool for practitioners is the new R package \code{meta5number}, which builds on \code{orderStatMoments}.
Its functions compute the SDFs and the inflation factors exactly for the shortcut versions
under $S_1$ to $S_3$ and for the BLUE under general scenarios.
It computes the imputed mean and SD, together with their SDFs and inflation factors, based on any set of quantiles and at any $n$, including $n$ not of the form $4Q+1$.
The package supports the nine definitions of the sample
quantile in R's \code{quantile()} as well as user-provided definitions.
The quantile definition affects the SDFs, slightly for $\hat\mu$ and more noticeably for $\hat\sigma$.
For instance, at $n=40$, which is not of the form $4Q+1$, the largest relative difference in
$C_\sigma(n)$ across the nine definitions of R under $S_2$ is $3.4\%$ (\ref{tab:Squantile-types} provides more details).
\FloatBarrier

\section{Applications in real-data meta-analyses}
\label{sec:illustration}

To examine how the precision of the imputed mean and SD affects a meta-analysis, we analyze
the study summaries from the COVID-19 systematic review by \citet{katzenschlager2021can},
which \citet{mcgrath2023standard} made publicly available.
We compare the mean blood urea nitrogen (BUN) and the variability of hemoglobin between
patients in intensive care and the other patients, that is, between the ICU and non-ICU
groups as classified in the data of \citet{mcgrath2023standard}.

Because the BLUE in Section~\ref{sec:estimators} relies on the normality assumption, we first
apply the skewness test of \citet{shi2023detecting}, at the $5\%$ level, to every group that
reports the three quartiles under scenario $S_2$.
A study is included in the analysis if the test does not reject normality for either group.
Studies that report the sample mean and SD for both groups are included directly.

For each included group under $S_2$, we compute the imputed mean and SD by the BLUE.
We then compare two methods for estimating the variances of the imputed mean and SD.
The \emph{naive method} treats the imputed mean and SD as if they were the sample mean and SD,
respectively, and applies the corresponding variance formulas.
The \emph{exact method} uses the SDFs of the BLUE in \eqref{eq:sdf-blue}, computed by
\code{meta5number} at each group's sample size, with the sample quartiles interpreted according to R's
default definition.
For study $i$, the two methods use the same effect estimate, denoted by $y_i$, and differ only
in the variance, denoted by $v_i$.

In both analyses, we fit a common-effect model and a random-effects model to the $K$
included studies.
The pooled estimate and its SE are
\begin{equation}
\hat\theta = \frac{\sum_i w_i y_i}{\sum_i w_i}, \qquad
\SE(\hat\theta) = \Big(\sum_i w_i\Big)^{-1/2},
\label{eq:pool}
\end{equation}
where $w_i = 1/(v_i + \hat\tau^2)$ is the weight of study $i$.
Here, $\hat\tau^2$ is set to zero for the common-effect model, and is the restricted maximum
likelihood (REML) estimate of the between-study variance $\tau^2$ for the random-effects model.
Following the common practice, we construct the 95\% CI as $\hat\theta \pm 1.96\,\SE(\hat\theta)$,
based on the normal approximation.
The heterogeneity is measured by $\hat\tau^2$ and by the index $I^2$ that the R package
\code{metafor} reports for the random-effects fit.
\ref{sec:supp-examples} gives details on related definitions, calculations, and formulas.

\subsection{BUN mean differences between ICU and non-ICU patients}
\label{sec:mean-case}

In this analysis, the effect estimate $y_i$ of study $i$ is the difference between
the ICU and non-ICU group means, and its variance $v_i$ is the sum of the squared SEs of the
two group means.
For a group of size $n$, with the imputed mean $\hat\mu$ and imputed SD $\hat\sigma$, the exact
method estimates the variance of $\hat\mu$ as $\SE^2(\hat\mu) = C^2_{\mu,2}(n)\,\hat\sigma^2$
using the SDF of scenario $S_2$.
The naive method instead uses $\hat\sigma^2/n$, the squared SE of a sample mean.

Among the seven\ studies reporting BUN for both groups, one\ reports the sample
means and SDs, and six\ report the three quartiles.
In four\ of the six\ studies, the skewness test does not reject normality for
either group.
We exclude the other two\ studies and pool the mean differences across the five\
included studies (\ref{tab:Sbun-screen} gives details).

The pooled mean differences are similar under the two methods, as shown in panel~A of
Table~\ref{tab:covid}: $2.303$ and $2.302$~mmol/L under the
common-effect model, and $2.402$ and $2.374$~mmol/L under the
random-effects model.
All four 95\% CIs lie above zero.
The two methods differ more in their estimates of heterogeneity: $I^2$ decreases from
$52.1\%$ under the naive method to $38.9\%$ under the exact method, while
$\hat\tau^2$ decreases from $0.6375$ to $0.4172$.

Notably, although the exact method tends to give a larger variance at individual study level, it does not necessarily increase the SE or widen the CI for the pooled estimate.
Under the common-effect model, the larger variances $v_i$ of the four\ studies with
imputed means reduce the total weight $\sum_i w_i$ in \eqref{eq:pool}, and the SE increases by
$6.4\%$.
Under the random-effects model, however, the reduction in $\hat\tau^2$ outweighs the larger
$v_i$, so the total weight increases, the SE decreases by $7.5\%$, and the CI becomes narrower.

\begin{table}[htbp]\centering\small
\caption[The two real-data meta-analyses under the naive and the exact methods]{Pooled mean
differences of BUN (panel~A) and pooled SD ratios of hemoglobin (panel~B), ICU against
non-ICU, with 95\% CIs, for the $K$ included studies under the naive and the exact methods.
The SE is that of the pooled mean difference in panel~A and of the pooled log SD ratio in
panel~B, and $\hat\tau^2$ is on the scale of the squared SE.
Change is $(\mathrm{exact}/\mathrm{naive}-1)100\%$.}
\label{tab:covid}
\setlength{\tabcolsep}{3pt}
\begin{tabular*}{\textwidth}{@{\extracolsep{\fill}}llrrr@{}}
\toprule
Model & Summary & Naive & Exact & Change \\
\midrule
\multicolumn{5}{@{}l}{A. BUN mean difference (mmol/L), $K = 5$} \\
\addlinespace[2pt]
Common-effect & Estimate (95\% CI) & 2.303 (1.688, 2.919) & 2.302 (1.647, 2.957) &  \\
 & SE & 0.3141 & 0.3341 & $+6.4\%$ \\
\addlinespace[3pt]
Random-effects & Estimate (95\% CI) & 2.402 (1.406, 3.397) & 2.374 (1.453, 3.294) &  \\
 & SE & 0.5079 & 0.4698 & $-7.5\%$ \\
 & $\hat\tau^2$ & 0.6375 & 0.4172 & $-34.6\%$ \\
 & $I^2$ & 52.1\% & 38.9\% & $-25.4\%$ \\
\addlinespace[4pt]\midrule\addlinespace[2pt]
\multicolumn{5}{@{}l}{B. Hemoglobin SD ratio, $K = 7$} \\
\addlinespace[2pt]
Common-effect & Estimate (95\% CI) & 1.201 (1.075, 1.343) & 1.187 (1.016, 1.386) &  \\
 & SE & 0.0568 & 0.0792 & $+39.5\%$ \\
\addlinespace[3pt]
Random-effects & Estimate (95\% CI) & 1.138 (0.937, 1.381) & 1.187 (1.016, 1.386) &  \\
 & SE & 0.0988 & 0.0792 & $-19.9\%$ \\
 & $\hat\tau^2$ & 0.0294 & 0 & $-100\%$ \\
 & $I^2$ & 48.5\% & 0\% & $-100\%$ \\
\bottomrule
\end{tabular*}
 
\end{table}

\subsection{Hemoglobin variability in ICU and non-ICU patients}
\label{sec:sd-case}

To compare the variability of hemoglobin, we pool the log SD ratios of the two groups using the
log variability ratio method of \citet{nakagawa2015meta}, and then exponentiate the pooled estimate to
obtain the pooled SD ratio.
For study $i$, the effect estimate $y_i$ is the log ratio of the ICU-group SD to the
non-ICU-group SD, and its variance $v_i$ is the sum of the variances of the two log SDs.
By the first-order delta method, the variance of the log sample SD of a group of
size $n$ is approximately $1/\{2(n-1)\}$.
For more details, see \ref{sec:supp-examples}.

Among the seven\ studies reporting hemoglobin for both groups, two\ report the sample
means and SDs, and five\ report the three quartiles.
In the five\ studies, the skewness test does not
reject normality for either group (\ref{tab:Shgb-screen} gives details), so we pool all seven\ studies.

\begin{figure}[htbp]\centering
\includegraphics[width=\textwidth]{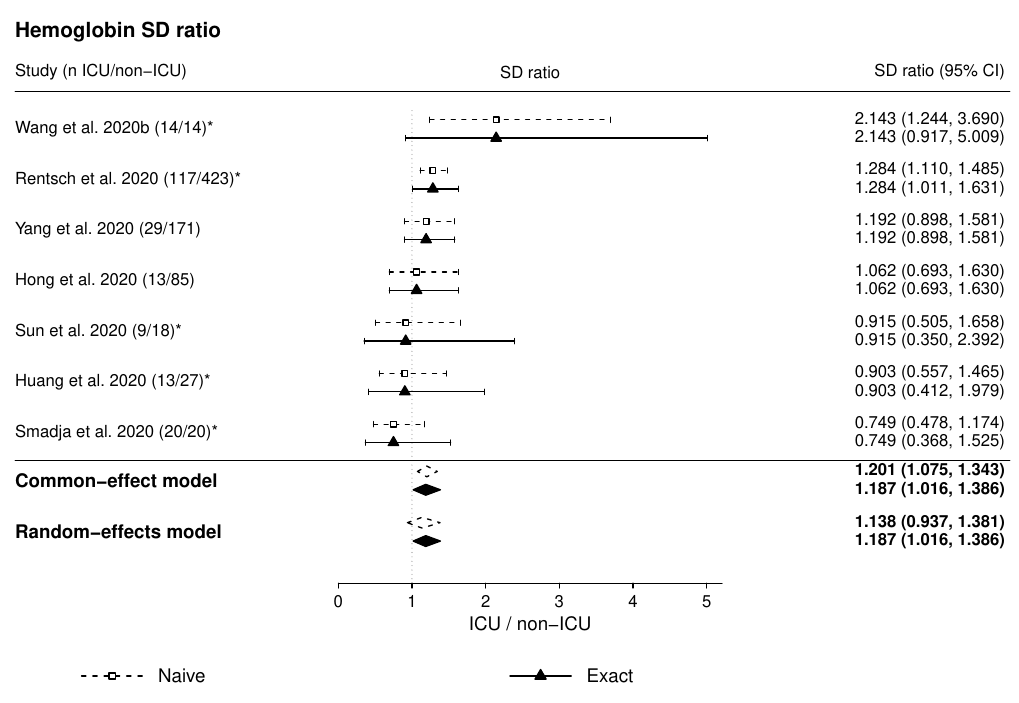}
\caption{Hemoglobin SD ratios (ICU over non-ICU) with 95\% CIs.
For each study, the upper line shows the naive method (open squares, dashed lines) and the
lower line shows the exact method (filled triangles, solid lines).
Diamonds show the pooled estimates and their 95\% CIs under the common-effect and the REML
random-effects models, open for the naive method and filled for the exact method.
An asterisk marks a study whose SDs are imputed from the three quartiles ($S_2$).
The studies are cited in \ref{tab:Shgb-screen}.}
\label{fig:hgb-forest}
\alttext{A forest plot with seven study rows and two pooled rows on a horizontal axis of the SD ratio from 0 to 5, with a vertical reference line at 1. Each row has two intervals, the naive one above the exact one. For the five studies marked by an asterisk, the exact interval is wider than the naive one. For the other two studies, the two intervals are the same.}
\end{figure}

Figure~\ref{fig:hgb-forest} shows that the exact method widens the CIs of all five\
studies with imputed SDs.
In the study with 14 patients per group, for example, the SD ratio is $2.143$, and
its CI excludes $1$ under the naive method but includes $1$ under the exact method.
As in the BUN analysis, the larger $v_i$ widen the common-effect CI, which remains above $1$.
Under the random-effects model, $\hat\tau^2$ decreases from $0.0294$ under the naive
method to $0$ under the exact method, and $I^2$ decreases from $48.5\%$ to $0\%$,
as shown in panel~B of Table~\ref{tab:covid}.
With $\hat\tau^2 = 0$, the random-effects model reduces to the common-effect model,
so the two models yield the same pooled SD ratio and CI under the exact method.

As in the BUN analysis, the exact method can reduce the SE and narrow the CI for the pooled estimate under the random-effects model. In particular, the pooled SD ratio is 1.138 (95\% CI: 0.937, 1.381)\ under the naive method
and 1.187 (95\% CI: 1.016, 1.386)\ under the exact method. Thus, the CI includes 1 under the naive method but not
under the exact method.
These examples illustrate the methodology, while additional data from more studies are needed to draw clinical conclusions.

\section{Conclusion and discussion}
\label{sec:discussion}

This paper provides computational tools and a theoretical analysis of the precision of the imputed
mean and SD obtained from the five-number summary and, more generally, from other sample quantiles under normality.
We highlight three key findings.
First, the exact-optimal version of the Wan--Luo--Shi estimators is the best linear unbiased
estimator (BLUE), and the shortcut
version is nearly as precise, so the results for the BLUE describe the estimators used in
practice.
Second, the inflation factors do not tend to one as $n$ increases:
the limiting inflation is $7.8\%$ for $\hat\mu$ and $65.0\%$ for $\hat\sigma$ when the
three quartiles are reported, with or without the extremes, and it is $25.3\%$ for
$\hat\mu$ and infinite for $\hat\sigma$ when only the median and the extremes are reported.
Third, the existing approximate calculations lead to relative errors of up to
$23.8\%$ in the standard deviation factor (SDF) of $\hat\sigma$, whereas the exact calculation is available at every $n$.
We therefore recommend replacing the naive SE of an imputed mean or SD with the exact SE,
which can be obtained from the tabulated SDFs, the shortcut formulas, or the R package
\texttt{meta5number}.

Beyond the five-number summary, the \texttt{meta5number} package accommodates arbitrary sample sizes and additional reported sample quantiles.
Our numerical and theoretical studies quantify the benefits of reporting more data for
meta-analysis.
For example, reporting the extremes in addition to the quartiles improves precision, particularly for
$\hat\sigma$.
Under $S_3$ relative to $S_2$, the standard deviation of the imputed mean decreases by
$5.9\%$ at $n = 5$ and $0.4\%$ at $n = 1{,}001$, and that of the
imputed SD decreases by $36.4\%$ and $8.6\%$.
The gain is larger for $\hat\sigma$ because the extremes carry information on the spread
$\sigma$ that the quartiles do not.
The two applications in Section~\ref{sec:illustration} show that assigning the appropriate
precision to an imputed mean or SD can substantially change the estimated heterogeneity and narrow the CI for the pooled estimate under the random-effects model.

Our findings also motivate two important extensions.
First, our analysis assumes normality, and extensions to skewed distributions are needed.
The present work provides a basis for such extensions: the BLUE framework can be applied to other location-scale
families, and the moments of order statistics for other distributions can be computed using the newly developed R package \texttt{orderStatMoments}.
Our results also apply directly to log-normal data, for which the
log-transformed data follow a normal distribution.
For example, the divisor in the log-normal estimator of the log-scale variance of \citet{shi2020estimating}, which they approximated using fitted formulas in $n$, can be calculated exactly for every $n$ using our approach.
However, the standard deviations of their back-transformed estimators of the population mean
and variance require further study.
Second, this study does not address the exact distributions of the imputed mean and SD, which
are needed to construct exact CIs for $\mu$ and $\sigma$ from the imputed values.
Deriving these distributions is the focus of our ongoing study.
\let\paragraph\origparagraph

\section*{Acknowledgements}
Zheyang Wu is supported in part by NSF grant 2515791.
The authors designed and implemented the study, verified all results, drafted and revised the paper, and take full responsibility for the content. They used the AI assistants Claude (Anthropic) and Codex (OpenAI) to help with programming, numerical checks, and the drafting and revision of the text, under the authors' direction.

\section*{Data Availability Statement}
The study summaries in Section~\ref{sec:illustration} are those of the COVID-19 review of
\citet{katzenschlager2021can}, publicly available with the article of
\citet{mcgrath2023standard}.
The R package \code{meta5number} \citep{wu2026fivenummeta}, available at
\url{https://github.com/ZWuLab/meta5number}, includes these study summaries as
the data sets \code{bun\_icu} and \code{hgb\_icu}, and its vignette
\code{two-meta-analyses} reproduces the two meta-analyses.

\section*{Supplementary Material}
The Supplementary Material referenced in Sections~\ref{sec:setup} to
\ref{sec:illustration} follows the references.

\FloatBarrier
\denselayout%

\clearpage
\addtocontents{toc}{\protect\setcounter{tocdepth}{2}}
\addtocontents{lot}{\protect\setcounter{lotdepth}{1}}
\addtocontents{lof}{\protect\setcounter{lofdepth}{1}}
\part*{Supplementary Material}
\setcounter{section}{0}
\setcounter{table}{0}
\setcounter{figure}{0}
\setcounter{proposition}{1}
\renewcommand{\thesection}{Supplementary~\Alph{section}}
\renewcommand{\thesubsection}{\thesection.\arabic{subsection}}
\renewcommand{\thetable}{Supplementary\ Table~\arabic{table}}
\renewcommand{\thefigure}{Supplementary\ Figure~\arabic{figure}}
\numberwithin{equation}{section}
\renewcommand{\theequation}{\Alph{section}.\arabic{equation}}
\makeatletter
\@ifundefined{theHsection}{}{%
  \renewcommand{\theHsection}{supp.\Alph{section}}%
  \renewcommand{\theHsubsection}{supp.\Alph{section}.\arabic{subsection}}%
  \renewcommand{\theHtable}{supp.\arabic{table}}%
  \renewcommand{\theHfigure}{supp.\arabic{figure}}%
  \renewcommand{\theHequation}{supp.\Alph{section}.\arabic{equation}}}
\makeatother
\captionsetup[table]{labelformat=web}
\captionsetup[figure]{labelformat=web}
\begingroup\let\clearpage\relax
\setcounter{tocdepth}{2}
\tableofcontents

\section*{List of statements}
\begin{center}\small
\renewcommand{\arraystretch}{1.15}
\begin{tabular}{@{}>{\raggedright\arraybackslash}p{2.2cm}>{\raggedright\arraybackslash}p{4.4cm}>{\raggedright\arraybackslash}p{4.2cm}>{\raggedright\arraybackslash}p{4.3cm}@{}}
\toprule
Statement & Subject & Stated in & Proved in \\
\midrule
Proposition~\ref{prop:blue-s3} & The exact-optimal versions under $S_3$ are the BLUEs
  & Section~\ref{sec:equivalence} (main text) & \ref{app:blue-s3}, p.~\pageref{app:blue-s3} \\
Theorem~\ref{thm:blue-limits} & Limiting inflation factors of the BLUE
  & Section~\ref{sec:limits} (main text) & \ref{sec:supp-blue-proof}, p.~\pageref{sec:supp-blue-proof} \\
Lemma~\ref{lem:bS} & The moments of the sample SD and the bias factor
  & \ref{app:lemmas}, p.~\pageref{lem:bS} & \ref{sec:supp-bS}, p.~\pageref{sec:supp-bS} \\
Lemma~\ref{lem:central} & Central order statistics
  & \ref{app:lemmas}, p.~\pageref{lem:central} & \ref{sec:supp-central}, p.~\pageref{sec:supp-central} \\
Lemma~\ref{lem:range} & Normal maximum and range
  & \ref{app:lemmas}, p.~\pageref{lem:range} & \ref{sec:supp-range}, p.~\pageref{sec:supp-range} \\
Corollary~\ref{cor:more-quantiles} & More reported quantiles
  & \ref{app:blue-limits}, p.~\pageref{cor:more-quantiles} & \ref{sec:supp-blue-proof}, p.~\pageref{proof:more-quantiles} \\
Proposition~\ref{prop:limits} & Limits of the shortcut versions
  & \ref{app:limits}, p.~\pageref{prop:limits} & \ref{sec:supp-shortcut-proof}, p.~\pageref{sec:supp-shortcut-proof} \\
Remark~\ref{rem:limits-literature} & On the limits and the literature
  & \ref{app:limits}, p.~\pageref{rem:limits-literature} & \\
Remark~\ref{rem:prop-interp-v} & Property and interpretation of $v$
  & \ref{app:limits}, p.~\pageref{rem:prop-interp-v} & \\
Remark~\ref{rem:sdf-versions} & Comparisons between SDFs: BLUE vs.\ Wan--Luo--Shi shortcut
  & \ref{app:limits}, p.~\pageref{rem:sdf-versions} & \\
Numerical verification & The computed SDFs against a simulation
  & \ref{sec:supp-simulation}, p.~\pageref{ver:sdf} & \\
\bottomrule
\end{tabular}
\end{center}

\listoftables
\listoffigures
\clearpage
\endgroup
\bigskip

\section{Supplement to Section~\ref{sec:setup}: the exact-optimal versions and the BLUE}
\label{sec:supp-estimators}

This section supports Section~\ref{sec:equivalence} of the main text, which states that the
exact-optimal versions of the Wan--Luo--Shi estimators are the BLUEs in all three scenarios,
with Proposition~\ref{prop:blue-s3} for $S_3$.
The proof of the proposition is in \ref{app:blue-s3}.
\ref{tab:Scoincide} checks the identity numerically in each of the three scenarios.

\begin{table}[htbp]\centering\footnotesize
\caption[Numerical check that the exact-optimal versions are the BLUEs]{A numerical check that the formulas of the exact-optimal versions in
Table~\ref{tab:T1} give the BLUE weights \eqref{eq:blue-weights}. For each scenario, the
table gives the largest absolute difference between the optimal weights $w^{\rm opt}$ of
Luo, Wan, and Shi and the BLUE weights $w^{\rm BLUE}$, and the ratio of the variance of
the exact-optimal estimator to that of the BLUE, minus one, in absolute value. Both are
maximized over 11 sample sizes from $n = 5$ to $1{,}001$, for
$\hat\mu$ and for $\hat\sigma$ using $\xi(n)$ and $\eta(n)$.
Differences of this size are round-off error in double-precision arithmetic.}
\label{tab:Scoincide}
\begin{tabular}{l cc cc}
\toprule
scenario & $\hat\mu$: max $|w^{\rm opt} - w^{\rm BLUE}|$ & max $|$variance ratio $- 1|$ & $\hat\sigma$: max $|w^{\rm opt} - w^{\rm BLUE}|$ & max $|$variance ratio $- 1|$ \\
\midrule
$S_1$ & $2.2 \times 10^{-16}$ & $4.4 \times 10^{-16}$ & $1.7 \times 10^{-16}$ & $6.7 \times 10^{-16}$ \\
$S_2$ & $5.6 \times 10^{-16}$ & $8.9 \times 10^{-16}$ & $5.8 \times 10^{-15}$ & $6.7 \times 10^{-16}$ \\
$S_3$ & $5.6 \times 10^{-16}$ & $6.7 \times 10^{-16}$ & $4.6 \times 10^{-15}$ & $5.6 \times 10^{-16}$ \\
\bottomrule
\end{tabular}
 
\end{table}
\FloatBarrier

\section{Supplement to Section~\ref{sec:computation}: the exact computation and the limits}
\label{sec:supp-precision}\label{sec:supp-moments-simulation}

This section supports Section~\ref{sec:computation} of the main text.
For the computation in Section~\ref{sec:moments}, it gives the integrals that
define the moments $\balpha$ and $\bB$, the approximations that recent studies used in their
place, and the published tables of exact values (\ref{sec:supp-moments}), and the
simulation that checks the computed SDFs at every sample size of the grid
(\ref{sec:supp-simulation}).
For the limits in Section~\ref{sec:limits}, it states the three supporting lemmas
(\ref{app:lemmas}).
It then gives the weight of the BLUE of $\mu$ on the two extremes and
Corollary~\ref{cor:more-quantiles}, which extends Theorem~\ref{thm:blue-limits} to more
reported quantiles (\ref{app:blue-limits}).
Last, it states Proposition~\ref{prop:limits}, the limits of the shortcut versions, with three
remarks: on the limits and the literature, on the interpretation of $v$, and on the SDFs of
the two versions at finite $n$ (\ref{app:limits}).
The proofs are in \ref{sec:supp-proofs}.

\subsection{The exact moments and their approximations in the literature}
\label{sec:supp-moments}

The vector $\balpha$ and the matrix $\bB$ require the following moments of order statistics, given by
\citet[equations (3.1.1), (3.1.2) and (3.1.5)]{david2003order} and
\citet[equations (36) and (37)]{balakrishnan2022unified}:
\begin{align*}
\E[Z_{(r)}^m]
 &=\frac{n!}{(r-1)!(n-r)!}\int_{-\infty}^{\infty}
 z^m\Phi(z)^{r-1}\{1-\Phi(z)\}^{n-r}\phi(z)\,dz,
 \quad m=1,2,\\
\E[Z_{(r)}Z_{(s)}]
 &=\frac{n!}{(r-1)!(s-r-1)!(n-s)!}\\
 &\quad\times\iint_{y<z}yz\,\Phi(y)^{r-1}
 \{\Phi(z)-\Phi(y)\}^{s-r-1}\{1-\Phi(z)\}^{n-s}
 \phi(y)\phi(z)\,dy\,dz,\quad r<s.
\end{align*}

For the calculation of these moments, recent studies in meta-analysis have turned to
approximations.
\citet[Tables 1 and 2]{wan2014estimating} tabulate $\xi(n)$ and $\eta(n)$ by numerical
integration for $n\le50$ and $Q\le50$, and apply the approximation of
\citet{blom1958statistical} beyond these values.
\citet[Section 2.2]{luo2018optimally} compute their optimal weights numerically for $n$
from $5$ to $101$, and fit the closed-form formulas in Table~\ref{tab:T1} to them, because
the optimal weight ``may not be readily accessible for practitioners as it involves some
complicated statistical computation''.
\citet[Section 3.3]{shi2020optimally} do the same for their optimal weight, which ``has a
complicated form and may not be readily accessible to practitioners''.
\citet[Section 3.2]{yang2022generalized} call the numerical evaluation of $\balpha$ and
$\bB$ ``straightforward but computationally intensive'', because $\bB$ involves double
integrals, and approximate both by Taylor expansions in the ranks, that is, the David--Johnson
expansions \citep{david1954statistical}.
\citet[Appendix A]{balakrishnan2022unified} see ``limits to the practical usefulness'' of
the integral formulas for numerical integration, because their coefficients ``grow quite
quickly'', and fit a function for the covariances to simulated moments for $n\ge21$.
For their large-sample results, \citet[Theorem 2]{luo2018optimally} use the asymptotic
covariances of the quartiles in place of the exact ones.

We calculate the exact moments by computing these integrals directly, which gives accurate
results at every $n$, without the assumptions behind the approximations.
Exact values have been tabulated before, but only for small $n$: \citet{teichroew1956tables}
tabulated the expected values and product moments for $n\le20$, \citet{tietjen1976variances}
tabulated the expected values, variances, and covariances for $n\le50$, and
\citet{harter1960tables} tabulated the expected value and variance of the range for $n\le100$.
We implement the exact calculation for any $n$ in the R package \code{orderStatMoments}
\citep{wu2026osmomentspackage}.
\citet{wu2026osmoments} documented the numerical devices that keep the evaluation accurate and
reliable at large $n$, and verified the computed moments against the published tables, where
they found errors in the table of \citet{tietjen1976variances}.
They also reported the computing time, which is small enough for the exact SDFs to be computed
on demand for each study of a meta-analysis.
In \ref{sec:approximation-entries} and \ref{sec:approximation-check}, we compare
the approximations above with our exact calculation, entry by entry and on the SDFs.
We also find a sign in equation (45) of \citet{balakrishnan2022unified} that disagrees with
their own Figure 7 (\ref{sec:approximation-entries}).

As an end-to-end check of our computing, we compare the SDFs with a simulation.
The SDFs agree with a simulation of $10^{7}$ samples per sample size to within a relative
difference of $0.076\%$, at most $3.40$ Monte Carlo standard errors.
Details of the simulation design and results are in \ref{sec:supp-simulation}, with
\ref{fig:FS1}.

\subsection{Simulation of the estimators}
\label{sec:supp-simulation}

\begin{figure}[htbp]\centering
\includegraphics[width=\textwidth]{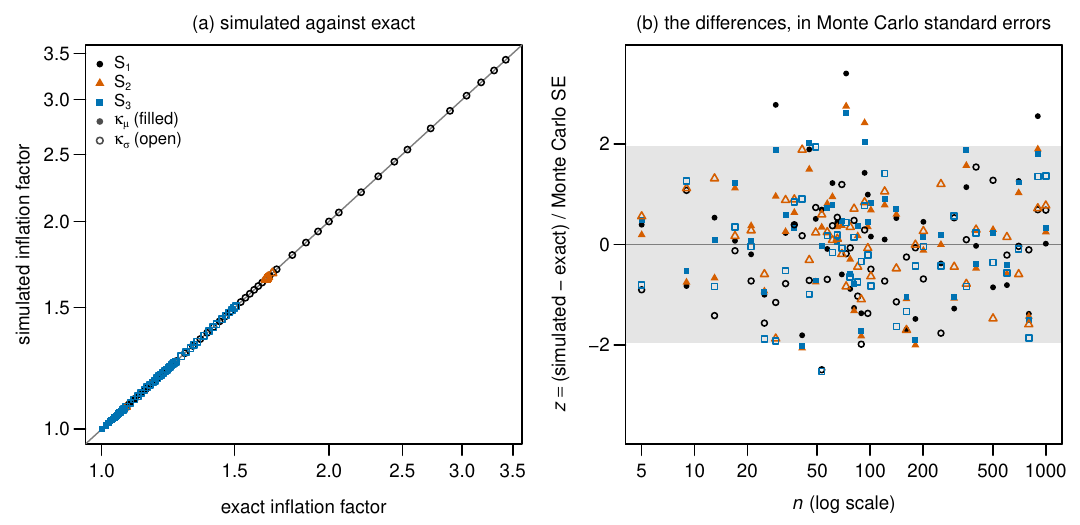}
\caption[Simulation check of the SDFs of the BLUE]{Simulation check of the BLUE imputed mean and SD, using $10^{7}$ independent
$N(10,2^2)$ samples at each sample size.
Panel (a) compares the simulated and calculated inflation factors, with the line of
equality.
Panel (b) shows their differences divided by the Monte Carlo standard errors, against
$n$, with $|z|\le1.96$ shaded.
Color and shape identify the scenario, filled symbols mark the imputed mean, and open
symbols mark the imputed SD.
The 240 points are dependent within each sample size because the
estimators use the same samples.
Panel (b) reveals discrepancies too small to see on the scale of panel (a).}
\label{fig:FS1}
\end{figure}

To check our computing of the SDFs at every sample size of the grid, at Monte Carlo
precision, we carried out a simulation study.
The idea is direct.
The SDFs are defined by $\SD(\hmu)=C_\mu(n)\,\sigma$ and $\SD(\hsig)=C_\sigma(n)\,\sigma$ in
Section~\ref{sec:identity}, so we simulate many normal samples, compute the imputed mean and
SD from each, and compare their empirical standard deviations, in units of $\sigma$, with the
calculated SDFs.
The result is that the two agree at every sample size and in every scenario within the Monte
Carlo error, as \ref{fig:FS1} shows.

Specifically, at each of the 40 sample sizes in \ref{tab:Sgrid-mu} and
\ref{tab:Sgrid-sd}, we generated $N=10^{7}$ samples from $N(\mu_0,\sigma_0^2)$ with
$\mu_0=10$ and $\sigma_0=2$.
From each sample we computed the imputed mean and SD in all three scenarios, for the BLUE
with the weights \eqref{eq:blue-weights} computed from the $\balpha$ and $\bB$ in
Section~\ref{sec:moments}, and for the shortcut versions, coded directly from the formulas in
Table~\ref{tab:T1}.
For the BLUE, the simulation thus checks that the standard deviation of the estimator with the weights we
computed is $C_\mu(n)\,\sigma$ or $C_\sigma(n)\,\sigma$, which is what a user's standard error
rests on.
At each sample size, block $b$ of $10^4$ replicates uses the seed $20260920+10000i+b$,
$b=1,\ldots,1000$.
The sample sizes are indexed in increasing order except that $i=39$ for $n=1001$ and
$i=40$ for $n=901$.

Let $T$ denote one of the $12$ estimators (two versions, two estimands, three
scenarios) at one sample size, and $s_T$ the empirical standard deviation of its $N$ simulated values.
We compare $s_T/\sigma_0$ with the calculated SDF $C(n)$, and judge the difference against
the Monte Carlo standard error of $s_T$, that is, its standard deviation over repeated
simulations \citep[Section 5.2]{morris2019using}.
We estimate this error by the delta method.
To first order, $s_T^2$ is the average of $N$ independent squared deviations, so its variance
is estimated by $(m_4-m_2^2)/N$, where $m_2$ and $m_4$ are the empirical second and fourth
central moments of the simulated values.
The delta method then carries this variance to
$s_T=\sqrt{s_T^2}$ by dividing it by $4m_2$:
\begin{equation*}
\widehat{\mathrm{MCSE}}(s_T)=\left\{\frac{m_4-m_2^2}{4m_2N}\right\}^{1/2}.
\end{equation*}
For a normally distributed $T$, $m_4\approx3m_2^2$ and the formula reduces to $s_T/\sqrt{2N}$,
the formula of \citet[Table 6]{morris2019using}.
The standardized difference
\begin{equation*}
z=\frac{s_T/\sigma_0-C(n)}{\widehat{\mathrm{MCSE}}(s_T)/\sigma_0}
\end{equation*}
behaves like a standard normal variable when the calculated $C(n)$ is correct, because
$N=10^{7}$ makes $s_T$ nearly normal and the calculated $C(n)$ is accurate far beyond the
Monte Carlo error.
With $N=10^{7}$, the Monte Carlo standard error is $0.022\%$ to
$0.026\%$ of the SDF, so the comparison at one sample size can detect an error of
about $0.11\%$ in the SDF.

\begin{verification}[SDF comparisons]\label{ver:sdf}
Across the 480 comparisons (12 estimators at 40 sample
sizes), the maximum relative difference between the simulated and the calculated SDF is
0.076\%, and the maximum standardized difference is 3.40.
The maximum standardized difference is below the prespecified bound of $4.5$.
Under the normal approximation, the probability that Monte Carlo noise alone produces
an absolute standardized difference above $4.5$ in any of the 480
comparisons is at most about $0.3\%$.
The share of standardized differences beyond $1.96$ in absolute value is 5.8\%,
close to the $5\%$ that Monte Carlo noise gives (the estimators at one sample size use the
same samples, so this share is approximate).
A small error shared by all sample sizes would escape the comparison cell by cell.
For each estimator we therefore also summed its standardized differences over the
40 sample sizes, which use independent samples, and divided the sum by
$\sqrt{40}$.
The result is again approximately standard normal when the calculation is correct, and it would
detect a shared error of about $0.013\%$ in the SDF.
The largest absolute value is $1.67$, below the bound $3.5$ set in advance.
\end{verification}

\ref{fig:FS1} shows the comparisons for the BLUE, the paper's default estimator
version.
Panel (a) plots the simulated inflation factors against the calculated ones, and the points
lie on the line of equality: the two agree at the scale of the figure.
Panel (b) plots the standardized differences against $n$ and shows that the differences
behave like Monte Carlo noise: $5.8\%$ of them lie outside the band
$|z|\le1.96$, against the $5\%$ expected, and the largest in absolute value is
3.40.
The shortcut versions, computed from the same samples, give the same picture.
Their largest standardized difference is 3.40, and their standardized differences
depart from those of the BLUE by at most 0.04.
For $\hat\sigma$ under $S_1$ and $S_2$, the two versions are scalar multiples of each other, so
their standardized differences coincide.
The simulation therefore confirms the computed SDFs at the precision that $N=10^{7}$
samples allow, about $0.11\%$ at one sample size.

\FloatBarrier

\subsection{The supporting lemmas}
\label{app:lemmas}\label{app:bS}
The Supplementary Material uses the usual order notation: for a sequence $x_n$ and a positive
sequence $y_n$, $x_n = O(y_n)$ when $|x_n|/y_n$ stays bounded by a constant for all
sufficiently large $n$, $x_n \asymp y_n$ when $x_n/y_n$ stays between two positive constants for
all sufficiently large $n$, $x_n = o(y_n)$ when $x_n/y_n \to 0$, and $x_n \sim y_n$ when
$x_n/y_n \to 1$.
Here $\log$ is the natural logarithm.

The three lemmas below supply what the proofs of Theorem~\ref{thm:blue-limits} and
Proposition~\ref{prop:limits} use.
Lemma~\ref{lem:bS} gives the expected value and the variance of the sample SD, $\E[S] = \bS\,\sigma$ and $\Var(S) = \sigma^2\{1 - \bS^2\}$, which Section~\ref{sec:identity} uses.
It also shows that the bias factor $\bS$ satisfies $2n\{1 - \bS^2\} \to 1$, so that a limit of $2n\,C^2_\sigma(n)$ corresponds to the limit of $\kappa^2_\sigma(n)$ in \eqref{eq:kmu}.
Lemma~\ref{lem:central} gives the limiting covariances of central order statistics (such as the quartiles) and the positive definiteness of the matrix of these limits.
Lemma~\ref{lem:range} provides the properties of the normal extremes.
The maximum of $n$ i.i.d.\ standard normal random variables is typically about $\sqrt{2\log n}$.
The variance of the range is of the order of $1/\log n$, which decreases far more slowly than the $1/n$ of a central order statistic's variance, and the variance of the maximum is at most of that order.
The maximum is nearly uncorrelated with every central order statistic.

\begin{lemma}[The moments of the sample SD and the bias factor]\label{lem:bS}
Let $S$ be the sample SD, with divisor $n - 1$, of $n \ge 2$ independent $N(\mu, \sigma^2)$
observations, $\sigma > 0$, and let $\bS$ be as in \eqref{eq:bS}. Then
$\E[S] = \bS\,\sigma$, $\Var(S) = \sigma^2\{1 - \bS^2\}$, and $2n\{1 - \bS^2\} \to 1$ as
$n \to \infty$.
\end{lemma}

\begin{lemma}[Central order statistics]\label{lem:central}
Let $Z_1, \dots, Z_n$ be independent standard normal, let $0 < p_1 < \dots < p_J < 1$
be fixed, and let $r_{j,n} = \lfloor np_j \rfloor + 1$, where $\lfloor x \rfloor$ denotes the largest integer not above $x$. Write $\Phi$ and $\phi$ for the standard normal distribution
function and density, $\zeta_j = \Phi^{-1}(p_j)$ and $\phi_j = \phi(\zeta_j)$.
Then, for each $j, l \in \{1, 2, \dots, J\}$, as $n \to \infty$, $\E Z_{(r_{j,n})} \to \zeta_j$ and
\begin{equation}\label{eq:central-limit}
n\,\Cov\big(Z_{(r_{j,n})}, Z_{(r_{l,n})}\big) \longrightarrow G_{jl} =
\frac{\min(p_j, p_l) - p_j p_l}{\phi_j\,\phi_l},
\end{equation}
and the $J \times J$ matrix $\bm G = (G_{jl})$ of these limits is positive definite.
\end{lemma}

\begin{lemma}[Normal maximum and range]\label{lem:range}
For independent standard normal $Z_1, \dots, Z_n$, let $Z_{(1)} = \min_i Z_i$ and
$Z_{(n)} = \max_i Z_i$ be the minimum and the maximum.
\begin{enumerate}
\item[(i)] $\P(\max_i |Z_i| > t) \le n e^{-t^2/2}$ for $t \ge 0$.
\item[(ii)] For fixed $c > 0$, $\{\Phi^{-1}(1 - c/n)\}^2 \sim 2\log n$ as $n \to \infty$.
\item[(iii)] As $n \to \infty$, $\Var(Z_{(n)}) = O((\log n)^{-1})$ and
  $\Var(Z_{(n)} - Z_{(1)}) \asymp (\log n)^{-1}$.
\item[(iv)] As $n \to \infty$, $\Var(Z_{(1)} + Z_{(n)}) \asymp (\log n)^{-1}$.
\item[(v)] For fixed $0 < p < 1$ and $r_n = \lfloor np \rfloor + 1$,
  $\Cov(Z_{(n)}, Z_{(r_n)}) = O\{(n\sqrt{\log n})^{-1}\}$.
\item[(vi)] $\xi(n) = 2\,\E Z_{(n)}$ in \eqref{eq:divisors} satisfies
  $\xi^2(n) \sim 8\log n$.
\end{enumerate}
\end{lemma}

\subsection{The limits of the BLUE}
\label{app:blue-limits}

This subsection supports Section~\ref{sec:limits} of the main text in two ways.
\ref{tab:Swext} gives the total weight that the BLUE of $\mu$ places on the two extremes
at five sample sizes of the grid.
Corollary~\ref{cor:more-quantiles} then extends
Theorem~\ref{thm:blue-limits} of the main text (stated there in full, with the limits of
$n\,C^2_{\mu,j}(n)$ and $n\,C^2_{\sigma,j}(n)$) to scenarios that report additional
quantiles, such as the 10th and 90th percentiles in \ref{sec:extra-quantiles}.
The proofs of the theorem and the corollary, from the lemmas in \ref{app:lemmas}, are in
\ref{sec:supp-blue-proof}.

\begin{table}[htbp]\centering\caption[Weight of the BLUE of $\mu$ on the two extremes]{The total weight $w^\star_a + w^\star_b$ that the BLUE of $\mu$ places on the
two extremes under $S_1$ and $S_3$: the sum of the two entries of its weight vector
$\wmu^\star$ in \eqref{eq:blue-weights} that multiply the minimum $a$ and the maximum
$b$. The weight on the extremes decreases toward zero over the grid, in agreement with
Theorem~\ref{thm:blue-limits}, whose limits the central order statistics alone determine
(Section~\ref{sec:limits}).}
\label{tab:Swext}
\begin{tabular}{r cc}
\toprule
$n$ & \multicolumn{2}{c}{$w^\star_a + w^\star_b$, the entries of $\boldsymbol w^\star_\mu$ on $a$ and $b$} \\
\cmidrule(lr){2-3}
 & $S_1$ & $S_3$ \\
\midrule
5 & 0.5516 & 0.4000 \\
21 & 0.2902 & 0.1819 \\
101 & 0.1113 & 0.0671 \\
401 & 0.0402 & 0.0244 \\
1{,}001 & 0.0193 & 0.0119 \\
\bottomrule
\end{tabular}
 
\end{table}

\begin{corollary}[More reported quantiles]\label{cor:more-quantiles}
Let $X_1,\ldots,X_n$ be independent $N(\mu,\sigma^2)$ observations with $\mu\in\R$,
$\sigma>0$, reported at the ranks $\lfloor np_j\rfloor+1$, $j=1,\ldots,J$, for fixed $0<p_1<\cdots<p_J<1$, with
or without the minimum and the maximum, where $\lfloor x\rfloor$ is the largest integer not
above $x$.
Let $n\to\infty$ through sample sizes at which the reported quantiles are symmetric, that
is, with each reported rank $r$, the rank $n+1-r$ is reported too.
Let $\zeta_j=\Phi^{-1}(p_j)$, $\bm\zeta=(\zeta_1,\ldots,\zeta_J)'$, and let $\bm G$ be the
$J\times J$ matrix with the entries
\[
G_{jl}=\frac{\min(p_j,p_l)-p_jp_l}{\phi(\zeta_j)\,\phi(\zeta_l)},
\]
the limit of $n\Cov\{(Z_{(\lfloor np_1\rfloor+1)},\ldots,Z_{(\lfloor np_J\rfloor+1)})'\}$ by
Lemma~\ref{lem:central} in \ref{app:lemmas}.
Then the inflation factors \eqref{eq:kmu} of the BLUE \eqref{eq:blue-weights} satisfy
\begin{equation}\label{eq:more-quantiles-limits}
\kappa_\mu(n) \longrightarrow \Big(\frac{1}{\ind'\bm G^{-1}\ind}\Big)^{1/2}, \qquad
\kappa_\sigma(n) \longrightarrow \Big(\frac{2}{\bm\zeta'\bm G^{-1}\bm\zeta}\Big)^{1/2},
\end{equation}
the second when some $p_j \ne 1/2$.
\end{corollary}
For the quartiles, $\bm G=\bSigma$, and \eqref{eq:more-quantiles-limits} gives the limits
$\sqrt v$ and $\sqrt{2h}$ in Theorem~\ref{thm:blue-limits}.
\ref{sec:supp-blue-proof} proves Corollary~\ref{cor:more-quantiles}, and
\ref{sec:extra-quantiles} computes its limits for the 10th and 90th percentiles.

Corollary~\ref{cor:more-quantiles} gives the limits that \ref{sec:extra-quantiles}
and \ref{tab:Sextra} quote for the scenarios $S_4$ and $S_5$ in \eqref{eq:scenarios45},
with the 10th and 90th percentiles.
There the $p_j$'s are $0.1$, $0.25$, $0.5$, $0.75$ and $0.9$, and the sample sizes
$n = 20m + 1$ make the reported quantiles symmetric.
Computed numerically, the limits \eqref{eq:more-quantiles-limits} are
$\kappa_{\mu}(\infty) \approx 1.0322$ and
$\kappa_\sigma(\infty) \approx 1.2036$.
The values remain the same with or without the minimum and the maximum included for
estimation.

\subsection{The limits of the shortcut versions}
\label{app:limits}

This subsection states Proposition~\ref{prop:limits}, the limits of
$n\,\tilde C^2_{\mu,j}(n)$ and $n\,\tilde C^2_{\sigma,j}(n)$ for the shortcut estimators in
Table~\ref{tab:T1}, whose weights are explicit functions of $n$.
Section~\ref{sec:limits} of the main text summarizes the proposition in one paragraph.
Its proof is in \ref{sec:supp-shortcut-proof}.
Their SDFs and inflation factors carry a tilde to distinguish them from those of the BLUE:
$\tilde C_{\mu,j}(n)$, $\tilde C_{\sigma,j}(n)$, $\tilde\kappa_{\mu,j}(n)$ and
$\tilde\kappa_{\sigma,j}(n)$ under $S_j$.

\begin{proposition}[Limits of the shortcut versions]\label{prop:limits}
Let $X_1, \dots, X_n$ be independent $N(\mu, \sigma^2)$ with $\sigma > 0$ and
$n = 4Q + 1$, $Q$ a positive integer, reported at the ranks in
\eqref{eq:fivenumbers}. Let $\tilde\mu$ be the shortcut imputed mean of
\citet{luo2018optimally} and $\tilde\sigma$ the shortcut imputed SD of
\citet{wan2014estimating} under $S_1$ and $S_2$ and of \citet{shi2020optimally} under
$S_3$, as in Table~\ref{tab:T1}, and write $\tilde C_{\mu,j}(n)$ and $\tilde C_{\sigma,j}(n)$ for
their SDFs \eqref{eq:identity} under scenario $S_j$, $j = 1, 2, 3$, and
$\tilde\kappa_{\mu,j}(n)$ and $\tilde\kappa_{\sigma,j}(n)$ for their inflation factors \eqref{eq:kmu}.
Let $z = \Phi^{-1}(3/4)$, $f = \phi(z)$, and $f_0 = \phi(0)$, let $\bSigma$ and $h$ be the
matrix and the constant in \eqref{eq:Sigma} and \eqref{eq:vh-main}, and let
\begin{equation}\label{eq:v-shortcut}
\tilde v=\bm w_\infty'\bSigma\bm w_\infty,\qquad \bm w_\infty=(0.35,0.30,0.35)',
\end{equation}
the quadratic form $\bm w'\bSigma\bm w$ at the limit $\bm w_\infty$ of the shortcut quartile
weights of \citet{luo2018optimally} in Table~\ref{tab:T1}.
As $n \to \infty$,
\begin{equation}\label{eq:limits-mu}
n\,\tilde C^2_{\mu,1}(n) \to \frac{\pi}{2}, \qquad
n\,\tilde C^2_{\mu,j}(n) \to \tilde v \quad (j = 2, 3),
\end{equation}
\begin{equation}\label{eq:limits-sd}
\tilde C^2_{\sigma,1}(n) \asymp (\log n)^{-2}, \qquad
n\,\tilde C^2_{\sigma,j}(n) \to h \quad (j = 2, 3),
\end{equation}
so that $n\,\tilde C^2_{\sigma,1}(n) \to \infty$, and for the inflation factors
\begin{equation}\label{eq:limits-kappa}
\begin{gathered}
\tilde\kappa_{\mu,1}(n) \to \sqrt{\pi/2} \approx 1.2533, \qquad
\tilde\kappa_{\sigma,1}(n) \to \infty, \\
\tilde\kappa_{\mu,j}(n) \to \sqrt{\tilde v} \approx 1.0780, \qquad
\tilde\kappa_{\sigma,j}(n) \to \sqrt{2h} \approx 1.6495 \quad (j = 2, 3).
\end{gathered}
\end{equation}
\end{proposition}
It can be shown that $v$ is the smallest value of $\bm w'\bSigma\bm w$ over the weight
vectors with $\bm w'\ind=1$, as \eqref{eq:v-min} in Remark~\ref{rem:prop-interp-v} states,
and therefore $\tilde v\ge v$.
However, the excess $\tilde v-v$ is only $8.7 \times 10^{-7}$, so for large $n$ the
shortcut imputed mean is as precise as the BLUE for practical purposes.
For the imputed mean under $S_1$ and for the imputed SD, the shortcut versions reach the same
limits as the BLUE.
The proof is in \ref{sec:supp-shortcut-proof}, and Remark~\ref{rem:sdf-versions} below
compares the SDFs of the two versions at every sample size.

\begin{remark}[On the limits and the literature]\label{rem:limits-literature}
The limit $\sqrt{\pi/2}$ of $\kappa_{\mu,1}(n)$ is the classical ratio for the median, read
off the variance $\pi\sigma^2/(2n)$ of its limiting normal law
\citep[Theorem 2]{mosteller1946some}, and the convergence $\SD(q_2)/\SD(\bar X)\to\sqrt{\pi/2}$
itself is a direct result of Lemma~\ref{lem:central} at $p=1/2$.
The BLUE imputed SD under $S_1$ has a standard deviation of order $\sigma/\log n$, against
a standard deviation close to $\sigma/\sqrt{2n}$ for the sample SD $S$, which is why
$\kappa_{\sigma,1}(n)$ diverges.

The constants in $\bSigma$ and the limiting optimal weight behind $v$ are those of
\citet[Theorem 2 and equation (19)]{luo2018optimally}, which they obtained from the
asymptotic normal law of the quartiles.
Our Lemma~\ref{lem:central} supplies the convergence of the moments themselves, which the
asymptotic normal law does not give, and \citet[Theorem 2]{sen1959moments} gives it for the
variance of a single quartile.
For the three quartiles, the large-sample variance formulas of
\citet[equations (4.3) and (4.5) and the display following (5.16)]{ogawa1951contributions}
give $K_1=8\{f^2+(f_0-f)^2\}=1/v$ and $K_2=16z^2f^2=1/h$ in our notation.
Ogawa obtained these constants from the limiting joint normal law.
The proof of Theorem~\ref{thm:blue-limits}, however, requires the limits of the actual
covariances in \eqref{eq:central-limit}, since convergence in distribution alone does
not imply convergence of second moments.
Theorem~\ref{thm:blue-limits}(b) shows that the variances of the finite-sample BLUEs,
multiplied by $n/\sigma^2$, converge to $v$ and $h$, respectively, with or without the
minimum and maximum.

On the imputed SD side, \citet[Theorem~2]{shi2020optimally} give the leading term
$1.3605\,\sigma^2/n$ of the mean squared error, which is the rounded $h\sigma^2/n$, for the
quartile-based estimator.
Their Lemma~2 also gives the approximation $\pi^2/(6\log n)$ of $\Var(Z_{(n)} - Z_{(1)})$
and the order $O\{(n\log n)^{-1/2}\}$ of $\Cov(b - a, q_3 - q_1)$.
The correlation bound used in the proof of Lemma~\ref{lem:range}(v) gives the sharper
order $O\{(n\sqrt{\log n})^{-1}\}$, smaller by a factor $\sqrt n$.
The proof of Theorem~\ref{thm:blue-limits} needs this sharper order.
Otherwise, with $\|\bB_{ec}\| = O\{(n\log n)^{-1/2}\}$, the bound \eqref{eq:cross-small} in
Step 3 of that proof would be of order $(\log n)^{-1}\|\bm x\|^2$, the same order as
$\lambda_{\min}(\bB_e)$ in \eqref{eq:Be-eigen}.
The argument for \eqref{eq:M-eigen} would then not be able to give a lower bound of order
$(\log n)^{-1}$ for the smallest eigenvalue of $\bm M$.
\end{remark}

\begin{remark}[Property and interpretation of $v$]\label{rem:prop-interp-v}
We can interpret $v\sigma^2/n$ as the smallest large-sample variance that a linear
combination of the three quartiles, with weights summing to one, can achieve.
In formulas, let $\bX_c = (X_{(Q+1)}, X_{(2Q+1)}, X_{(3Q+1)})'$ hold the three quartiles,
and let $\bm w$ be a weight vector with $\bm w'\ind = 1$ that does not depend on $n$.
Since $\Var(\bm w'\bX_c) = \sigma^2\,\bm w'\bB_c\bm w$, with $\bB_c = \Cov(\bZ_c)$ and
$n\bB_c \to \bSigma$ by \eqref{eq:Bc-limit},
\[
\Var(\bm w'\bX_c) = \frac{\sigma^2}{n}\,\bm w'\bSigma\bm w + o\Big(\frac{1}{n}\Big).
\]
We call the leading term $\sigma^2\,\bm w'\bSigma\bm w/n$ the large-sample variance of
$\bm w'\bX_c$.
The interpretation holds because the constant $v$ is the minimum of the quadratic form
$\bm w'\bSigma\bm w$ over the weight vectors that sum to one, i.e.,
\begin{equation}\label{eq:v-min}
v=\min_{\bm w:\ \bm w'\ind=1}\ \bm w'\bSigma\bm w.
\end{equation}
To see this, let $\bm w_0 = \bSigma^{-1}\ind/(\ind'\bSigma^{-1}\ind) = v\,\bSigma^{-1}\ind$, so
that $\bSigma\bm w_0 = v\ind$, $\ind'\bm w_0 = 1$, and $\bm w_0'\bSigma\bm w_0 = v$ by
\eqref{eq:vh-main}.
For every $\bm w$ with $\bm w'\ind = 1$, we have $2(\bm w - \bm w_0)'\bSigma\bm w_0
= 2v\,(\bm w - \bm w_0)'\ind = 0$.
Hence
\begin{equation}\label{eq:v-expansion}
\bm w'\bSigma\bm w = \bm w_0'\bSigma\bm w_0 + 2(\bm w - \bm w_0)'\bSigma\bm w_0
 + (\bm w - \bm w_0)'\bSigma(\bm w - \bm w_0)
 = v + (\bm w - \bm w_0)'\bSigma(\bm w - \bm w_0) .
\end{equation}
Since $\bSigma$ is positive definite by Lemma~\ref{lem:central}, $\bm w'\bSigma\bm w \ge v$,
with equality only at $\bm w_0$.

The vector $\bm w_0$ has the form $(w_{q_1}, 1 - 2w_{q_1}, w_{q_1})'$.
Indeed, $\Sigma_{4-j,4-l} = \Sigma_{jl}$ for all $j$ and $l$, so the reversed vector
$(w_{0,3}, w_{0,2}, w_{0,1})'$ also solves $\bSigma\bm w = v\ind$, and this solution is
unique because $\bSigma$ is invertible.
Here $2w_{q_1}\approx0.699$ is the limit of the optimal weight of
\citet[Theorem 2(iv)]{luo2018optimally}.
The shortcut version rounds it to $0.7$, so $\tilde v = \bm w_\infty'\bSigma\bm w_\infty$ in
\eqref{eq:v-shortcut} is the same quadratic form at $\bm w_\infty = (0.35, 0.30, 0.35)'$, and
\eqref{eq:v-expansion} gives
\[
\tilde v - v = (\bm w_\infty - \bm w_0)'\bSigma(\bm w_\infty - \bm w_0).
\]
This difference is quadratic in the small difference of the weights, and it is only
$8.7 \times 10^{-7}$.
\end{remark}

\begin{remark}[Comparisons between SDFs: BLUE vs.\ Wan--Luo--Shi shortcut]\label{rem:sdf-versions}
For the imputed mean, we always have $C_{\mu,j}(n)\le\tilde C_{\mu,j}(n)$ for every $n$ and
$j=1, 2, 3$, because the BLUE has the smallest variance among linear unbiased estimators,
and the Wan--Luo--Shi shortcut imputed means are linear and unbiased
\citep[Theorems 1 to 3, parts (i)]{luo2018optimally}.
For the imputed SD, the shortcut estimator $\tilde\sigma=\wsig'\bX$ in Table~\ref{tab:T1} is biased,
and without correcting the bias, the BLUE might not have a smaller SDF.
As shown in \ref{fig:versions}, the SDFs of the BLUE imputed SD are larger than those
of the shortcut version at small $n$.

The bias of $\tilde\sigma$ is caused by the shortcut weights.
Since $\E\bX=\mu\ind+\sigma\balpha$ and $\wsig'\ind=0$ for all the shortcut weights in
Table~\ref{tab:T1}, the expectation of $\tilde\sigma$ is
\begin{equation}\label{eq:beta}
\E[\tilde\sigma]=\wsig'(\mu\ind+\sigma\balpha)=\beta_j(n)\,\sigma,\qquad
\beta_j(n)=\wsig'\balpha.
\end{equation}
With respect to the scenarios $S_j$, $j=1, 2, 3$, we have
\[
\beta_1(n)=\frac{\xi(n)}{\xi_B(n)},\qquad \beta_2(n)=\frac{\eta(n)}{\eta_B(n)},\qquad
\beta_3(n)=w\,\frac{\xi(n)}{\xi_B(n)}+(1-w)\,\frac{\eta(n)}{\eta_B(n)}.
\]
In general $\beta_j(n)$ differs from one because $\xi_B(n)$ and $\eta_B(n)$ differ
from $\xi(n)$ and $\eta(n)$.
The bias is relatively small, though: over the 40-point grid of the numerical
evaluation, from $n=5$ to $n=1{,}001$, $\{\beta_j(n)-1\}100\%$ runs from
$-1.42\%$ to $+0.44\%$ under $S_1$, from
$-0.44\%$ to $+0.15\%$ under $S_2$ and from
$-1.27\%$ to $+0.20\%$ under $S_3$
(\ref{tab:Sshortcut-bias}).

The corrected estimator $\tilde\sigma/\beta_j(n)$ is linear and unbiased, so its SDF
$\tilde C_{\sigma,j}(n)/\beta_j(n)$ is not smaller than the BLUE SDF
$C_{\sigma,j}(n)$ by the definition of the BLUE.
In fact, we have
\begin{equation*}
C_{\sigma,j}(n)=\frac{\tilde C_{\sigma,j}(n)}{\beta_j(n)}\ \text{ for } j=1,2, \qquad
C_{\sigma,j}(n)\le\frac{\tilde C_{\sigma,j}(n)}{\beta_j(n)}\ \text{ for } j=3.
\end{equation*}

The equality holds under $S_1$ and $S_2$ because $\tilde\sigma/\beta_j(n)$ is the BLUE
itself \citep[equations (31) and (32)]{balakrishnan2022unified}.
Therefore, $\tilde C_{\sigma,j}(n) < C_{\sigma,j}(n)$ if and only if $\beta_j(n)<1$, for
$j=1, 2$.
\ref{fig:versions} shows that this happens at small $n$.
Meanwhile, $\E[\tilde\sigma] = \beta_j(n)\,\sigma < \sigma$ as well.
So a shortcut SDF $\tilde C_{\sigma,j}(n)$ below $C_{\sigma,j}(n)$ reflects a smaller
sampling variance that comes with bias.
Such an SDF does not, by itself, establish a smaller mean squared error.
For the MSE comparisons, see \ref{tab:Sinputs}.

Under $S_3$, $\tilde\sigma/\beta_3(n)$ is in general not the BLUE, because the weight
$w\beta_1(n)/\beta_3(n)$ that it puts on $(b-a)/\xi(n)$ differs from the BLUE weight (i.e.,
the exact-optimal weight of \citet{shi2020optimally} in Table~\ref{tab:T1}).
The relative excess of $\tilde C_{\sigma,3}(n)/\beta_3(n)$ over $C_{\sigma,3}(n)$ is small,
at most $0.051\%$ on the grid (\ref{sec:versions}).
Meanwhile, an SDF of $\tilde\sigma$ below that of the BLUE still means that the bias factor
$\beta_3(n)$ is less than one, since
$\tilde C_{\sigma,3}(n)<C_{\sigma,3}(n)\le\tilde C_{\sigma,3}(n)/\beta_3(n)$ forces
$\beta_3(n)<1$.
\end{remark}
\FloatBarrier

\section{Supplement to Section~\ref{sec:numerical}: numerical results and practical tools}
\label{sec:supp-numerical}\label{sec:supp-comparisons}

This section gives the numerical results that Section~\ref{sec:numerical} of the main text
summarizes, in the detail a reader may want and in the order of that section.
For Section~\ref{sec:results}, it gives the SDFs and the inflation factors of the BLUE at
every sample size of the grid (\ref{sec:supp-grids}), and it shows how much the inflation
falls when the 10th and 90th percentiles are reported as well (\ref{sec:extra-quantiles}).
For Section~\ref{sec:audit}, it shows how far the covariance
approximations of earlier papers depart from the exact entries of $\bB$
(\ref{sec:approximation-entries}) and from the exact SDFs (\ref{sec:approximation-check}),
and how the SDFs change when the Wan--Luo--Shi shortcut weights replace the BLUE weights
(\ref{sec:versions}).
For Section~\ref{sec:formulas}, it gives shortcut formulas for the SDFs of the Wan--Luo--Shi
shortcut estimators and the effect of the definition of the sample quantile
(\ref{sec:supp-tools}).

\subsection{The SDFs and the inflation factors on the full grid}
\label{sec:supp-grids}

\begin{figure}[!htb]\centering
\includegraphics[width=0.62\textwidth]{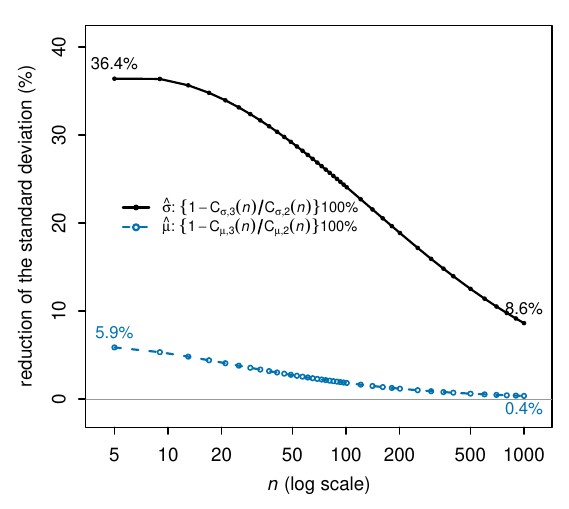}
\caption[Reduction in the standard deviation from adding the minimum and maximum]{Reduction in the standard deviation when the BLUE based on three quartiles ($S_2$) is
replaced by the BLUE based on all five numbers ($S_3$).
The curves show $\{1-C_{\cdot,3}(n)/C_{\cdot,2}(n)\}100\%$ for $\hat\mu$
(dashed) and $\hat\sigma$ (solid).
The endpoint values are labeled.
The larger reduction is for $\hat\sigma$ throughout this grid.}
\label{fig:F2}
\end{figure}

This subsection gives the complete results behind Table~\ref{tab:T2} and
Figure~\ref{fig:F1} of the main text.
\ref{tab:Sgrid-mu} and \ref{tab:Sgrid-sd} give the SDFs and the inflation factors of the
BLUE at every sample size of the grid, for $\hat\mu$ and for $\hat\sigma$.
\ref{fig:F2} then shows how much the minimum and maximum reduce the standard deviation of
the BLUE when they are added to the three quartiles.

\begin{table}[!htbp]\centering\footnotesize\caption[SDF and inflation factor of the BLUE of $\mu$ on the full grid]{The SDF $\cmu$ of the BLUE of $\mu$ (left) and the
inflation factor $\kmu = \cmu\sqrt n$ (right) at every sample size $n = 4Q + 1$ of the
grid, for the three scenarios.}
\label{tab:Sgrid-mu}
\begin{tabular}{r rrr r rrr}
\toprule
$n$ & \multicolumn{3}{c}{$C_\mu(n)$} &  & \multicolumn{3}{c}{$\kappa_\mu(n) = C_\mu(n)\sqrt n$} \\
\cmidrule(lr){2-4}\cmidrule(lr){6-8}
 & $S_1$ & $S_2$ & $S_3$ &  & $S_1$ & $S_2$ & $S_3$ \\
\midrule
5 & 0.45862 & 0.47518 & 0.44721 &  & 1.0255 & 1.0625 & 1.0000 \\
9 & 0.35430 & 0.35663 & 0.33757 &  & 1.0629 & 1.0699 & 1.0127 \\
13 & 0.30175 & 0.29748 & 0.28309 &  & 1.0880 & 1.0726 & 1.0207 \\
17 & 0.26827 & 0.26047 & 0.24894 &  & 1.1061 & 1.0739 & 1.0264 \\
21 & 0.24441 & 0.23453 & 0.22494 &  & 1.1200 & 1.0748 & 1.0308 \\
25 & 0.22622 & 0.21506 & 0.20687 &  & 1.1311 & 1.0753 & 1.0343 \\
29 & 0.21172 & 0.19975 & 0.19261 &  & 1.1401 & 1.0757 & 1.0373 \\
33 & 0.19980 & 0.18731 & 0.18099 &  & 1.1477 & 1.0760 & 1.0397 \\
37 & 0.18975 & 0.17693 & 0.17128 &  & 1.1542 & 1.0762 & 1.0418 \\
41 & 0.18113 & 0.16811 & 0.16300 &  & 1.1598 & 1.0764 & 1.0437 \\
45 & 0.17363 & 0.16048 & 0.15583 &  & 1.1647 & 1.0765 & 1.0453 \\
49 & 0.16701 & 0.15381 & 0.14954 &  & 1.1690 & 1.0767 & 1.0468 \\
53 & 0.16111 & 0.14791 & 0.14396 &  & 1.1729 & 1.0768 & 1.0481 \\
57 & 0.15582 & 0.14263 & 0.13898 &  & 1.1764 & 1.0769 & 1.0492 \\
61 & 0.15102 & 0.13789 & 0.13448 &  & 1.1795 & 1.0769 & 1.0503 \\
65 & 0.14666 & 0.13359 & 0.13040 &  & 1.1824 & 1.0770 & 1.0513 \\
69 & 0.14266 & 0.12966 & 0.12667 &  & 1.1850 & 1.0771 & 1.0522 \\
73 & 0.13897 & 0.12607 & 0.12325 &  & 1.1874 & 1.0771 & 1.0530 \\
77 & 0.13557 & 0.12275 & 0.12009 &  & 1.1896 & 1.0772 & 1.0538 \\
81 & 0.13241 & 0.11969 & 0.11716 &  & 1.1916 & 1.0772 & 1.0545 \\
85 & 0.12946 & 0.11684 & 0.11445 &  & 1.1935 & 1.0772 & 1.0551 \\
89 & 0.12670 & 0.11419 & 0.11191 &  & 1.1953 & 1.0773 & 1.0558 \\
93 & 0.12412 & 0.11171 & 0.10954 &  & 1.1970 & 1.0773 & 1.0563 \\
97 & 0.12169 & 0.10939 & 0.10731 &  & 1.1985 & 1.0773 & 1.0569 \\
101 & 0.11940 & 0.10720 & 0.10522 &  & 1.2000 & 1.0774 & 1.0574 \\
121 & 0.10965 & 0.09795 & 0.09633 &  & 1.2061 & 1.0775 & 1.0596 \\
141 & 0.10197 & 0.09074 & 0.08938 &  & 1.2108 & 1.0775 & 1.0613 \\
161 & 0.09572 & 0.08493 & 0.08375 &  & 1.2146 & 1.0776 & 1.0627 \\
181 & 0.09051 & 0.08010 & 0.07907 &  & 1.2177 & 1.0776 & 1.0638 \\
201 & 0.08607 & 0.07601 & 0.07510 &  & 1.2203 & 1.0777 & 1.0648 \\
253 & 0.07704 & 0.06776 & 0.06706 &  & 1.2254 & 1.0777 & 1.0667 \\
301 & 0.07083 & 0.06212 & 0.06156 &  & 1.2288 & 1.0778 & 1.0680 \\
353 & 0.06555 & 0.05737 & 0.05690 &  & 1.2315 & 1.0778 & 1.0690 \\
401 & 0.06160 & 0.05382 & 0.05342 &  & 1.2336 & 1.0778 & 1.0698 \\
501 & 0.05525 & 0.04815 & 0.04785 &  & 1.2367 & 1.0779 & 1.0710 \\
601 & 0.05053 & 0.04397 & 0.04372 &  & 1.2389 & 1.0779 & 1.0719 \\
701 & 0.04685 & 0.04071 & 0.04051 &  & 1.2405 & 1.0779 & 1.0726 \\
801 & 0.04388 & 0.03809 & 0.03792 &  & 1.2418 & 1.0779 & 1.0731 \\
901 & 0.04140 & 0.03591 & 0.03576 &  & 1.2428 & 1.0779 & 1.0735 \\
1{,}001 & 0.03931 & 0.03407 & 0.03394 &  & 1.2437 & 1.0779 & 1.0738 \\
\midrule
$\infty$ & -- & -- & -- &  & 1.2533 & 1.0780 & 1.0780 \\
\bottomrule
\end{tabular}
 
\end{table}

\clearpage
\begin{landscape}
\begin{table}[p]\centering\small\caption[SDF and inflation factors of the BLUE of $\sigma$ on the full grid]{The SDF $\csd$ of the BLUE of $\sigma$, and three
versions of its inflation factor. The first is against the exact
standard deviation of the sample SD, i.e., $\ksd = \SD(\hsig)/\SD(S) = \csd/\sqrt{1 - \bS^2}$, defined in \eqref{eq:kmu}. The second is against the unbiased $S/\bS$, i.e., $\SD(\hsig)/\SD(S/\bS)=\bS\,\ksd$. The
third is against the common large-sample approximation $\sigma/\sqrt{2n}$ to $\SD(S)$, i.e., $\SD(\hsig)/(\sigma/\sqrt{2n}) = \csd\sqrt{2n}$. Under $S_1$
all three diverge. This page gives the sample sizes up to $n = 97$, and the next
page the larger ones and the limits.}
\label{tab:Sgrid-sd}
\setlength{\tabcolsep}{4pt}
\begin{tabular}{r rrr r rrr r rrr r rrr}
\toprule
$n$ & \multicolumn{3}{c}{$C_\sigma(n)$} &  & \multicolumn{3}{c}{$\kappa_\sigma(n)$ (against $\mathrm{SD}(S)$)} &  & \multicolumn{3}{c}{$b_S(n)\kappa_\sigma(n)$ (against $\mathrm{SD}(S/b_S)$)} &  & \multicolumn{3}{c}{$C_\sigma(n)\sqrt{2n}$ (against $\sigma/\sqrt{2n}$)} \\
\cmidrule(lr){2-4}\cmidrule(lr){6-8}\cmidrule(lr){10-12}\cmidrule(lr){14-16}
 & $S_1$ & $S_2$ & $S_3$ &  & $S_1$ & $S_2$ & $S_3$ &  & $S_1$ & $S_2$ & $S_3$ &  & $S_1$ & $S_2$ & $S_3$ \\
\midrule
5 & 0.37150 & 0.57419 & 0.36513 &  & 1.0888 & 1.6828 & 1.0701 &  & 1.0234 & 1.5818 & 1.0059 &  & 1.1748 & 1.8157 & 1.1546 \\
9 & 0.27200 & 0.40843 & 0.25985 &  & 1.1064 & 1.6614 & 1.0570 &  & 1.0724 & 1.6104 & 1.0245 &  & 1.1540 & 1.7328 & 1.1024 \\
13 & 0.23094 & 0.33440 & 0.21517 &  & 1.1438 & 1.6562 & 1.0657 &  & 1.1203 & 1.6221 & 1.0438 &  & 1.1776 & 1.7051 & 1.0972 \\
17 & 0.20738 & 0.29004 & 0.18910 &  & 1.1827 & 1.6541 & 1.0784 &  & 1.1643 & 1.6285 & 1.0617 &  & 1.2092 & 1.6912 & 1.1026 \\
21 & 0.19166 & 0.25968 & 0.17151 &  & 1.2200 & 1.6530 & 1.0917 &  & 1.2049 & 1.6324 & 1.0782 &  & 1.2421 & 1.6829 & 1.1115 \\
25 & 0.18024 & 0.23722 & 0.15859 &  & 1.2554 & 1.6523 & 1.1046 &  & 1.2424 & 1.6352 & 1.0932 &  & 1.2745 & 1.6774 & 1.1214 \\
29 & 0.17144 & 0.21973 & 0.14857 &  & 1.2888 & 1.6518 & 1.1169 &  & 1.2774 & 1.6371 & 1.1070 &  & 1.3057 & 1.6734 & 1.1315 \\
33 & 0.16440 & 0.20561 & 0.14049 &  & 1.3204 & 1.6515 & 1.1284 &  & 1.3102 & 1.6386 & 1.1197 &  & 1.3356 & 1.6704 & 1.1414 \\
37 & 0.15859 & 0.19391 & 0.13379 &  & 1.3505 & 1.6512 & 1.1393 &  & 1.3411 & 1.6398 & 1.1314 &  & 1.3643 & 1.6681 & 1.1509 \\
41 & 0.15370 & 0.18401 & 0.12811 &  & 1.3791 & 1.6510 & 1.1495 &  & 1.3705 & 1.6407 & 1.1423 &  & 1.3918 & 1.6662 & 1.1601 \\
45 & 0.14949 & 0.17548 & 0.12320 &  & 1.4064 & 1.6509 & 1.1591 &  & 1.3984 & 1.6415 & 1.1525 &  & 1.4182 & 1.6647 & 1.1688 \\
49 & 0.14583 & 0.16804 & 0.11891 &  & 1.4326 & 1.6508 & 1.1681 &  & 1.4251 & 1.6422 & 1.1621 &  & 1.4436 & 1.6635 & 1.1771 \\
53 & 0.14259 & 0.16147 & 0.11511 &  & 1.4577 & 1.6506 & 1.1767 &  & 1.4507 & 1.6427 & 1.1711 &  & 1.4681 & 1.6624 & 1.1851 \\
57 & 0.13971 & 0.15561 & 0.11170 &  & 1.4819 & 1.6506 & 1.1848 &  & 1.4753 & 1.6432 & 1.1795 &  & 1.4917 & 1.6615 & 1.1926 \\
61 & 0.13712 & 0.15035 & 0.10863 &  & 1.5053 & 1.6505 & 1.1925 &  & 1.4990 & 1.6436 & 1.1875 &  & 1.5146 & 1.6607 & 1.1999 \\
65 & 0.13478 & 0.14559 & 0.10584 &  & 1.5279 & 1.6504 & 1.1998 &  & 1.5219 & 1.6440 & 1.1951 &  & 1.5367 & 1.6600 & 1.2068 \\
69 & 0.13264 & 0.14126 & 0.10329 &  & 1.5497 & 1.6504 & 1.2068 &  & 1.5440 & 1.6443 & 1.2023 &  & 1.5582 & 1.6594 & 1.2134 \\
73 & 0.13068 & 0.13729 & 0.10094 &  & 1.5709 & 1.6503 & 1.2134 &  & 1.5655 & 1.6446 & 1.2092 &  & 1.5790 & 1.6588 & 1.2197 \\
77 & 0.12888 & 0.13363 & 0.09877 &  & 1.5915 & 1.6503 & 1.2198 &  & 1.5863 & 1.6448 & 1.2158 &  & 1.5993 & 1.6583 & 1.2257 \\
81 & 0.12721 & 0.13026 & 0.09676 &  & 1.6116 & 1.6502 & 1.2258 &  & 1.6065 & 1.6451 & 1.2220 &  & 1.6191 & 1.6579 & 1.2315 \\
85 & 0.12565 & 0.12712 & 0.09488 &  & 1.6311 & 1.6502 & 1.2317 &  & 1.6262 & 1.6453 & 1.2280 &  & 1.6383 & 1.6575 & 1.2371 \\
89 & 0.12420 & 0.12421 & 0.09313 &  & 1.6501 & 1.6502 & 1.2372 &  & 1.6454 & 1.6455 & 1.2337 &  & 1.6571 & 1.6571 & 1.2425 \\
93 & 0.12285 & 0.12148 & 0.09148 &  & 1.6687 & 1.6501 & 1.2426 &  & 1.6641 & 1.6457 & 1.2392 &  & 1.6754 & 1.6568 & 1.2476 \\
97 & 0.12157 & 0.11893 & 0.08993 &  & 1.6868 & 1.6501 & 1.2478 &  & 1.6824 & 1.6458 & 1.2445 &  & 1.6933 & 1.6565 & 1.2526 \\
\bottomrule
\end{tabular}
 
\end{table}
\begin{table}[p]\centering\small
\setlength{\tabcolsep}{4pt}
\ContinuedFloat
\begin{tabular}{r rrr r rrr r rrr r rrr}
\toprule
$n$ & \multicolumn{3}{c}{$C_\sigma(n)$} &  & \multicolumn{3}{c}{$\kappa_\sigma(n)$ (against $\mathrm{SD}(S)$)} &  & \multicolumn{3}{c}{$b_S(n)\kappa_\sigma(n)$ (against $\mathrm{SD}(S/b_S)$)} &  & \multicolumn{3}{c}{$C_\sigma(n)\sqrt{2n}$ (against $\sigma/\sqrt{2n}$)} \\
\cmidrule(lr){2-4}\cmidrule(lr){6-8}\cmidrule(lr){10-12}\cmidrule(lr){14-16}
 & $S_1$ & $S_2$ & $S_3$ &  & $S_1$ & $S_2$ & $S_3$ &  & $S_1$ & $S_2$ & $S_3$ &  & $S_1$ & $S_2$ & $S_3$ \\
\midrule
101 & 0.12038 & 0.11653 & 0.08847 &  & 1.7045 & 1.6501 & 1.2528 &  & 1.7003 & 1.6460 & 1.2496 &  & 1.7109 & 1.6562 & 1.2574 \\
121 & 0.11528 & 0.10639 & 0.08223 &  & 1.7878 & 1.6500 & 1.2752 &  & 1.7841 & 1.6465 & 1.2725 &  & 1.7934 & 1.6551 & 1.2791 \\
141 & 0.11128 & 0.09851 & 0.07728 &  & 1.8637 & 1.6499 & 1.2943 &  & 1.8604 & 1.6470 & 1.2920 &  & 1.8687 & 1.6543 & 1.2977 \\
161 & 0.10801 & 0.09216 & 0.07322 &  & 1.9337 & 1.6499 & 1.3108 &  & 1.9307 & 1.6473 & 1.3088 &  & 1.9383 & 1.6537 & 1.3139 \\
181 & 0.10528 & 0.08689 & 0.06980 &  & 1.9990 & 1.6498 & 1.3254 &  & 1.9962 & 1.6475 & 1.3235 &  & 2.0031 & 1.6532 & 1.3281 \\
201 & 0.10295 & 0.08244 & 0.06687 &  & 2.0602 & 1.6498 & 1.3383 &  & 2.0577 & 1.6477 & 1.3366 &  & 2.0641 & 1.6529 & 1.3408 \\
253 & 0.09815 & 0.07345 & 0.06082 &  & 2.2046 & 1.6497 & 1.3662 &  & 2.2024 & 1.6481 & 1.3648 &  & 2.2079 & 1.6522 & 1.3682 \\
301 & 0.09481 & 0.06732 & 0.05659 &  & 2.3233 & 1.6497 & 1.3867 &  & 2.3214 & 1.6483 & 1.3855 &  & 2.3262 & 1.6518 & 1.3884 \\
353 & 0.09193 & 0.06215 & 0.05293 &  & 2.4400 & 1.6497 & 1.4050 &  & 2.4383 & 1.6485 & 1.4040 &  & 2.4426 & 1.6514 & 1.4065 \\
401 & 0.08974 & 0.05831 & 0.05016 &  & 2.5392 & 1.6497 & 1.4191 &  & 2.5376 & 1.6486 & 1.4182 &  & 2.5415 & 1.6512 & 1.4205 \\
501 & 0.08616 & 0.05215 & 0.04562 &  & 2.7254 & 1.6496 & 1.4429 &  & 2.7240 & 1.6488 & 1.4421 &  & 2.7274 & 1.6509 & 1.4439 \\
601 & 0.08343 & 0.04761 & 0.04217 &  & 2.8908 & 1.6496 & 1.4612 &  & 2.8896 & 1.6489 & 1.4606 &  & 2.8926 & 1.6506 & 1.4621 \\
701 & 0.08125 & 0.04408 & 0.03944 &  & 3.0408 & 1.6496 & 1.4759 &  & 3.0397 & 1.6490 & 1.4754 &  & 3.0424 & 1.6505 & 1.4767 \\
801 & 0.07945 & 0.04123 & 0.03719 &  & 3.1786 & 1.6496 & 1.4880 &  & 3.1776 & 1.6491 & 1.4875 &  & 3.1801 & 1.6504 & 1.4887 \\
901 & 0.07793 & 0.03888 & 0.03531 &  & 3.3066 & 1.6496 & 1.4982 &  & 3.3057 & 1.6491 & 1.4978 &  & 3.3080 & 1.6503 & 1.4989 \\
1{,}001 & 0.07661 & 0.03688 & 0.03369 &  & 3.4266 & 1.6496 & 1.5070 &  & 3.4257 & 1.6492 & 1.5066 &  & 3.4278 & 1.6502 & 1.5075 \\
\midrule
$\infty$ & -- & -- & -- &  & diverges & 1.6495 & 1.6495 &  & diverges & 1.6495 & 1.6495 &  & diverges & 1.6495 & 1.6495 \\
\bottomrule
\end{tabular}
 \caption[]{Continued: the sample sizes above $n = 97$ and the limits.}
\end{table}

\end{landscape}

\paragraph{Adding the minimum and maximum.}
\ref{fig:F2} compares the BLUE under $S_3$ and $S_2$ on the same normal sampling
model.
The reduction in standard deviation is $\{1-C_{\mu,3}(n)/C_{\mu,2}(n)\}100\%$
for $\hat\mu$ and $\{1-C_{\sigma,3}(n)/C_{\sigma,2}(n)\}100\%$ for $\hat\sigma$.
At $n=5$, the reductions are $5.9\%$ and $36.4\%$.
At $n=1{,}001$, they are $0.4\%$ and $8.6\%$.
Thus, over the grid, the extremes reduce the variability of $\hat\sigma$
more than that of $\hat\mu$.
This is a comparison of these specified estimators, under normality.

\FloatBarrier

\subsection{Adding the 10th and 90th percentiles}
\label{sec:extra-quantiles}

\begin{figure}[htbp]\centering
\includegraphics[width=\textwidth]{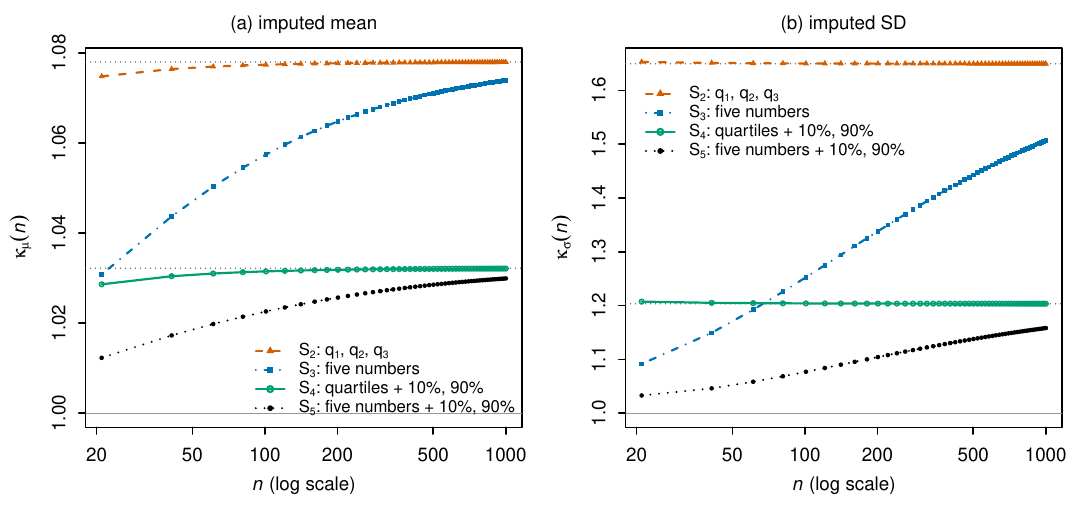}
\caption[Inflation factors of the BLUE with the 10th and 90th percentiles added]{Inflation factors of the BLUE for scenarios $S_4$ and $S_5$.
Panel (a) shows $\kappa_\mu(n)$ and panel (b) $\kappa_\sigma(n)$, one curve per scenario.
The dotted lines are the limits.
Two more quantiles reduce the inflation $\kappa(n)-1$ by more than half for $\hat\mu$ and by
about two-thirds for $\hat\sigma$.}
\label{fig:F4}
\end{figure}

This subsection studies how adding two more percentiles to the reported data would influence
the inflation, which Section~\ref{sec:results} summarizes in two sentences.
In particular, we compare the BLUE under $S_2$ and $S_3$ with the BLUE when the 10th and
90th percentiles are also reported.
The two percentiles are added either to the three quartiles or to the whole five-number
summary, which are Scenarios 5 and 7 of \citet[Section 3.1]{balakrishnan2022unified}.
We call these two scenarios $S_4$ and $S_5$, respectively, and write them as in
\eqref{eq:scenarios123}:
\begin{equation}\label{eq:scenarios45}
\begin{array}{ccl}
S_4&:&\bX=(p_{10},q_1,q_2,q_3,p_{90})',\\
S_5&:&\bX=(a,p_{10},q_1,q_2,q_3,p_{90},b)',
\end{array}
\end{equation}
where $p_{10}$ and $p_{90}$ are the 10th and 90th percentiles.
\ref{fig:F4} shows what these two more percentiles buy, and \ref{tab:Sextra}
lists the values.
The sample sizes are $n=20m+1$ from $21$ to $1{,}001$, for which these
percentiles are single order statistics.

Under $S_4$, the inflation factors are also very stable over $n$, just like under $S_2$.
For $\hat\mu$, the inflation factor is $1.0286$ at $n=21$ and $1.0321$
at $n=1{,}001$, against $S_2$'s values of $1.0748$ and
$1.0779$, respectively.
This means a cut of more than half of the inflation in terms of $\{\kappa_\mu(n)-1\}100\%$,
for example from $7.8\%$ to $3.2\%$ at
$n=1{,}001$.
For $\hat\sigma$, the inflation factor drops from about $1.65$ to about $1.20$ over all $n$
values considered, cutting off about two-thirds of the inflation.
By Corollary~\ref{cor:more-quantiles}, the limits fall from $1.0780$ to
$1.0322$ for $\hat\mu$ and from $1.6495$ to $1.2036$ for $\hat\sigma$, which
is consistent with the finite-$n$ results.

Against $S_3$, the inflation reductions of $S_5$ are also substantial.
For $\hat\mu$, the inflation factor is $1.0123$ at $n=21$ and
$1.0299$ at $n=1{,}001$, against $S_3$'s values of
$1.0308$ and $1.0738$, again a cut of more than half of the
inflation.
For $\hat\sigma$, the inflation factor is $1.0331$ and $1.1584$, against
$1.0917$ and $1.5070$, a cut of about two-thirds.

In all cases, the share of the inflation that the two percentiles cut changes little with
$n$: over the grid, it is $58.8\%$ to $61.7\%$ for $\hat\mu$ and $63.9\%$ to
$69.6\%$ for $\hat\sigma$.
The reductions are larger for $\hat\sigma$ than for $\hat\mu$.
Overall, it would be helpful to add the 10th and 90th percentiles to the reported data in
practice, if feasible.

\begin{table}[!htbp]\centering\scriptsize\caption[Inflation factors of the BLUE with the 10th and 90th percentiles added]{The inflation factors $\kmu$ and $\ksd$ of the BLUE at every sample size
$n = 20m + 1$ from $21$ to $1{,}001$ under $S_2$ to $S_5$ (the values plotted in
\ref{fig:F4}).
Scenarios $S_4$ and $S_5$ add the 10th and 90th percentiles to the three quartiles and to
the five-number summary (Scenarios 5 and 7 of \citet{balakrishnan2022unified}).
The last row gives the limits. The
SDFs follow as $\cmu = \kmu/\sqrt n$ and $\csd = \ksd\sqrt{1 - \bS^2}$ with $\bS$ in
\eqref{eq:bS}.}
\label{tab:Sextra}
\begin{tabular}{r rrrr c rrrr}
\toprule
$n$ & \multicolumn{4}{c}{$\kappa_\mu(n)$} &  & \multicolumn{4}{c}{$\kappa_\sigma(n)$} \\
\cmidrule(lr){2-5}\cmidrule(lr){7-10}
 & $S_2$ & $S_3$ & $S_4$ & $S_5$ &  & $S_2$ & $S_3$ & $S_4$ & $S_5$ \\
\midrule
21 & 1.0748 & 1.0308 & 1.0286 & 1.0123 &  & 1.6530 & 1.0917 & 1.2075 & 1.0331 \\
41 & 1.0764 & 1.0437 & 1.0304 & 1.0173 &  & 1.6510 & 1.1495 & 1.2053 & 1.0463 \\
61 & 1.0769 & 1.0503 & 1.0310 & 1.0198 &  & 1.6505 & 1.1925 & 1.2046 & 1.0586 \\
81 & 1.0772 & 1.0545 & 1.0313 & 1.0214 &  & 1.6502 & 1.2258 & 1.2044 & 1.0687 \\
101 & 1.0774 & 1.0574 & 1.0315 & 1.0226 &  & 1.6501 & 1.2528 & 1.2042 & 1.0771 \\
121 & 1.0775 & 1.0596 & 1.0316 & 1.0235 &  & 1.6500 & 1.2752 & 1.2041 & 1.0842 \\
141 & 1.0775 & 1.0613 & 1.0317 & 1.0242 &  & 1.6499 & 1.2943 & 1.2040 & 1.0903 \\
161 & 1.0776 & 1.0627 & 1.0318 & 1.0248 &  & 1.6499 & 1.3108 & 1.2039 & 1.0956 \\
181 & 1.0776 & 1.0638 & 1.0318 & 1.0253 &  & 1.6498 & 1.3254 & 1.2039 & 1.1003 \\
201 & 1.0777 & 1.0648 & 1.0318 & 1.0257 &  & 1.6498 & 1.3383 & 1.2039 & 1.1044 \\
221 & 1.0777 & 1.0656 & 1.0319 & 1.0260 &  & 1.6498 & 1.3499 & 1.2038 & 1.1082 \\
241 & 1.0777 & 1.0663 & 1.0319 & 1.0263 &  & 1.6497 & 1.3604 & 1.2038 & 1.1115 \\
261 & 1.0777 & 1.0669 & 1.0319 & 1.0266 &  & 1.6497 & 1.3699 & 1.2038 & 1.1146 \\
281 & 1.0778 & 1.0675 & 1.0319 & 1.0269 &  & 1.6497 & 1.3787 & 1.2038 & 1.1174 \\
301 & 1.0778 & 1.0680 & 1.0320 & 1.0271 &  & 1.6497 & 1.3867 & 1.2038 & 1.1200 \\
321 & 1.0778 & 1.0684 & 1.0320 & 1.0273 &  & 1.6497 & 1.3941 & 1.2037 & 1.1224 \\
341 & 1.0778 & 1.0688 & 1.0320 & 1.0275 &  & 1.6497 & 1.4010 & 1.2037 & 1.1246 \\
361 & 1.0778 & 1.0692 & 1.0320 & 1.0277 &  & 1.6497 & 1.4075 & 1.2037 & 1.1267 \\
381 & 1.0778 & 1.0695 & 1.0320 & 1.0278 &  & 1.6497 & 1.4135 & 1.2037 & 1.1286 \\
401 & 1.0778 & 1.0698 & 1.0320 & 1.0280 &  & 1.6497 & 1.4191 & 1.2037 & 1.1304 \\
421 & 1.0778 & 1.0701 & 1.0320 & 1.0281 &  & 1.6496 & 1.4244 & 1.2037 & 1.1321 \\
441 & 1.0778 & 1.0704 & 1.0320 & 1.0282 &  & 1.6496 & 1.4294 & 1.2037 & 1.1337 \\
461 & 1.0778 & 1.0706 & 1.0320 & 1.0283 &  & 1.6496 & 1.4342 & 1.2037 & 1.1352 \\
481 & 1.0778 & 1.0708 & 1.0320 & 1.0284 &  & 1.6496 & 1.4386 & 1.2037 & 1.1367 \\
501 & 1.0779 & 1.0710 & 1.0320 & 1.0285 &  & 1.6496 & 1.4429 & 1.2037 & 1.1380 \\
521 & 1.0779 & 1.0712 & 1.0321 & 1.0286 &  & 1.6496 & 1.4469 & 1.2037 & 1.1393 \\
541 & 1.0779 & 1.0714 & 1.0321 & 1.0287 &  & 1.6496 & 1.4507 & 1.2037 & 1.1405 \\
561 & 1.0779 & 1.0716 & 1.0321 & 1.0288 &  & 1.6496 & 1.4544 & 1.2037 & 1.1417 \\
581 & 1.0779 & 1.0717 & 1.0321 & 1.0289 &  & 1.6496 & 1.4579 & 1.2037 & 1.1428 \\
601 & 1.0779 & 1.0719 & 1.0321 & 1.0290 &  & 1.6496 & 1.4612 & 1.2037 & 1.1438 \\
621 & 1.0779 & 1.0720 & 1.0321 & 1.0290 &  & 1.6496 & 1.4644 & 1.2037 & 1.1449 \\
641 & 1.0779 & 1.0722 & 1.0321 & 1.0291 &  & 1.6496 & 1.4674 & 1.2036 & 1.1458 \\
661 & 1.0779 & 1.0723 & 1.0321 & 1.0292 &  & 1.6496 & 1.4704 & 1.2036 & 1.1468 \\
681 & 1.0779 & 1.0724 & 1.0321 & 1.0292 &  & 1.6496 & 1.4732 & 1.2036 & 1.1477 \\
701 & 1.0779 & 1.0726 & 1.0321 & 1.0293 &  & 1.6496 & 1.4759 & 1.2036 & 1.1485 \\
721 & 1.0779 & 1.0727 & 1.0321 & 1.0293 &  & 1.6496 & 1.4785 & 1.2036 & 1.1493 \\
741 & 1.0779 & 1.0728 & 1.0321 & 1.0294 &  & 1.6496 & 1.4810 & 1.2036 & 1.1501 \\
761 & 1.0779 & 1.0729 & 1.0321 & 1.0294 &  & 1.6496 & 1.4834 & 1.2036 & 1.1509 \\
781 & 1.0779 & 1.0730 & 1.0321 & 1.0295 &  & 1.6496 & 1.4858 & 1.2036 & 1.1516 \\
801 & 1.0779 & 1.0731 & 1.0321 & 1.0295 &  & 1.6496 & 1.4880 & 1.2036 & 1.1524 \\
821 & 1.0779 & 1.0732 & 1.0321 & 1.0296 &  & 1.6496 & 1.4902 & 1.2036 & 1.1531 \\
841 & 1.0779 & 1.0733 & 1.0321 & 1.0296 &  & 1.6496 & 1.4923 & 1.2036 & 1.1537 \\
861 & 1.0779 & 1.0733 & 1.0321 & 1.0297 &  & 1.6496 & 1.4943 & 1.2036 & 1.1544 \\
881 & 1.0779 & 1.0734 & 1.0321 & 1.0297 &  & 1.6496 & 1.4963 & 1.2036 & 1.1550 \\
901 & 1.0779 & 1.0735 & 1.0321 & 1.0297 &  & 1.6496 & 1.4982 & 1.2036 & 1.1556 \\
921 & 1.0779 & 1.0736 & 1.0321 & 1.0298 &  & 1.6496 & 1.5001 & 1.2036 & 1.1562 \\
941 & 1.0779 & 1.0736 & 1.0321 & 1.0298 &  & 1.6496 & 1.5019 & 1.2036 & 1.1568 \\
961 & 1.0779 & 1.0737 & 1.0321 & 1.0299 &  & 1.6496 & 1.5036 & 1.2036 & 1.1573 \\
981 & 1.0779 & 1.0738 & 1.0321 & 1.0299 &  & 1.6496 & 1.5053 & 1.2036 & 1.1578 \\
1{,}001 & 1.0779 & 1.0738 & 1.0321 & 1.0299 &  & 1.6496 & 1.5070 & 1.2036 & 1.1584 \\
\midrule
$\infty$ & 1.0780 & 1.0780 & 1.0322 & 1.0322 &  & 1.6495 & 1.6495 & 1.2036 & 1.2036 \\
\bottomrule
\end{tabular}
 
\end{table}
\FloatBarrier

\subsection{Covariance approximations compared entry by entry}
\label{sec:approximation-entries}

Earlier papers replaced the exact covariance matrix $\bB$ by approximations, because the
exact integrals were considered costly (Section~\ref{sec:moments}).
The exact calculation of $\bB$ is the practical contribution of this paper, so here we
measure how far each of these approximations departs from the exact entries of $\bB$.
We compare the approximations at two levels, which carry different meanings.
The error of an entry of $\bB$ measures the accuracy of the covariance approximation
itself, whereas the error of an SDF measures the effect of substituting that approximation
in the formula for the SDF.
The two errors can differ, so we study them separately: the entries in this subsection and
the SDFs in \ref{sec:approximation-check}.

We consider the following approximations:
\begin{enumerate}
\item[(a)] The large-sample covariances of the sample quartiles and median in
  \citet[Theorem 2 and equation (19)]{luo2018optimally}:
  $\bB_{\rm approx}=\bSigma/n$ with $\bSigma$ in \eqref{eq:Sigma}.
  Because $\bSigma$ gives no values for the minimum and maximum, this
  approximation is applicable to $S_2$, but not to $S_1$ and $S_3$.
\item[(b)] The David--Johnson expansions: Taylor expansions in the ranks that approximate the
  moments of order statistics, in the form given by \citet[Lemma 3.1]{yang2022generalized}.
\item[(c)] The fitted functions given by \citet[equations (43)--(46)]{balakrishnan2022unified}.
  The functions are fitted to simulated covariances at $n=21,41,\ldots,1001$.
  For the ranks $r\le s$, write $p_1=r/n$ and $p_2=s/n$, and
  $R=\{1-4(p_1-0.5)(p_2-0.5)+2|p_1-p_2|^{0.5}\}^{1/2}$.
  The approximate function is
  \begin{equation}\label{eq:bal-cov}
  \Cov(Z_{(r)},Z_{(s)})^{1/4}\approx\Big(\frac R8-0.51\Big)\log\log n+1.3-\frac R{2.8},
  \end{equation}
  except for the variances of the minimum and maximum, which are approximated by
  \begin{equation*}
  \Var(Z_{(1)})^{1/4}=\Var(Z_{(n)})^{1/4}\approx-0.1565\log\log n+0.8949.
  \end{equation*}
  Approximation (c) is for $n\geq21$ only, as in the original paper.
\end{enumerate}

Note that \citet[equations (40)--(42)]{balakrishnan2022unified} also gave the David--Johnson
expansions, to order $(n+2)^{-1}$ only, which we do not use here.
We use instead Lemma 3.1 of \citet{yang2022generalized}, which keeps the terms to order
$(n+2)^{-2}$ for a closer approximation.
Also note that \eqref{eq:bal-cov} corrects the sign of the term $R/2.8$, which equation (45) of
\citet{balakrishnan2022unified} prints as $1.3 + R/2.8$, a typo.
\ref{tab:Saudit-bal} gives the evidence for the correction.

\begin{figure}[!htb]\centering
\includegraphics[width=\textwidth]{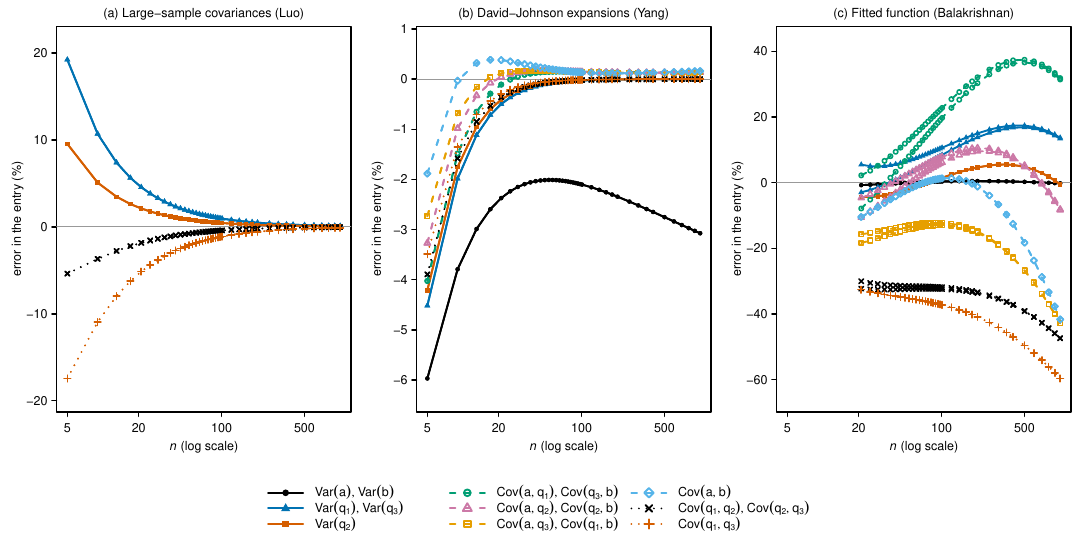}
\caption[Entry errors of the three covariance approximations against the sample size]{Signed error in percent \eqref{eq:entry-error} of the entries of $\bB$ under each
covariance approximation, against the sample size.
One panel per approximation and one curve per entry, with the two entries of a mirrored pair
in the same style (they coincide under Approximations (a) and (b) and differ under (c)).
Approximation (a) gives the entries of the three quartiles only, and Approximation (c) is for
$n\geq21$.
The zero lines indicate agreement, and the vertical
scales differ between panels.
A larger sample does not reduce every error: the errors of Approximation (a) vanish as $n$
grows, whereas those of (b) at the minimum and maximum and those of (c) do not.}
\label{fig:F-entries}
\end{figure}

For each entry of $\bB$ that an approximation supplies, we measure the signed error in
percent
\begin{equation}\label{eq:entry-error}
\left\{\frac{B^{\rm approx}_{rs}}{B_{rs}}-1\right\}100\%,
\end{equation}
where $B_{rs}=\Cov(Z_{(r)},Z_{(s)})$ is the exact entry and $B^{\rm approx}_{rs}$ is its
value under the approximation.
\ref{tab:entry-audit} summarizes these errors.
Each row is one entry of $\bB$ under $S_3$ together with its mirror image, for example
$\Var(a)$ and $\Var(b)$, which are equal in the exact $\bB$, and the entries under $S_1$ and
$S_2$ are among the rows.
Each cell is the range of the error over the sample sizes of the grid at which the
approximation applies.
\ref{fig:F-entries} draws the errors at every sample size of the grid, and
\ref{tab:Saudit-luo} to \ref{tab:Saudit-bal} give them at
$n=5$, $21$, $101$, and $1{,}001$ (from $n=21$ for Approximation (c)).

\begin{table}[htbp]\centering\caption[Ranges of the entry errors of the three covariance approximations]{Range of the signed error in percent \eqref{eq:entry-error} of the entries of $\bB$
under each of the three covariance approximations (a) to (c).
Each row is one entry of $\bB$ under $S_3$ together with its mirror image, labeled by the
reported numbers $a, q_1, q_2, q_3, b$ in \eqref{eq:fivenumbers}.
The range is over the two entries of the row and the sample sizes of the grid at which the
approximation applies: Approximations (a) and (b) apply at all 40 sample
sizes, and Approximation (c) at the 36 sample sizes from $n=21$.
``Not supplied'' means that the approximation has no value for the entry.}
\label{tab:entry-audit}
\small
\begin{tabular}{l lll}
\toprule
entries of $\boldsymbol{B}$ & Approximation (a) & Approximation (b) & Approximation (c) \\
\midrule
$\Var(a)$, $\Var(b)$ & not supplied & $-5.97\%$ to $-2.01\%$ & $-0.75\%$ to $+0.50\%$ \\
$\Var(q_1)$, $\Var(q_3)$ & $+0.09\%$ to $+19.21\%$ & $-4.52\%$ to $0.00\%$ & $-2.95\%$ to $+17.40\%$ \\
$\Var(q_2)$ & $+0.04\%$ to $+9.53\%$ & $-4.21\%$ to $0.00\%$ & $-4.38\%$ to $+5.53\%$ \\
\midrule
$\Cov(a, q_1)$, $\Cov(q_3, b)$ & not supplied & $-4.02\%$ to $+0.15\%$ & $-7.86\%$ to $+37.45\%$ \\
$\Cov(a, q_2)$, $\Cov(q_2, b)$ & not supplied & $-3.27\%$ to $+0.16\%$ & $-10.61\%$ to $+10.54\%$ \\
$\Cov(a, q_3)$, $\Cov(q_1, b)$ & not supplied & $-2.73\%$ to $+0.17\%$ & $-42.83\%$ to $-12.21\%$ \\
$\Cov(a, b)$ & not supplied & $-1.88\%$ to $+0.39\%$ & $-41.64\%$ to $+1.37\%$ \\
$\Cov(q_1, q_2)$, $\Cov(q_2, q_3)$ & $-5.39\%$ to $-0.04\%$ & $-3.89\%$ to $0.00\%$ & $-47.42\%$ to $-30.03\%$ \\
$\Cov(q_1, q_3)$ & $-17.45\%$ to $-0.12\%$ & $-3.49\%$ to $0.00\%$ & $-59.64\%$ to $-32.61\%$ \\
\bottomrule
\end{tabular}
 
\end{table}

Entry by entry, the three approximations differ in where they are accurate, and
\ref{fig:F-entries} shows that a larger sample does not reduce every error.
Approximation (a) is a large-sample approximation: its entries are off by up to
$19.2\%$ at $n=5$, for $\Var(q_1)$ and $\Var(q_3)$, but within
$0.1\%$ at $n=1{,}001$.
Approximation (b) is accurate for the entries of the three quartiles, whose errors are
negative and within $0.50\%$ from $n=21$, but less
accurate at the extremes.
The errors of the variances of the minimum and maximum stay between
$2.0\%$ and $6.0\%$ in absolute value over the whole grid,
and they grow from $2.1\%$ at $n=101$ to
$3.1\%$ at $n=1{,}001$.
Approximation (c) shows the opposite pattern.
Equation (46) of \citet{balakrishnan2022unified}, fitted for the two extreme variances, is within
$0.75\%$ of the exact values, whereas their equations (43) to (45) for the
other entries are off by $-59.6\%$ to $+37.4\%$, and the largest of
these errors, $59.6\%$ in absolute value for $\Cov(q_1, q_3)$, is at
$n=1{,}001$.
At $n=1{,}001$, every entry under Approximation (c) is still off by at least
$0.21\%$.
Under Approximation (c), the two entries of a mirrored pair also differ from each other,
because the coordinates $p_1=r/n$ and $p_2=s/n$ are not symmetric about $1/2$, and
\ref{tab:Saudit-bal} prints both.

\begin{table}[htbp]\centering\small\caption[Entry-by-entry check of Approximation (a)]{Entry-by-entry checks of Approximation (a) in \ref{sec:approximation-entries},
the large-sample covariances of the three quartiles \citep[equation (19)]{luo2018optimally},
against the exact $\bB$.
Each row is one entry of $\bB$ together with its mirror image, for example $\Var(q_1)$ and
$\Var(q_3)$, labeled by the reported numbers $q_1, q_2, q_3$ in \eqref{eq:fivenumbers}.
For the entry of two quartiles at the ranks $r$ and $s$, the large-sample value is
$\Sigma_{rs}/n$, with $\Sigma_{rs}$ the corresponding entry of $\bSigma$ in \eqref{eq:Sigma},
and the two mirrored entries have the same value.
Each cell is the signed error in percent \eqref{eq:entry-error} at the sample size of its
column, and a positive error means that the large-sample value is too large.
Over the whole grid, the largest error in absolute value of every row is at $n=5$.}
\label{tab:Saudit-luo}
\begin{tabular}{l rrrr}
\toprule
entries of $\boldsymbol{B}$ & $n = 5$ & $n = 21$ & $n = 101$ & $n = 1{,}001$ \\
\midrule
$\Var(q_1)$, $\Var(q_3)$ & $+19.21\%$ & $+4.55\%$ & $+0.94\%$ & $+0.09\%$ \\
$\Var(q_2)$ & $+9.53\%$ & $+2.10\%$ & $+0.43\%$ & $+0.04\%$ \\
\midrule
$\Cov(q_1, q_2)$, $\Cov(q_2, q_3)$ & $-5.39\%$ & $-1.85\%$ & $-0.42\%$ & $-0.04\%$ \\
$\Cov(q_1, q_3)$ & $-17.45\%$ & $-5.15\%$ & $-1.13\%$ & $-0.12\%$ \\
\bottomrule
\end{tabular}
 
\end{table}

\begin{table}[htbp]\centering\small\caption[Entry-by-entry check of Approximation (b)]{Entry-by-entry checks of Approximation (b) in \ref{sec:approximation-entries},
the David--Johnson expansions of \citet[Lemma 3.1]{yang2022generalized}, against the exact
$\bB$.
Each row is one entry of $\bB$ under $S_3$ together with its mirror image, for example
$\Var(a)$ and $\Var(b)$, labeled by the reported numbers $a, q_1, q_2, q_3, b$ in
\eqref{eq:fivenumbers}.
The expansions give the two mirrored entries the same value, and the entries under $S_1$ and
$S_2$ are among the rows.
Each cell is the signed error in percent \eqref{eq:entry-error} at the sample size of its
column.
Over the whole grid, the largest error in absolute value of every row is at $n=5$.
The errors of the six entries of the three quartiles are negative and within
$0.50\%$ from $n=21$, whereas those of the variances of the
minimum and maximum stay between $2.0\%$ and $6.0\%$ in
absolute value.}
\label{tab:Saudit-yang}
\begin{tabular}{l rrrr}
\toprule
entries of $\boldsymbol{B}$ & $n = 5$ & $n = 21$ & $n = 101$ & $n = 1{,}001$ \\
\midrule
$\Var(a)$, $\Var(b)$ & $-5.97\%$ & $-2.37\%$ & $-2.10\%$ & $-3.07\%$ \\
$\Var(q_1)$, $\Var(q_3)$ & $-4.52\%$ & $-0.50\%$ & $-0.03\%$ & $0.00\%$ \\
$\Var(q_2)$ & $-4.21\%$ & $-0.41\%$ & $-0.02\%$ & $0.00\%$ \\
\midrule
$\Cov(a, q_1)$, $\Cov(q_3, b)$ & $-4.02\%$ & $-0.11\%$ & $+0.15\%$ & $+0.14\%$ \\
$\Cov(a, q_2)$, $\Cov(q_2, b)$ & $-3.27\%$ & $+0.04\%$ & $+0.15\%$ & $+0.13\%$ \\
$\Cov(a, q_3)$, $\Cov(q_1, b)$ & $-2.73\%$ & $+0.11\%$ & $+0.14\%$ & $+0.13\%$ \\
$\Cov(a, b)$ & $-1.88\%$ & $+0.38\%$ & $+0.13\%$ & $+0.16\%$ \\
$\Cov(q_1, q_2)$, $\Cov(q_2, q_3)$ & $-3.89\%$ & $-0.36\%$ & $-0.02\%$ & $0.00\%$ \\
$\Cov(q_1, q_3)$ & $-3.49\%$ & $-0.29\%$ & $-0.01\%$ & $0.00\%$ \\
\bottomrule
\end{tabular}
 
\end{table}

\begin{table}[htbp]\centering\small\caption[Entry-by-entry check of Approximation (c)]{Entry-by-entry checks of Approximation (c) in \ref{sec:approximation-entries},
the function fitted by \citet[equations (43)--(46)]{balakrishnan2022unified}, against the exact
$\bB$.
Each row is one entry of $\bB$ under $S_3$, labeled by the reported numbers
$a, q_1, q_2, q_3, b$ in \eqref{eq:fivenumbers}, with its mirror image in the next row, for
example $\Var(a)$ and $\Var(b)$, which are equal in the exact $\bB$.
The two entries of a pair differ under Approximation (c), because the coordinates $p_1=r/n$
and $p_2=s/n$ are not symmetric about $1/2$.
The second column names the equations of \citet{balakrishnan2022unified} that give the entry:
their equation (46) for the variances of the minimum and maximum, and their equations (43) to
(45), that is, \eqref{eq:bal-cov}, for the other entries.
Each cell is the signed error in percent \eqref{eq:entry-error} at the sample size of its
column, within the range of their fit.
With their equation (45) as printed, $1.3 + R/2.8$, in place of the corrected $1.3 - R/2.8$ in
\eqref{eq:bal-cov}, every entry given by their equations (43) to (45) is off by at least
$2.0 \times 10^{3}\%$ over the 36 sample sizes from $n=21$, which
indicates a typo in the sign.
The corrected sign also agrees with their Figure 7, which shows a value of about $0.95$ at
$p_1=p_2=1/2$, where the minus sign gives $0.94$ and the printed sign
$1.66$.}
\label{tab:Saudit-bal}
\begin{tabular}{l c rrr}
\toprule
entry of $\boldsymbol{B}$ & their equations & $n = 21$ & $n = 101$ & $n = 1{,}001$ \\
\midrule
$\Var(a)$ & (46) & $-0.75\%$ & $+0.37\%$ & $-0.21\%$ \\
$\Var(b)$ & (46) & $-0.75\%$ & $+0.37\%$ & $-0.21\%$ \\
$\Var(q_1)$ & (43)--(45) & $-2.95\%$ & $+8.47\%$ & $+13.41\%$ \\
$\Var(q_3)$ & (43)--(45) & $+5.48\%$ & $+10.65\%$ & $+13.69\%$ \\
$\Var(q_2)$ & (43)--(45) & $-4.38\%$ & $+1.49\%$ & $-0.56\%$ \\
\midrule
$\Cov(a, q_1)$ & (43)--(45) & $-7.86\%$ & $+19.71\%$ & $+31.42\%$ \\
$\Cov(q_3, b)$ & (43)--(45) & $+2.22\%$ & $+22.76\%$ & $+31.85\%$ \\
$\Cov(a, q_2)$ & (43)--(45) & $-10.61\%$ & $+6.13\%$ & $-8.35\%$ \\
$\Cov(q_2, b)$ & (43)--(45) & $-4.63\%$ & $+7.84\%$ & $-8.15\%$ \\
$\Cov(a, q_3)$ & (43)--(45) & $-18.39\%$ & $-12.96\%$ & $-42.83\%$ \\
$\Cov(q_1, b)$ & (43)--(45) & $-15.72\%$ & $-12.25\%$ & $-42.76\%$ \\
$\Cov(a, b)$ & (43)--(45) & $-10.46\%$ & $+1.30\%$ & $-41.64\%$ \\
$\Cov(q_1, q_2)$ & (43)--(45) & $-32.30\%$ & $-32.40\%$ & $-47.42\%$ \\
$\Cov(q_2, q_3)$ & (43)--(45) & $-30.03\%$ & $-31.85\%$ & $-47.36\%$ \\
$\Cov(q_1, q_3)$ & (43)--(45) & $-32.61\%$ & $-37.24\%$ & $-59.64\%$ \\
\bottomrule
\end{tabular}
 
\end{table}
\FloatBarrier

\subsection{Covariance approximations compared on the SDFs}
\label{sec:approximation-check}

Here we measure how much each approximation in \ref{sec:approximation-entries} would
change the SDFs of the BLUE.
Specifically, denoting by $\bB_{\rm approx}$ the covariance matrix obtained by an approximate
calculation, we compute the SDFs in \eqref{eq:sdf-blue} with $\bB_{\rm approx}$ in place of
$\bB$:
\begin{equation*}
C_{\mu,{\rm approx}}(n)=\frac{1}{\sqrt{\ind'\bB_{\rm approx}^{-1}\ind}},\qquad
C_{\sigma,{\rm approx}}(n)=\frac{1}{\sqrt{\balpha'\bB_{\rm approx}^{-1}\balpha}}.
\end{equation*}
Unless specified otherwise, we keep the exact $\balpha$, so that any difference in an SDF is
attributable to the covariance approximation.
The full estimation procedures of the cited papers may also approximate $\balpha$, which adds
error beyond what we measure here.
For $\hat\mu$ and for $\hat\sigma$, we measure the signed error in percent
\begin{equation}\label{eq:approximation-error}
\left\{\frac{C_{\rm approx}(n)}{C(n)}-1\right\}100\%.
\end{equation}

The signed relative errors in \eqref{eq:approximation-error} of the SDFs are summarized in
\ref{tab:factor-audit} and visualized across sample sizes in Figure~\ref{fig:F3} of the main
text.
Approximation (a) improves as $n$ grows, but can be inaccurate in small samples.
At $n=5$ under $S_2$, its signed errors are $+1.5\%$ for $\hat\mu$ and
$+23.8\%$ for $\hat\sigma$.
The errors of Approximation (b) are negative in every scenario and at every sample size, and
reach $3.5\%$ in absolute value (at $n=5$).
Approximation (b) is more accurate in the center than at the extremes.
Under $S_2$ its errors are within $0.31\%$ from $n=21$, whereas its
error in $C_{\sigma,1}(n)$ remains negative throughout the grid, with absolute error at
least $1.02\%$.
Approximation (c) is within $0.25\%$ for $\hat\sigma$ under $S_1$.
Its errors for $\hat\mu$, and for $\hat\sigma$ under $S_2$ and $S_3$, are larger.
Under $S_2$, for example, they range from $-10.9\%$ to $-6.1\%$ for
$\hat\mu$ and from $+9.9\%$ to $+23.1\%$ for $\hat\sigma$.
Under $S_1$, the range alone determines the imputed SD, whereas the median dominates
the precision of the imputed mean as $n$ grows.
Under $S_2$ only the quartiles are reported.
Under $S_3$ the quartiles contribute precision of order $n$, compared with order $\log n$
for $\hat\mu$ and $(\log n)^2$ for $\hat\sigma$ from the extremes
(Section~\ref{sec:limits}).

\begin{table}[htbp]\centering
\caption[Ranges of the SDF errors of the BLUE under the three covariance approximations]{Range of the signed error in percent \eqref{eq:approximation-error} of the SDFs
of the BLUE under each of the three covariance approximations (a) to (c).
The range is over the sample sizes of the grid at which the approximation applies:
Approximations (a) and (b) apply at all 40 sample sizes, and Approximation (c)
at the 36 sample sizes from $n=21$.
``Not supplied'' means that the approximation has no value for an entry of $\bB$ that the
scenario needs.}
\label{tab:factor-audit}
\small
\setlength{\tabcolsep}{4pt}%
\begin{tabular}{>{\raggedright\arraybackslash}p{5.0cm} l lll}
\toprule
Covariance approximations & SDF & $S_1$ & $S_2$ & $S_3$ \\
\midrule
(a) Large-sample covariances \citep{luo2018optimally} & $C_\mu(n)$ & not supplied & $+0.01\%$ to $+1.45\%$ & not supplied \\
 & $C_\sigma(n)$ & not supplied & $+0.10\%$ to $+23.78\%$ & not supplied \\
\midrule
(b) David--Johnson expansions \citep{yang2022generalized} & $C_\mu(n)$ & $-2.19\%$ to $-0.02\%$ & $-2.07\%$ to $0.00\%$ & $-2.09\%$ to $-0.01\%$ \\
 & $C_\sigma(n)$ & $-3.45\%$ to $-1.02\%$ & $-2.78\%$ to $0.00\%$ & $-3.28\%$ to $-0.26\%$ \\
\midrule
(c) Fitted function \citep{balakrishnan2022unified} & $C_\mu(n)$ & $-2.19\%$ to $+2.67\%$ & $-10.88\%$ to $-6.12\%$ & $-10.73\%$ to $-5.60\%$ \\
 & $C_\sigma(n)$ & $-0.20\%$ to $+0.25\%$ & $+9.86\%$ to $+23.06\%$ & $+2.12\%$ to $+18.02\%$ \\
\bottomrule
\end{tabular}
 
\end{table}

We also studied the influence of the covariance approximations on the SDFs of the
Wan--Luo--Shi shortcut estimators, $\tilde C_\mu(n)$ and $\tilde C_\sigma(n)$, when
$\bB_{\rm approx}$ replaces $\bB$ in $\sqrt{\bm w'\bB\bm w}$ in \eqref{eq:identity}, with the
shortcut weights $\bm w$ held fixed.
\ref{tab:Saudit-shortcut} gives the results in the same format as
\ref{tab:factor-audit}.
The errors are very similar to those for the BLUE: the signed errors
\eqref{eq:approximation-error} of the two versions differ by at most 1.88\%.

\begin{table}[htbp]\centering\small\caption[Ranges of the SDF errors of the shortcut versions under the three covariance approximations]{The comparison in \ref{tab:factor-audit} for the shortcut versions in
Table~\ref{tab:T1}. Each cell gives the range of the signed error in percent of the
SDF $\tilde C_\mu(n)$ or $\tilde C_\sigma(n)$ when $\bB_{\rm approx}$ replaces
$\bB$ in $\sqrt{\bm w'\bB\bm w}$ in \eqref{eq:identity}, with the shortcut weights $\bm w$
held fixed. The approximations, the sample sizes, and ``not supplied'' are as in
\ref{tab:factor-audit}. Over all cells, the error differs from that of the BLUE by at
most 1.88\% (Approximation (c), the imputed SD, $S_3$, $n = 301$).}
\label{tab:Saudit-shortcut}
\setlength{\tabcolsep}{4pt}%
\begin{tabular}{>{\raggedright\arraybackslash}p{5.0cm} l lll}
\toprule
Covariance approximations & SDF & $S_1$ & $S_2$ & $S_3$ \\
\midrule
(a) Large-sample covariances \citep{luo2018optimally} & $\tilde C_\mu(n)$ & not supplied & $+0.01\%$ to $+1.68\%$ & not supplied \\
 & $\tilde C_\sigma(n)$ & not supplied & $+0.10\%$ to $+23.78\%$ & not supplied \\
\midrule
(b) David--Johnson expansions \citep{yang2022generalized} & $\tilde C_\mu(n)$ & $-2.18\%$ to $-0.03\%$ & $-2.07\%$ to $0.00\%$ & $-2.08\%$ to $-0.01\%$ \\
 & $\tilde C_\sigma(n)$ & $-3.45\%$ to $-1.02\%$ & $-2.78\%$ to $0.00\%$ & $-3.24\%$ to $-0.27\%$ \\
\midrule
(c) Fitted function \citep{balakrishnan2022unified} & $\tilde C_\mu(n)$ & $-2.18\%$ to $+2.67\%$ & $-10.25\%$ to $-5.71\%$ & $-10.14\%$ to $-5.23\%$ \\
 & $\tilde C_\sigma(n)$ & $-0.20\%$ to $+0.25\%$ & $+9.97\%$ to $+23.06\%$ & $+2.54\%$ to $+19.15\%$ \\
\bottomrule
\end{tabular}
 
\end{table}

The approximations change the point estimators far less than they change the SDFs, and
\ref{tab:Sinputs} sets the two effects side by side.
The BLUE weights computed from the David--Johnson $\balpha$ and $\bB$ of Approximation (b), or
from $\balpha$ by equation (40) of \citet{balakrishnan2022unified} with the $\bB$ of
Approximation (c), and the shortcut versions in Table~\ref{tab:T1}, lose at most
$0.77\%$ of the exact BLUE's variance for $\hat\mu$ and $4.0\%$
for $\hat\sigma$, in mean squared error, whereas the same approximations of $\bB$ put the SDFs
off by up to $23\%$.
What the exact calculation buys is therefore the standard error, not the point estimate.

\begin{table}[htbp]\centering\small\caption[Effects of the shortcut weights and the approximate moments on the point estimators and on the SDFs]{The effect of the shortcut weights and the approximations of the moments of the order
statistics on the point estimators, beside their effect on the SDFs.
The three value columns are (A) the Wan--Luo--Shi shortcut weights given in Table~\ref{tab:T1}
with $\bB$ calculated exactly, (B) the BLUE weights \eqref{eq:blue-weights} with $\balpha$ and
$\bB$ calculated by Approximation (b) in \ref{sec:approximation-entries} (i.e., the
David--Johnson expansions of $\balpha$ and $\bB$ of \citet[Lemma 3.1]{yang2022generalized}),
and (C) the BLUE weights computed from $\balpha$ by equation (40) and $\bB$ by equations (43) to
(46) of \citet{balakrishnan2022unified} (Approximation (c)).
Every quantity is computed relative to the BLUE with exact $\balpha$ and $\bB$, and is
the largest absolute value over the 40-point grid and the three scenarios (the
Balakrishnan inputs column for $n \ge 21$ only).
The MSE loss of an estimator with weights $\bm w$ equals
$\{(\bm w'\bB\bm w + b^2)/(\bm w^{\star\prime}\bB\bm w^\star) - 1\}100\%$, where $\bm w^\star$
is the exact BLUE weight vector and $b$ is the bias in units of $\sigma$, $b = \wmu'\balpha$ for
the $\mu$ estimators and $b = \wsig'\balpha - 1$ for the $\sigma$ estimators.
A negative MSE loss indicates a smaller MSE than that of the exact BLUE, which can be caused by
a biased imputed SD.
The bias row of $\hat{\sigma}$ is $|b|100\%$.
The $\hat{\mu}$ estimators of the first two columns are unbiased because their weights
are symmetric.
In the Balakrishnan inputs column, the approximation to $\balpha$ uses $r/(n+1)$ and
retains antisymmetry, but the fitted $\bB$ uses $r/n$ and can give unequal weights to
mirrored ranks.
Writing $\balpha_{\rm approx}$ for the approximate $\balpha$, we have
$\wmu'\balpha_{\rm approx}=0$, so $b=\wmu'(\balpha-\balpha_{\rm approx})$.
The absolute bias reaches $0.017\%$ of $\sigma$.
The SDF error is the absolute relative error in percent, with the exact BLUE's SDF as
the reference. For the two approximate-input columns it is
$|\{C_{\rm approx}(n)/C(n) - 1\}|100\%$ in \eqref{eq:approximation-error}, the SDF of the BLUE
evaluated with the approximate $\bB$ and the exact $\balpha$, so that its largest values over
the scenarios are the largest entries in \ref{tab:factor-audit} (the shortcut version's
SDFs under the same approximate $\bB$ are in \ref{tab:Saudit-shortcut}). For the
Wan--Luo--Shi shortcut version, it is $|\Delta_C(n)|$ in \eqref{eq:version-difference}, i.e.,
the SDF of the shortcut estimator, computed with the exact $\bB$, against the BLUE's.}
\label{tab:Sinputs}
\begin{tabular}{lrrr}
\toprule
largest absolute value & shortcut version & David--Johnson inputs & Balakrishnan inputs \\
\midrule
$\hat\mu$: MSE loss of the estimator & 0.029\% & 0.0078\% & 0.77\% \\
$\hat\mu$: error of the SDF & 0.014\% & 2.2\% & 11\% \\
\midrule
$\hat\sigma$: MSE loss of the estimator & 2.7\% & 0.72\% & 4.0\% \\
$\hat\sigma$: bias of the estimator & 1.4\% & 0.36\% & 1.3\% \\
$\hat\sigma$: error of the SDF & 1.4\% & 3.5\% & 23\% \\
\bottomrule
\end{tabular}
 
\end{table}
\FloatBarrier

\subsection{Shortcut versions compared with the BLUE}
\label{sec:versions}

\begin{figure}[htbp]\centering
\includegraphics[width=\textwidth]{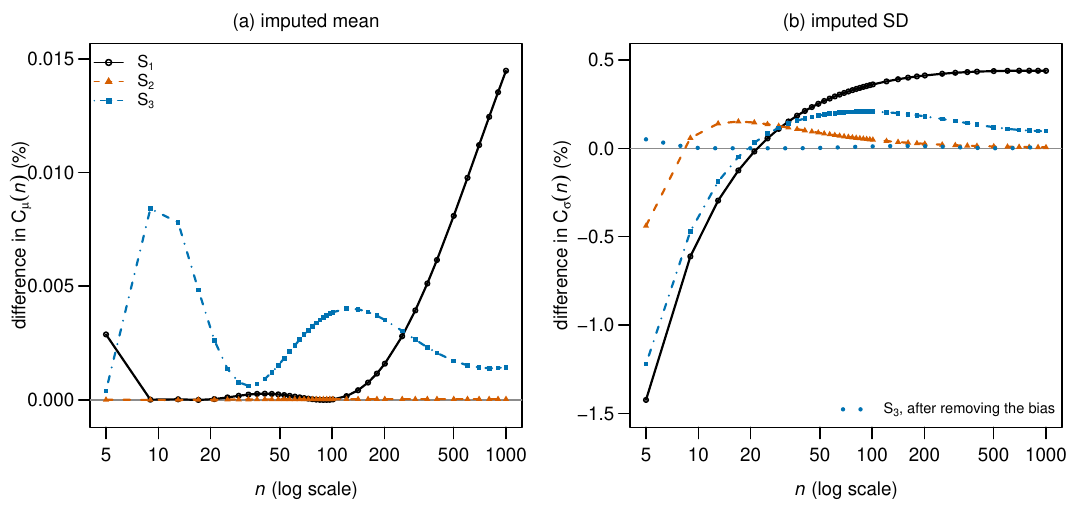}
\caption[SDFs of the shortcut versions against the BLUE]{Signed relative differences in percent, $\Delta_C(n)$, between the SDFs of the
shortcut versions and the BLUE.
Panel (a) is for $\hat\mu$ and panel (b) for $\hat\sigma$, with the reference line at zero but
different vertical scales.
The horizontal axis is on the same 40-point grid as
Figure~\ref{fig:F1}.
The dotted curve in panel (b) shows $\Delta_C(n)$ under $S_3$ after the bias of the
shortcut imputed SD is removed.}
\label{fig:versions}
\end{figure}

Here we measure how the SDFs in \eqref{eq:identity} change relative to the BLUE when a study
applies the Wan--Luo--Shi shortcut weights, while keeping the covariance matrix $\bB$
calculated exactly in both versions.
For simplicity, denote the SDF by $C(n)$ for the BLUE and by $\tilde C(n)$ for the shortcut
version, for both $\hat\mu$ and $\hat\sigma$.
Define the signed relative difference in percent
\begin{equation}\label{eq:version-difference}
\Delta_C(n)=\left\{\frac{\tilde C(n)}{C(n)}-1\right\}100\%,
\end{equation}
which also applies to the corresponding inflation factors, because both versions are divided
by the same $\SD(\bar X)$ or $\SD(S)$.
\ref{fig:versions} presents \eqref{eq:version-difference} on the full grid.

A few interesting patterns can be seen from the figure.
Regarding the case of $\hat\mu$, the two versions have practically the same SDFs.
The largest excess of $\tilde C_\mu(n)$ over $C_\mu(n)$ is $0.014\%$ ($S_1$, $n = 1{,}001$).
The difference $\Delta_C(n)$ is non-negative because both versions are linear unbiased
estimators of $\mu$, and thus the BLUE by its definition has an equal or smaller standard
deviation (and thus SDF) than the shortcut version.

Regarding the case of $\hat\sigma$, $\Delta_C(n)$ ranges from $-1.42\%$ ($S_1$, $n = 5$) to
$+0.44\%$ ($S_1$, $n = 801$).
The standard deviation (and thus SDF) of the shortcut version can be smaller because the
shortcut imputed SDs are biased in general, and \ref{tab:Sshortcut-bias} gives their
relative bias.
As clarified in Remark~\ref{rem:sdf-versions} in \ref{app:limits}, under $S_1$ and
$S_2$, removing the bias by dividing the shortcut imputed SD by $\beta_j(n)$, the ratio of
its expectation to $\sigma$, makes it exactly the same as the BLUE.
Under $S_3$, the corresponding bias removal also substantially reduces the discrepancy
between the SDFs of the two versions, giving at most $0.051\%$ difference
($n = 5$), as shown by the dotted curve in panel (b) of \ref{fig:versions}.

Due to the bias, a smaller shortcut SDF alone does not imply a smaller mean squared error
(MSE).
\ref{tab:Sinputs} gives the numerical comparisons between the MSEs of the shortcut
version and the BLUE over the same grid of $n$ values from $5$ to
$1{,}001$.
For $\hat\mu$, the two MSEs differ by at most $0.029\%$, and for $\hat\sigma$ by at
most $2.7\%$.
Overall, the shortcut version is close to the BLUE.

\begin{table}[htbp]\centering\footnotesize\caption[Relative bias of the shortcut imputed SDs]{The relative bias of the shortcut imputed SDs in Table~\ref{tab:T1} in percent,
$\{\beta_j(n) - 1\}100\%$ with $\beta_j(n) = \E[\tilde\sigma]/\sigma$ as in \eqref{eq:beta},
Wan's under $S_1$ and $S_2$ and Shi's under $S_3$, at four sample sizes and at its smallest
and largest values over the 40-point grid, with the $n$ at which each occurs in
parentheses.
The bias arises from using $\xi_B(n)$ and $\eta_B(n)$ in place of $\xi(n)$ and $\eta(n)$.}
\label{tab:Sshortcut-bias}
\begin{tabular}{r rrr}
\toprule
$n$ & \multicolumn{3}{c}{shortcut imputed SD: $\{\beta_j(n) - 1\}100\%$} \\
\cmidrule(lr){2-4}
 & $S_1$ & $S_2$ & $S_3$ \\
\midrule
5 & -1.42\% & -0.44\% & -1.27\% \\
13 & -0.30\% & +0.14\% & -0.19\% \\
101 & +0.36\% & +0.05\% & +0.20\% \\
1{,}001 & +0.44\% & +0.01\% & +0.09\% \\
\midrule
min & -1.42\% (5) & -0.44\% (5) & -1.27\% (5) \\
max & +0.44\% (801) & +0.15\% (17) & +0.20\% (81) \\
\bottomrule
\end{tabular}
 
\end{table}
\FloatBarrier

\subsection{Formulas for the SDFs of the Wan--Luo--Shi shortcut estimators, and the definition of the sample quantile}
\label{sec:supp-tools}

This subsection supports Section~\ref{sec:formulas} of the main text with two tables.
\ref{tab:Sshortcut} gives shortcut formulas for the SDFs of the Wan--Luo--Shi shortcut
estimators.
These formulas have the forms in \eqref{eq:CnForm} and are fitted in the same way as the
formulas in Table~\ref{tab:T3} for the BLUE.
Here and in Table~\ref{tab:T3}, the fitted constants are rounded to two decimals by taking,
among the two-decimal values near the fit, the set with the smallest maximum relative error
over the grid.
\ref{tab:Squantile-types} shows how much the definition of the sample quantile changes the
exact SDFs at sample sizes not of the form $4Q+1$.

\begin{table}[htbp]\centering\caption[Shortcut formulas for the SDFs of the Wan--Luo--Shi shortcut estimators]{Shortcut formulas for the SDFs $\tilde C_\mu(n)$ and $\tilde C_\sigma(n)$ of the
shortcut versions in Table~\ref{tab:T1}, for a reader without the accompanying R package,
which computes the exact factors at every sample size (Section~\ref{sec:formulas}). The formulas have the forms of those in Table~\ref{tab:T3} for the
BLUE and are fitted in the same way, by minimizing the maximum relative error on the full
40-point grid from $n = 5$ to $n = 1{,}001$. The errors are the maximum absolute
relative errors against numerical evaluation of the exact integrals, using the displayed
constants, on that grid and at the sample sizes 2{,}001, 5{,}001, and 10{,}001 beyond it. The errors hold at the
stated sample sizes and are not bounds for other sample sizes or quartile conventions.}
\label{tab:Sshortcut}
\begin{tabular}{l l r r}
\toprule
SDF & shortcut formula & max.\ error, grid & beyond the grid \\
\midrule
$\tilde C_{\mu,1}(n)$ & $1.2533/\sqrt{n + 2.00\log n - 0.80}$ & 0.34\% & 0.058\% \\
$\tilde C_{\mu,2}(n)$ & $1.0780/\sqrt{n + 0.14}$ & 0.065\% & 0.002\% \\
$\tilde C_{\mu,3}(n)$ & $1.0780/\sqrt{n + 0.83\log n - 0.56}$ & 0.33\% & 0.080\% \\
\midrule
$\tilde C_{\sigma,1}(n)$ & $0.87/(\log n + 0.42)^{1.22}$ & 0.49\% & 2.10\% \\
$\tilde C_{\sigma,2}(n)$ & $1.1664/\sqrt{n - 0.84}$ & 0.11\% & 0.001\% \\
$\tilde C_{\sigma,3}(n)$ & $1.1664/\sqrt{n + 5.19(\log n)^2 - 10.20\log n + 8.52}$ & 0.43\% & 0.27\% \\
\bottomrule
\end{tabular}
 
\end{table}

\begin{table}[htbp]\centering\caption[Spread of the exact SDFs over the nine definitions of the sample quantile]{The spread of the exact SDFs of the BLUE over the nine definitions of the sample
quantile in R's \code{quantile()}, $\{\max/\min - 1\}100\%$, at three sample sizes not of the
form $4Q + 1$. Under $S_1$ only the median of an even sample is interpolated.}
\label{tab:Squantile-types}
\begin{tabular}{lrrr}
\toprule
Scenario & $n$ & $C_\mu(n)$ & $C_\sigma(n)$ \\
\midrule
S1 & 20 & 1.47\% & 0.02\% \\
S1 & 40 & 0.91\% & 0.01\% \\
S1 & 100 & 0.43\% & 0.00\% \\
S2 & 20 & 1.58\% & 6.67\% \\
S2 & 40 & 0.81\% & 3.40\% \\
S2 & 100 & 0.33\% & 1.37\% \\
S3 & 20 & 0.96\% & 1.28\% \\
S3 & 40 & 0.61\% & 1.02\% \\
S3 & 100 & 0.29\% & 0.63\% \\
\bottomrule
\end{tabular}
 
\end{table}
\FloatBarrier

\section{Supplement to Section~\ref{sec:illustration}: details of the real-data meta-analyses}
\label{sec:supp-examples}

This section gives the formulas behind the two meta-analyses in
Section~\ref{sec:illustration}: the skewness test that screens the studies, the effect
estimate $y_i$ of study $i$ with its variance $v_i$ under the naive and the exact methods,
the REML estimate $\hat\tau^2$ of the between-study variance, and the heterogeneity index
$I^2$.
As in that section, group 1 is the ICU group and group 2 is the non-ICU group.
For group $g$ of study $i$, $n_{gi}$ denotes the sample size, $\hat\mu_{gi}$ the imputed
mean, or the sample mean when the study reports it, and $\hat\sigma_{gi}$ the imputed SD, or
the sample SD when the study reports it.

\paragraph{The skewness test.}
The test of \citet{shi2023detecting} is applied to every group that reports the median $q_2$
and the quartiles $q_1$ and $q_3$ (scenario $S_2$).
At the $5\%$ level, the test rejects normality when
\begin{equation*}
|T_2| > \frac{2.65}{\sqrt n} - \frac{6}{n^2}, \qquad T_2 = \frac{q_1 + q_3 - 2q_2}{q_3 - q_1},
\end{equation*}
where the right-hand side of the inequality is their approximate critical value and $n$ is
the sample size of the group.
\ref{tab:Sbun-screen} and \ref{tab:Shgb-screen} list the test results by study.

\begin{table}[htbp]\centering\footnotesize
\caption[The skewness tests of the BUN studies]{Skewness tests of the seven\ BUN studies in
Section~\ref{sec:mean-case}.
For each group reporting $S_2$, the test of \citet{shi2023detecting} rejects normality when
$|T_2| = |q_1 + q_3 - 2q_2|/(q_3 - q_1)$ exceeds the approximate $5\%$ critical value
$2.65/\sqrt n - 6/n^2$.
A study is excluded if the test rejects in either group.
A dash marks a group that reports its sample mean and SD, which is not tested.}
\label{tab:Sbun-screen}
\begin{tabular}{l rrr rrr l}
\toprule
 & \multicolumn{3}{c}{ICU} & \multicolumn{3}{c}{Non-ICU} & \\
\cmidrule(lr){2-4}\cmidrule(lr){5-7}
Study & $n$ & $|T_2|$ & Critical value & $n$ & $|T_2|$ & Critical value & Decision \\
\midrule
\citet{hong2020clinical} & 13 & -- & -- & 85 & -- & -- & -- \\
\citet{liu2020yanli} & 53 & 0.032 & 0.362 & 56 & 0.368 & 0.352 & reject \\
\citet{lei2020clinical} & 15 & 0.667 & 0.658 & 19 & 0.556 & 0.591 & reject \\
\citet{zhang2020guqin} & 55 & 0.286 & 0.355 & 166 & 0.176 & 0.205 & not reject \\
\citet{wang2020diabetes} & 14 & 0.024 & 0.678 & 14 & 0.600 & 0.678 & not reject \\
\citet{wang2020dawei} & 36 & 0.396 & 0.437 & 102 & 0.100 & 0.262 & not reject \\
\citet{cao2020min} & 19 & 0.570 & 0.591 & 171 & 0.079 & 0.202 & not reject \\
\bottomrule
\end{tabular}
 
\end{table}

\begin{table}[htbp]\centering\footnotesize
\caption[The skewness tests of the hemoglobin studies]{Skewness tests of the seven\
hemoglobin studies in Section~\ref{sec:sd-case}, with the test statistic, the critical value,
and the dashes as in \ref{tab:Sbun-screen}.}
\label{tab:Shgb-screen}
\begin{tabular}{l rrr rrr l}
\toprule
 & \multicolumn{3}{c}{ICU} & \multicolumn{3}{c}{Non-ICU} & \\
\cmidrule(lr){2-4}\cmidrule(lr){5-7}
Study & $n$ & $|T_2|$ & Critical value & $n$ & $|T_2|$ & Critical value & Decision \\
\midrule
\citet{huang2020clinical} & 13 & 0.294 & 0.699 & 27 & 0.050 & 0.502 & not reject \\
\citet{smadja2020angiopoietin} & 20 & 0.189 & 0.578 & 20 & 0.231 & 0.578 & not reject \\
\citet{hong2020clinical} & 13 & -- & -- & 85 & -- & -- & -- \\
\citet{rentsch2020covid} & 117 & 0.214 & 0.245 & 423 & 0.091 & 0.129 & not reject \\
\citet{sun2020hematologic} & 9 & 0.510 & 0.809 & 18 & 0.349 & 0.606 & not reject \\
\citet{wang2020diabetes} & 14 & 0.102 & 0.678 & 14 & 0.624 & 0.678 & not reject \\
\citet{yang2020luhuan} & 29 & -- & -- & 171 & -- & -- & -- \\
\bottomrule
\end{tabular}
 
\end{table}

\paragraph{The mean difference.}
In the analysis of BUN, the effect estimate of study $i$ is the difference of the two
groups' means, and its variance adds the squared SEs of the two means,
\begin{equation*}
y_i = \hat\mu_{1i} - \hat\mu_{2i}, \qquad
v_i = \SE^2(\hat\mu_{1i}) + \SE^2(\hat\mu_{2i}).
\end{equation*}
The exact method takes $\SE^2(\hat\mu_{gi}) = C^2_{\mu,2}(n_{gi})\,\hat\sigma^2_{gi}$, with
the SDF of scenario $S_2$, for an imputed mean and $\hat\sigma^2_{gi}/n_{gi}$ for a sample
mean, and the naive method takes $\hat\sigma^2_{gi}/n_{gi}$ for both.

\paragraph{The log SD ratio.}
In the analysis of hemoglobin, the effect estimate of study $i$ is the log variability ratio
of \citet[equation (9)]{nakagawa2015meta} without its small-sample correction term,
$1/\{2(n_{1i}-1)\} - 1/\{2(n_{2i}-1)\}$, and its variance adds the variances of the two log
SDs,
\begin{equation*}
y_i = \log\frac{\hat\sigma_{1i}}{\hat\sigma_{2i}}, \qquad
v_i = \Var(\log\hat\sigma_{1i}) + \Var(\log\hat\sigma_{2i}).
\end{equation*}
By the first-order delta method, the variance of the log of a sample SD is approximately
$1/\{2(n_{gi}-1)\}$.
Both methods use this value for a sample SD, and the naive method also uses it for an
imputed SD.
For an imputed SD, the exact method uses instead
\begin{equation*}
\Var(\log\hat\sigma_{gi}) \approx \frac{\Var(\hat\sigma_{gi})}{\sigma_{gi}^2} = C^2_{\sigma,2}(n_{gi}),
\end{equation*}
where $\sigma_{gi}$ is the population SD of the group.
The pooled estimate and the limits of its CI are exponentiated to give the pooled SD ratio
and its CI.

\paragraph{The between-study variance.}
The REML estimate $\hat\tau^2$ has no closed-form formula.
Under the random-effects model, the $y_i$ are independent $N(\theta, v_i + \tau^2)$, where
$\theta$ is the mean effect across studies, and
$\hat\tau^2$ is the value of $\tau^2 \ge 0$ that maximizes the restricted log-likelihood,
which is, up to an additive constant,
\begin{equation*}
\ell_R(\tau^2) = -\frac12\sum_i \log(v_i + \tau^2) - \frac12\log\sum_i w_i
  - \frac12\sum_i w_i\,(y_i - \hat\theta)^2 .
\end{equation*}
Here $w_i = 1/(v_i + \tau^2)$ and $\hat\theta = \sum_i w_i y_i/\sum_i w_i$ are the weights
and the pooled estimate in \eqref{eq:pool}, computed at the given $\tau^2$.
The maximizer is obtained numerically.
The R package \code{metafor} uses the Fisher scoring algorithm, with step halving that keeps
the estimate non-negative \citep[Section 3.6]{viechtbauer2010conducting}.

\paragraph{The heterogeneity index.}
The index $I^2$ \citep{higgins2002quantifying} is computed in the form that the R package
\code{metafor} reports for the random-effects fit,
\begin{equation*}
I^2 = \frac{\hat\tau^2}{\hat\tau^2 + v_{\rm typ}}\,100\%, \qquad
v_{\rm typ} = \frac{(K - 1)\sum_i u_i}{(\sum_i u_i)^2 - \sum_i u_i^2}, \qquad u_i = \frac{1}{v_i},
\end{equation*}
where $\hat\tau^2$ is the REML estimate of the between-study variance, $K$ is the number of
included studies, and $v_{\rm typ}$ is a typical within-study variance.
\FloatBarrier

\section{Proofs}
\label{sec:supp-proofs}

This section collects the proofs.
\ref{app:blue-s3} proves Proposition~\ref{prop:blue-s3}, stated in
Section~\ref{sec:equivalence} of the main text.
\ref{sec:supp-lemmas} proves the three supporting lemmas, stated in \ref{app:lemmas}.
\ref{sec:supp-blue-proof} proves Theorem~\ref{thm:blue-limits}, stated in
Section~\ref{sec:limits} of the main text, and Corollary~\ref{cor:more-quantiles}, stated
in \ref{app:blue-limits}.
\ref{sec:supp-shortcut-proof} proves Proposition~\ref{prop:limits}, stated in
\ref{app:limits}.
The order notation $O$, $o$, $\asymp$, and $\sim$ is defined at the start of
\ref{app:lemmas}.

\subsection{The exact-optimal estimators of Luo et al.\ and Shi et al.\ under $S_3$ are the BLUEs: proof of Proposition~\ref{prop:blue-s3}}
\label{app:blue-s3}

This subsection proves Proposition~\ref{prop:blue-s3}.
\citet{balakrishnan2022unified} showed that the BLUEs in \eqref{eq:blue-weights} are the
exact-optimal versions in Table~\ref{tab:T1}.
Their equations (25) and (31) under $S_1$ and (32) under $S_2$ match the exact-optimal
formulas of \citet{luo2018optimally} and \citet{wan2014estimating} in Table~\ref{tab:T1},
and they stated the imputed mean under $S_2$ by analogy with $S_1$.
Under $S_3$ they stated that the imputed SD of \citet{shi2020optimally} is the BLUE, by
the uniqueness of the optimal estimator, without giving the formulas, and they did not
treat the imputed mean.
To complete the verification, this subsection shows that under $S_3$ the exact-optimal
weights of \citet[equation (13)]{luo2018optimally} for $\hat\mu$ and of
\citet[equation (6)]{shi2020optimally} for $\hat\sigma$ are the BLUE weights, in the notation in
Table~\ref{tab:T1}.
In applying their equation (6), we replace the approximate divisors of Shi et al.\ by
the exact divisors in \eqref{eq:divisors} both in the component estimators and in the weight.

For ease of reading, we first outline the idea of the proof.
Because the formulas under $S_3$ are complex, we do not invert $\bB$ and compare the
resulting weights with Luo's and Shi's formulas.
Instead we match the weights through the property that characterizes the BLUE.
Specifically, the covariance matrix $\bB$ is positive definite, so $\bB^{-1}$ exists, and the
BLUE weights \eqref{eq:blue-weights} are characterized by
\begin{equation*}
\begin{aligned}
\bm w&=\wmu^\star &&\text{if and only if}&\bB\bm w&=\lambda\ind\ \text{for a constant }\lambda
 \text{ and } \ind'\bm w=1,\\
\bm w&=\wsig^\star &&\text{if and only if}&\bB\bm w&=\lambda\balpha\ \text{for a constant }
 \lambda \text{ and } \balpha'\bm w=1.
\end{aligned}
\end{equation*}
To see these necessary and sufficient conditions for $\hat\mu$, note that
\eqref{eq:blue-weights} gives $\bB\wmu^\star=\ind/(\ind'\bB^{-1}\ind)$ and $\ind'\wmu^\star=1$.
Conversely, if $\bB\bm w=\lambda\ind$ and $\ind'\bm w=1$, then
\[
\bm w=\lambda\bB^{-1}\ind,\qquad 1=\ind'\bm w=\lambda\,\ind'\bB^{-1}\ind,
\]
so that $\lambda=1/(\ind'\bB^{-1}\ind)$ and $\bm w=\wmu^\star$.
The same argument with $\balpha$ in place of $\ind$ gives the second line.
It is therefore enough to compute $\bB\bm w$ for the two estimators in Table~\ref{tab:T1}
and to find when it is a multiple of $\ind$ for $\hat\mu$ and of $\balpha$ for $\hat\sigma$.

Under $S_3$, with $\xi=\xi(n)$ and $\eta=\eta(n)$ in \eqref{eq:divisors},
$\balpha=\E\bZ=\tfrac12\,(-\xi,\,-\eta,\,0,\,\eta,\,\xi)'$, and we denote
\begin{equation}\label{eq:B-matrix}
\bB=\Cov(\bZ)=\begin{pmatrix}
\beta_{11}&\beta_{12}&\beta_{13}&\beta_{14}&\beta_{15}\\
\beta_{12}&\beta_{22}&\beta_{23}&\beta_{24}&\beta_{14}\\
\beta_{13}&\beta_{23}&\beta_{33}&\beta_{23}&\beta_{13}\\
\beta_{14}&\beta_{24}&\beta_{23}&\beta_{22}&\beta_{12}\\
\beta_{15}&\beta_{14}&\beta_{13}&\beta_{12}&\beta_{11}
\end{pmatrix}.
\end{equation}
Both forms hold because $(Z_{(1)}, \dots, Z_{(n)})$ has the same
distribution as $(-Z_{(n)}, \dots, -Z_{(1)})$ for a standard normal sample, which gives
\begin{equation}\label{eq:symmetry}
\alpha_i=-\alpha_{6-i},\qquad \beta_{ij}=\beta_{ji}=\beta_{6-i,\,6-j},
\qquad i,j=1,\ldots,5.
\end{equation}

\begin{proof}[Proof of Proposition~\ref{prop:blue-s3}]
\emph{Regarding the imputed mean.}
The estimator of \citet[equation (12)]{luo2018optimally} has the weight vector
\begin{equation}\label{eq:luo-vector}
\bm w=\Big(\frac{w_1}{2},\ \frac{w_2}{2},\ 1-w_1-w_2,\ \frac{w_2}{2},\
\frac{w_1}{2}\Big)',
\end{equation}
which gives $\ind'\bm w=1$.
Following \citet[equation (13)]{luo2018optimally}, we write $A,\ldots,F$ for the six
constants in Table~\ref{tab:T1}.
Because the weights do not depend on $\mu$ and $\sigma$, we take $\mu=0$ and
$\sigma=1$, i.e., $\bX = \bZ$.
By \eqref{eq:symmetry}, we have
\begin{equation}\label{eq:luo-constants}
\begin{aligned}
A&=\Var(a+b)=2(\beta_{11}+\beta_{15}),& B&=\Var(q_1+q_3)=2(\beta_{22}+\beta_{24}),\\
C&=\Var(q_2)=\beta_{33},& D&=\Cov(a+b,q_1+q_3)=2(\beta_{12}+\beta_{14}),\\
E&=\Cov(a+b,q_2)=2\beta_{13},& F&=\Cov(q_1+q_3,q_2)=2\beta_{23}.
\end{aligned}
\end{equation}
Multiplying the first row of $\bB$ in \eqref{eq:B-matrix} by \eqref{eq:luo-vector} gives
\[
(\bB\bm w)_1=\frac{w_1}{2}(\beta_{11}+\beta_{15})+\frac{w_2}{2}(\beta_{12}+\beta_{14})
+(1-w_1-w_2)\,\beta_{13},
\]
and the other rows in the same way, so that by \eqref{eq:luo-constants}
\begin{equation*}
\begin{aligned}
(\bB\bm w)_1=(\bB\bm w)_5&=\tfrac14\{A\,w_1+D\,w_2+2E\,(1-w_1-w_2)\},\\
(\bB\bm w)_2=(\bB\bm w)_4&=\tfrac14\{D\,w_1+B\,w_2+2F\,(1-w_1-w_2)\},\\
(\bB\bm w)_3&=\tfrac12\{E\,w_1+F\,w_2+2C\,(1-w_1-w_2)\}.
\end{aligned}
\end{equation*}
The condition $\bB\bm w=\lambda\ind$ says that the five coordinates of $\bB\bm w$ are equal.
Reorganizing the two equations $(\bB\bm w)_1 = (\bB\bm w)_3$ and $(\bB\bm w)_2 = (\bB\bm w)_3$ to collect the terms in $w_1$ and $w_2$, we have
\begin{equation*}
\begin{pmatrix}A+4C-4E&4C+D-2E-2F\\ 4C+D-2E-2F&B+4C-4F\end{pmatrix}
\begin{pmatrix}w_1\\ w_2\end{pmatrix}
=\begin{pmatrix}4C-2E\\ 4C-2F\end{pmatrix},
\end{equation*}
which is exactly equation (20) of \citet{luo2018optimally}, and thus leads to their
equation (13) in Table~\ref{tab:T1}.
Therefore, the exact-optimal weights of \citet{luo2018optimally} satisfy
$\bB\bm w=\lambda\ind$ for a constant $\lambda$ and $\ind'\bm w=1$, and so equal the BLUE
weights $\wmu^\star$.

\emph{Regarding the imputed SD.}
With $\xi=\xi(n)$ and $\eta=\eta(n)$, the exact-optimal estimator of \citet{shi2020optimally}
has the weight vector
\begin{equation}\label{eq:shi-vector}
\bm w=\Big(-\frac{w}{\xi},\ -\frac{1-w}{\eta},\ 0,\ \frac{1-w}{\eta},\
\frac{w}{\xi}\Big)',
\end{equation}
for which $\balpha'\bm w=w+(1-w)=1$.
By \eqref{eq:symmetry}, in terms of the entries $\beta_{ij}$ of $\bB$ in \eqref{eq:B-matrix},
\begin{equation*}
\Var(b-a)=2(\beta_{11}-\beta_{15}),\qquad \Var(q_3-q_1)=2(\beta_{22}-\beta_{24}),\qquad
\Cov(b-a,q_3-q_1)=2(\beta_{12}-\beta_{14}).
\end{equation*}
Multiplying the rows of $\bB$ in \eqref{eq:B-matrix} by \eqref{eq:shi-vector} gives
$(\bB\bm w)_3=0$ and
\begin{equation*}
\begin{aligned}
(\bB\bm w)_5=-(\bB\bm w)_1
 &=\frac12\Big\{\Var(b-a)\,\frac{w}{\xi}
 +\Cov(b-a,q_3-q_1)\,\frac{1-w}{\eta}\Big\},\\
(\bB\bm w)_4=-(\bB\bm w)_2
 &=\frac12\Big\{\Cov(b-a,q_3-q_1)\,\frac{w}{\xi}
 +\Var(q_3-q_1)\,\frac{1-w}{\eta}\Big\}.
\end{aligned}
\end{equation*}
Since $(\bB\bm w)_i=-(\bB\bm w)_{6-i}$, $\alpha_i=-\alpha_{6-i}$, and
$(\bB\bm w)_3=\alpha_3=0$, the five conditions $(\bB\bm w)_i=\lambda\alpha_i$ reduce to the
rows $4$ and $5$, where $\alpha_4=\eta/2$ and $\alpha_5=\xi/2$.
Hence $\bB\bm w$ is a multiple of $\balpha$ when
$(\bB\bm w)_5/\xi=(\bB\bm w)_4/\eta$, that is when
\begin{equation}\label{eq:shi-condition}
\frac{\Var(b-a)}{\xi^2}\,w+\frac{\Cov(b-a,q_3-q_1)}{\xi\eta}\,(1-w)
=\frac{\Cov(b-a,q_3-q_1)}{\xi\eta}\,w+\frac{\Var(q_3-q_1)}{\eta^2}\,(1-w).
\end{equation}
Solving \eqref{eq:shi-condition} for $w$ gives the optimal weight (6) of
\citet{shi2020optimally}, as it stands under Table~\ref{tab:T1}.
With this weight, $\bB\bm w$ is a multiple of $\balpha$, so the exact-optimal weights of
\citet{shi2020optimally} are the BLUE weights $\wsig^\star$ for the imputed SD.
\end{proof}

\subsection{Proofs of the supporting lemmas}
\label{sec:supp-lemmas}

This subsection proves the three lemmas stated in \ref{app:lemmas},
one in each part below.
Lemma~\ref{lem:bS} gives a limit regarding the bias factor of the sample SD $S$.
Lemmas~\ref{lem:central} and \ref{lem:range} establish the moment limits and bounds used
in the proofs of Theorem~\ref{thm:blue-limits} and Proposition~\ref{prop:limits}.
Parts of the lemmas are related to classical works in the literature, which we cite in the
proofs to the best of our knowledge, as appropriate.
For the parts for which we cannot find a directly citable result, we give our own direct proof
for rigor and completeness.
The joint limiting distribution of the central order statistics does not by itself
give convergence of their covariances \citep[p.~381]{mosteller1946some}.
For Lemma~\ref{lem:central} we combine this distribution with moment bounds for each
order statistic.
For Lemma~\ref{lem:range} we use moment convergence for the normalized maximum and a
bound on the correlation of two order statistics.

\subsubsection{Proof of Lemma~\ref{lem:bS}}
\label{sec:supp-bS}

This subsection proves Lemma~\ref{lem:bS}: the two moments of the sample SD,
$\E[S] = \bS\,\sigma$ and $\Var(S) = \sigma^2\{1 - \bS^2\}$, which Section~\ref{sec:identity}
uses, and the limit $2n\{1 - \bS^2\} \to 1$ of the bias factor, through which the proofs of
Theorem~\ref{thm:blue-limits} and Proposition~\ref{prop:limits} pass from the limits of
$n\,C^2_\sigma(n)$ to those of $\kappa^2_\sigma(n)$.

\begin{proof}[Proof of Lemma~\ref{lem:bS}]
For a normal sample, the \emph{NIST/SEMATECH e-Handbook of Statistical Methods}
\citep[Section 6.3.2]{nistsematech2012handbook} gives
$\E[S]=\bS\,\sigma$ and $\Var(S)=\sigma^2\{1-\bS^2\}$,
where $c_4$ in the handbook is $\bS$ in \eqref{eq:bS}.
Put $x=(n-1)/2$.
The expansion of the ratio of gamma functions
\citep[equations (5.11.13) and (5.11.15)]{nist2026dlmf} gives
\[
\bS=x^{-1/2}\frac{\Gamma(x+1/2)}{\Gamma(x)}
=1-\frac{1}{8x}+O(x^{-2}).
\]
Hence $2n\{1-\bS^2\}=n/(n-1)+O(n^{-1})\to1$.
\end{proof}

\subsubsection{Proof of Lemma~\ref{lem:central}}
\label{sec:supp-central}

This subsection proves Lemma~\ref{lem:central}, the limits of the expected values and covariances of
the central order statistics and the positive definiteness of the matrix $\bm G$ of the
limits, which the proofs of Theorem~\ref{thm:blue-limits} and Proposition~\ref{prop:limits}
use for the reported quartiles.

\begin{proof}[Proof of Lemma~\ref{lem:central}]
Let $Y_{j,n}=\sqrt n\{Z_{(r_{j,n})}-\zeta_j\}$ and
$\bm Y_n=(Y_{1,n},\ldots,Y_{J,n})'$.
Since the $p_j$ are fixed interior probabilities, $r_{j,n}=np_j+O(1)$ and the normal
density is positive at each $\zeta_j$, the joint quantile limit theorem
\citep[Theorem 2]{mosteller1946some} gives
\[
\bm Y_n\convd\bm Y,\qquad \bm Y\sim N_J(\bm 0,\bm G).
\]
The normal distribution has finite moments of all orders and its density has a bounded
derivative near each $\zeta_j$.
Thus \citet[Theorem 2 and Remark (iii)]{sen1959moments} gives
\[
\E Z_{(r_{j,n})}-\zeta_j=O(n^{-1}),\qquad
\E\big[\{Z_{(r_{j,n})}-\E Z_{(r_{j,n})}\}^4\big]=O(n^{-2}).
\]
In particular, $\E Z_{(r_{j,n})}\to\zeta_j$, $\E Y_{j,n}\to0$ and
$\sup_n\E Y_{j,n}^4<\infty$.
By the Cauchy--Schwarz inequality,
\[
\E\{(Y_{j,n}Y_{l,n})^2\}
\le \{\E Y_{j,n}^4\,\E Y_{l,n}^4\}^{1/2}.
\]
The products $Y_{j,n}Y_{l,n}$ are therefore uniformly integrable.
Their expectations converge to $\E(Y_jY_l)=G_{jl}$, so
\[
n\,\Cov(Z_{(r_{j,n})},Z_{(r_{l,n})})
=\Cov(Y_{j,n},Y_{l,n})\longrightarrow G_{jl}.
\]

It remains to show that $\bm G$ is positive definite.
Let $U$ be uniform on $(0, 1)$.
Since $\min(p_j, p_l) - p_jp_l = \Cov(I\{U \le p_j\}, I\{U \le p_l\})$, every vector
$\bm x$ gives
\[
\bm x'\bm G\bm x = \Var\{\psi(U)\}, \qquad
\psi(u) = \sum_{j=1}^J \frac{x_j}{\phi_j}\,I\{u \le p_j\}.
\]
The function $\psi$ is constant between consecutive $p_j$ and drops by $x_j/\phi_j$ at $p_j$.
The points $p_1, \dots, p_J$ cut $(0, 1)$ into intervals, and $U$ falls in each of them with
positive probability.
So $\psi(U)$ has variance zero only if $\psi$ takes one value on all the intervals, that is,
only if every drop $x_j/\phi_j$ is zero, which gives $\bm x = \bm 0$ because every
$\phi_j > 0$.
\end{proof}

\subsubsection{Proof of Lemma~\ref{lem:range}}
\label{sec:supp-range}

This subsection proves Lemma~\ref{lem:range}, the tail bounds and the orders of the
variances and covariances of the normal extremes, which the proofs of
Theorem~\ref{thm:blue-limits} and Proposition~\ref{prop:limits} use for the minimum and
the maximum reported under $S_1$ and $S_3$.

\begin{proof}[Proof of Lemma~\ref{lem:range}]
Write $\bar\Phi=1-\Phi$.
For $t,x\ge0$, $\phi(t+x)\le e^{-t^2/2}\phi(x)$.
Integrating over $x\ge0$ gives $2\bar\Phi(t)\le e^{-t^2/2}$, and the union bound
gives (i).

For $x_n=\Phi^{-1}(1-c/n)$, the normal tail equivalence
$\bar\Phi(x)\sim\phi(x)/x$ as $x\to\infty$ gives
$\log(n/c)=-\log\bar\Phi(x_n)\sim x_n^2/2$, proving (ii).

Put $\lambda_n=\Phi^{-1}(1-1/n)$ and $W_n=\lambda_n(Z_{(n)}-\lambda_n)$.
For each fixed real $x$, the same tail equivalence gives
\[
n\bar\Phi(\lambda_n+x/\lambda_n)
=\frac{\bar\Phi(\lambda_n+x/\lambda_n)}{\bar\Phi(\lambda_n)}
\longrightarrow e^{-x}.
\]
Hence $\P(W_n\le x)=\Phi(\lambda_n+x/\lambda_n)^n\to\exp\{-e^{-x}\}$.
Both the normal maximum and the limiting Gumbel variable have finite first and second
absolute moments.
By \citet[Theorem 2.1]{pickands1968moment}, the first two moments of $W_n$ converge to
those of this limit.
Since the limiting variance is positive, (ii) gives
\[
V_n=\Var(Z_{(n)})\asymp\lambda_n^{-2}\asymp(\log n)^{-1},\qquad
\E Z_{(n)}=\lambda_n+O(1/\lambda_n).
\]

In particular, $\xi^2(n)=4(\E Z_{(n)})^2\sim8\log n$, proving (vi).

For $1\le i<j\le n$, the maximal correlation argument of
\citet[Theorem 2.1 and Section 3]{papadatos2013simple} for the inequality of
\citet{szekely1985extremal} gives
\[
\big|\Cor(Z_{(i)},Z_{(j)})\big|
\le\left\{\frac{i(n+1-j)}{j(n+1-i)}\right\}^{1/2}.
\]
For $i=1$ and $j=n$ the bound is $1/n$.
By symmetry $\Var(Z_{(1)})=V_n$, so
$\Var(Z_{(n)}\pm Z_{(1)})=2V_n\{1+O(n^{-1})\}$, proving (iii) and (iv).

For $i=r_n$ and $j=n$ the correlation bound is $O(n^{-1/2})$.
Multiplying by $\SD(Z_{(r_n)})=O(n^{-1/2})$ from Lemma~\ref{lem:central} and by
$\sqrt{V_n}=O\{(\log n)^{-1/2}\}$ gives (v).
\end{proof}

\subsection{Proof of Theorem~\ref{thm:blue-limits} and Corollary~\ref{cor:more-quantiles}}
\label{sec:supp-blue-proof}

This subsection proves Theorem~\ref{thm:blue-limits}, stated in Section~\ref{sec:limits} of the
main text, from the lemmas in \ref{app:lemmas}, and then Corollary~\ref{cor:more-quantiles}
in \ref{app:blue-limits}.

For ease of reading, we first outline the essential ideas, steps, and techniques before the
formal proof.
The proof works with the SDFs in \eqref{eq:sdf-blue}, where the denominators involve
quadratic forms in $\bB^{-1}$.
We apply block inversion, with $\bB$ permuted and partitioned into blocks, to separate, in
each quadratic form, the part of the central order statistics (i.e., $Z_{(Q+1)}$,
$Z_{(2Q+1)}$, and $Z_{(3Q+1)}$ under $S_3$).
By Lemma~\ref{lem:central}, this part is of order $n$ and converges after scaling, except
that it is zero for $\hat\sigma$ under $S_1$.
The part of the two extremes (i.e., $Z_{(1)}$ and $Z_{(n)}$) is of order $\log n$ for
$\hat\mu$ and $(\log n)^2$ for $\hat\sigma$ by Lemma~\ref{lem:range}, and so is negligible after
division by $n$.
We use matrix norms as the tool to turn bounds on the entries of blocks into bounds on the
relevant products and inverses.

Step 1 of the proof splits the quadratic form by block inversion into the part of the
central order statistics and the part of the extremes.
Step 2 gives the limits and the sizes of the blocks of $\bB$ and $\balpha$, measured by
their norms.
Step 3 bounds the part of the extremes from above and from below.
Step 4 combines Steps 1 to 3 into the limits of the SDFs and of the inflation factors.
Since $n = 4Q + 1$, we treat $n\to\infty$ and $Q \to \infty$ as equivalent.

Here are the techniques we use in the proof.
Regarding the norms, for a vector $\bm x = (x_1, \dots, x_k)'$ we use the Euclidean norm,
and for a matrix $\bm A$, we consider the induced norm (also called the operator norm):
\begin{equation}\label{eq:norms}
\|\bm x\| = (\bm x'\bm x)^{1/2} = \Big(\sum_{i=1}^k x_i^2\Big)^{1/2}, \qquad
\|\bm A\| = \max_{\bm x \ne \bm 0}\frac{\|\bm A\bm x\|}{\|\bm x\|}.
\end{equation}
Besides the triangle inequality $\|\bm x + \bm y\| \le \|\bm x\| + \|\bm y\|$, the proof uses
four properties of these norms.
\begin{enumerate}
\item[(N1)] Products and scaling. By \eqref{eq:norms}, $\|\bm A\bm x\| \le \|\bm A\|\,\|\bm x\|$,
  and $\|c\bm A\| = |c|\,\|\bm A\|$ for a number $c$.
  Applied twice, the first inequality gives $\|\bm A\bm C\bm x\| \le \|\bm A\|\,\|\bm C\|\,\|\bm x\|$, and
  with the Cauchy--Schwarz inequality it gives
  $|\bm y'\bm A\bm x| \le \|\bm y\|\,\|\bm A\|\,\|\bm x\|$.
\item[(N2)] Entries. $\|\bm A\| \le (\sum_{i,j}A_{ij}^2)^{1/2}$.
  Indeed, the Cauchy--Schwarz inequality gives
  $(\sum_j A_{ij}x_j)^2 \le (\sum_j A_{ij}^2)\,\|\bm x\|^2$ for each entry of $\bm A\bm x$, and
  summing over the rows $i$ gives $\|\bm A\bm x\|^2 \le (\sum_{i,j}A_{ij}^2)\,\|\bm x\|^2$.
  Hence a matrix of fixed size whose entries are $O(\epsilon_n)$ has norm $O(\epsilon_n)$,
  and a convergent sequence of matrices has bounded norms.
\item[(N3)] Eigenvalues. A symmetric $k \times k$ matrix $\bm A$ has real eigenvalues
  $\theta_1, \dots, \theta_k$ with orthonormal eigenvectors $\bm e_1, \dots, \bm e_k$, by the
  spectral theorem, so that $\bm A = \sum_i \theta_i\,\bm e_i\bm e_i'$.
  Write $\lambda_{\min}(\bm A) = \min_i \theta_i$ and $\lambda_{\max}(\bm A) = \max_i \theta_i$.
  Since $\bm x'\bm A\bm x = \sum_i \theta_i(\bm e_i'\bm x)^2$ and
  $\sum_i(\bm e_i'\bm x)^2 = \|\bm x\|^2$,
  \begin{equation}\label{eq:rayleigh}
  \lambda_{\min}(\bm A)\,\|\bm x\|^2 \le \bm x'\bm A\bm x
  \le \lambda_{\max}(\bm A)\,\|\bm x\|^2,
  \end{equation}
  with equality when $\bm x$ is an eigenvector of the smallest or of the largest
  eigenvalue.
  So $\lambda_{\min}(\bm A)$ and $\lambda_{\max}(\bm A)$ are the minimum and the maximum of
  $\bm x'\bm A\bm x$ over the vectors with $\|\bm x\| = 1$.
\item[(N4)] Inverses. If $\bm A$ in (N3) is positive definite, then $\bm A^{-1}$ has the
  eigenvalues $1/\theta_i$ with the same eigenvectors, and \eqref{eq:rayleigh} applied to
  $\bm A^{-1}$ gives
  \begin{equation}\label{eq:rayleigh-inv}
  \frac{\|\bm x\|^2}{\lambda_{\max}(\bm A)} \le \bm x'\bm A^{-1}\bm x
  \le \frac{\|\bm x\|^2}{\lambda_{\min}(\bm A)}.
  \end{equation}
\end{enumerate}

Regarding the distribution, by symmetry, $-Z_1, \dots, -Z_n$ are again independent standard
normal, and sorting them gives $-Z_{(n)} \le \dots \le -Z_{(1)}$, so that
\begin{equation}\label{eq:reflection}
(Z_{(1)}, \dots, Z_{(n)}) \overset{d}{=} (-Z_{(n)}, \dots, -Z_{(1)}),
\end{equation}
where $\overset{d}{=}$ means equality in distribution.
Hence $\E Z_{(n+1-r)} = -\E Z_{(r)}$ and
$\Cov(Z_{(n+1-r)}, Z_{(n+1-s)}) = \Cov(Z_{(r)}, Z_{(s)})$ for all ranks $r$ and $s$.

\bigskip

\begin{proof}[Proof of Theorem~\ref{thm:blue-limits}]
\emph{Step 1, block inversion.}
The SDFs in \eqref{eq:sdf-blue} are obtained immediately by substituting the BLUE weights
\eqref{eq:blue-weights} into \eqref{eq:identity}:
\begin{equation}\label{eq:blue-var}
C^2_\mu(n)= (\wmu^\star)'\bB\wmu^\star
 = \frac{\ind'\bB^{-1}\bB\bB^{-1}\ind}{(\ind'\bB^{-1}\ind)^2}
 = \frac{1}{\ind'\bB^{-1}\ind}, \text{ and similarly, }
C^2_\sigma(n) = \frac{1}{\balpha'\bB^{-1}\balpha}.
\end{equation}
We consider the quadratic forms $\bm t'\bB^{-1}\bm t$, with $\bm t = \ind$ for the BLUE
of $\mu$ and $\bm t = \balpha$ for the BLUE of $\sigma$.
By \eqref{eq:blue-var}, $\bm t'\bB^{-1}\bm t$ is $1/C^2_\mu(n)$ or $1/C^2_\sigma(n)$, the
precision of the BLUE in units of $\sigma^{-2}$.
Recall that $\balpha=\E\bZ$ and $\bB=\Cov(\bZ)$ in \eqref{eq:alphaB}, where
\begin{equation*}
\begin{array}{ccl}
S_1&:&\bZ=(Z_{(1)}, Z_{(2Q+1)}, Z_{(n)})',\\
S_2&:&\bZ=(Z_{(Q+1)}, Z_{(2Q+1)}, Z_{(3Q+1)})',\\
S_3&:&\bZ=(Z_{(1)}, Z_{(Q+1)}, Z_{(2Q+1)}, Z_{(3Q+1)}, Z_{(n)})'.
\end{array}
\end{equation*}

Under $S_2$ every element of $\bZ$ is a quartile, and we treat this case directly in
Step 4.
Under $S_1$ and $S_3$, we order the two extremes first, and permute the rows and columns of
$\bB$ and the entries of $\ind$ and $\balpha$ alike, which leaves \eqref{eq:blue-var}
unchanged.
Specifically, write $\bZ_e = (Z_{(1)}, Z_{(n)})'$ for the extremes and $\bZ_c$ for the
central order statistics, where $\bZ_c = Z_{(2Q+1)}$ under $S_1$ and
$\bZ_c = (Z_{(Q+1)}, Z_{(2Q+1)}, Z_{(3Q+1)})'$ under $S_3$.
Partition $\balpha = (\balpha_e', \balpha_c')'$ with $\balpha_e = \E\bZ_e$ and
$\balpha_c = \E\bZ_c$, and write
\begin{equation*}
\bB = \begin{pmatrix} \bB_e & \bB_{ec} \\ \bB_{ec}' & \bB_c \end{pmatrix}, \qquad
\bB_e = \Cov(\bZ_e), \qquad \bB_{ec} = \Cov(\bZ_e, \bZ_c), \qquad \bB_c = \Cov(\bZ_c),
\end{equation*}
where $\bB_{ec}$ holds the covariances of each extreme with each central order statistic.

Let
\begin{equation*}
\bm M = \bB_e - \bB_{ec}\bB_c^{-1}\bB_{ec}'.
\end{equation*}
The matrices $\bB_c$ and $\bm M$ are symmetric and positive definite, because the covariance
matrix $\bB$ is positive definite and $\bm M$ is the Schur complement of $\bB_c$ in $\bB$.
The block inverse of $\bB$ is
\[
\bB^{-1} = \begin{pmatrix} \bm M^{-1} & -\bm M^{-1}\bB_{ec}\bB_c^{-1} \\
 -\bB_c^{-1}\bB_{ec}'\bm M^{-1} & \bB_c^{-1} + \bB_c^{-1}\bB_{ec}'\bm M^{-1}\bB_{ec}\bB_c^{-1}
 \end{pmatrix}.
\]
Expanding $\bm t'\bB^{-1}\bm t$ with $\bm t = (\bm t_e', \bm t_c')'$ partitioned like
$\balpha$, we have
\begin{equation}\label{eq:block}
\bm t'\bB^{-1}\bm t = \bm t_c'\bB_c^{-1}\bm t_c + \bm u'\bm M^{-1}\bm u, \qquad
\bm u = \bm t_e - \bB_{ec}\bB_c^{-1}\bm t_c .
\end{equation}
This separates $\bm t'\bB^{-1}\bm t$ into the contribution
$\bm t_c'\bB_c^{-1}\bm t_c$ of the central order statistics and the additional contribution
$\bm u'\bm M^{-1}\bm u$ of the extremes, and both terms are nonnegative.

\medskip
\emph{Step 2, the limits and the sizes of the blocks.}
In the following, we study the magnitudes of the limits of the blocks of $\bB$ and
$\balpha$.
Specifically, this step proves the limits \eqref{eq:central-limits} and
\eqref{eq:Bc-inverse} for the central order statistics, the eigenvalue bounds
\eqref{eq:Be-eigen} for the extremes, and the bounds \eqref{eq:block-bounds} on $\bB_{ec}$
and $\balpha_e$.

For the central order statistics, the ranks are $\lfloor np_j \rfloor + 1$ as in
Lemma~\ref{lem:central}, with $p_j \in \{1/4, 1/2, 3/4\}$ as applicable, for which
$\phi_j \in \{f, f_0\}$, and the lemma gives
\begin{equation}\label{eq:central-limits}
n\bB_c \longrightarrow \bm G, \qquad \balpha_c \longrightarrow \balpha_\infty, \qquad
\text{where }
\begin{cases}
  \bm G = \pi/2 \text{ and } \balpha_\infty = 0, & \text{under } S_1,\\
  \bm G = \bSigma \text{ and } \balpha_\infty = (-z, 0, z)', & \text{under } S_3,
\end{cases}
\end{equation}
with
\begin{equation*}
\bSigma=\begin{pmatrix}
3/(16f^2)&1/(8ff_0)&1/(16f^2)\\
1/(8ff_0)&\pi/2&1/(8ff_0)\\
1/(16f^2)&1/(8ff_0)&3/(16f^2)
\end{pmatrix}.
\end{equation*}
To see this, note that the expected values tend to $\Phi^{-1}(p_j)$, that is, to $-z$, $0$, and $z$.
The entries of $\bSigma$ follow from \eqref{eq:central-limit}.
For example, $p_j = p_l = 1/4$ gives $(1/4 - 1/16)/f^2 = 3/(16f^2)$, since
$\phi\{\Phi^{-1}(1/4)\} = \phi(-z) = f$ by the symmetry of $\phi$, and $p_j = p_l = 1/2$
gives $(1/4)/f_0^2 = \pi/2$, since $f_0^2 = 1/(2\pi)$.
Under $S_1$, moreover, $\balpha_c = \E Z_{(2Q+1)}$ is zero at every $n$ by
\eqref{eq:reflection}.

The limit $\bm G$ is invertible, because it is positive definite by
Lemma~\ref{lem:central}.
The inverse of a matrix is continuous at an invertible matrix, so
$(n\bB_c)^{-1} \to \bm G^{-1}$.
A convergent sequence of matrices has bounded norms by (N2), and
$\|\bB_c^{-1}\| = n\,\|(n\bB_c)^{-1}\|$ by (N1).
Together,
\begin{equation}\label{eq:Bc-inverse}
(n\bB_c)^{-1} \longrightarrow \bm G^{-1}, \qquad
\|\bB_c^{-1}\| = n\,\|(n\bB_c)^{-1}\| = O(n).
\end{equation}

Regarding the extremes, denote $s_e = \Var(Z_{(1)}) = \Var(Z_{(n)})$ and
$c_e = \Cov(Z_{(1)}, Z_{(n)})$.
Then
\[
\bB_e = \begin{pmatrix} s_e & c_e \\ c_e & s_e \end{pmatrix}, \qquad
\bB_e\begin{pmatrix} 1 \\ 1 \end{pmatrix} = (s_e + c_e)\begin{pmatrix} 1 \\ 1 \end{pmatrix},
\qquad
\bB_e\begin{pmatrix} 1 \\ -1 \end{pmatrix} = (s_e - c_e)\begin{pmatrix} 1 \\ -1 \end{pmatrix},
\]
and $\Var(Z_{(1)} \pm Z_{(n)}) = 2s_e \pm 2c_e$, so the two eigenvalues of $\bB_e$ are
$\Var(Z_{(1)} + Z_{(n)})/2$ and $\Var(Z_{(n)} - Z_{(1)})/2$.
Lemma~\ref{lem:range}(iii) and (iv) bound both from below and from above by positive
multiples of $(\log n)^{-1}$.
So there are constants $0 < c_1 \le c_2$ such that, for all large $n$,
\begin{equation}\label{eq:Be-eigen}
\frac{c_1}{\log n} \le \lambda_{\min}(\bB_e) \le \lambda_{\max}(\bB_e) \le \frac{c_2}{\log n}.
\end{equation}

Regarding the block $\bB_{ec}$, \eqref{eq:reflection} gives
$\Cov(Z_{(1)}, Z_{(r)}) = \Cov(Z_{(n)}, Z_{(n+1-r)})$, and the reflected rank $n + 1 - r$
is one of the ranks $Q + 1$, $2Q + 1$, $3Q + 1$.
So Lemma~\ref{lem:range}(v) bounds every entry of $\bB_{ec}$ by
$O\{(n\sqrt{\log n})^{-1}\}$, and (N2) bounds $\|\bB_{ec}\|$ and $\|\bB_{ec}'\|$ in the
same way.
Lemma~\ref{lem:range}(vi) gives $\xi^2(n) \sim 8\log n$.
By \eqref{eq:reflection} and \eqref{eq:divisors}, $\balpha_e = (-\xi(n)/2, \xi(n)/2)'$,
which has the squared norm $\|\balpha_e\|^2 = \xi^2(n)/2$.
Together,
\begin{equation}\label{eq:block-bounds}
\|\bB_{ec}\| = O\{(n\sqrt{\log n})^{-1}\}, \qquad
\|\bB_{ec}'\| = O\{(n\sqrt{\log n})^{-1}\}, \qquad
\|\balpha_e\|^2 = \frac{\xi^2(n)}{2} \sim 4\log n.
\end{equation}

\medskip
\emph{Step 3, the contribution of the extremes.}
This step proves that the part of the extremes in \eqref{eq:block} has the orders
\begin{equation}\label{eq:extreme-orders}
\bm u'\bm M^{-1}\bm u \asymp \log n \quad\text{for } \bm t = \ind, \qquad
\bm u'\bm M^{-1}\bm u \asymp (\log n)^2 \quad\text{for } \bm t = \balpha.
\end{equation}
Toward this goal, note that by \eqref{eq:rayleigh-inv}, $\bm u'\bm M^{-1}\bm u$ lies between
$\|\bm u\|^2/\lambda_{\max}(\bm M)$ and $\|\bm u\|^2/\lambda_{\min}(\bm M)$.
So we first show that both eigenvalues of $\bm M$ are of order $(\log n)^{-1}$, like those
of $\bB_e$, and then find the order of $\|\bm u\|^2$.

Specifically, for every vector $\bm x$ and large $n$, put $\bm y = \bB_{ec}'\bm x$.
Then (N1), \eqref{eq:Bc-inverse} and \eqref{eq:block-bounds} give
\begin{equation}\label{eq:cross-small}
0 \le \bm x'\bB_{ec}\bB_c^{-1}\bB_{ec}'\bm x = \bm y'\bB_c^{-1}\bm y
 \le \|\bB_c^{-1}\|\,\|\bB_{ec}'\|^2\,\|\bm x\|^2 \le \frac{c_3}{n\log n}\,\|\bm x\|^2.
\end{equation}
Here the first inequality holds because $\bB_c^{-1}$ is positive definite, and the constant
$c_3$ exists because $\|\bB_c^{-1}\|\,\|\bB_{ec}'\|^2 = O(n)\,O\{(n\sqrt{\log n})^{-2}\}$,
a factor that does not involve $\bm x$.
For every $\bm x$ with $\|\bm x\| = 1$, therefore, \eqref{eq:rayleigh} applied to $\bB_e$,
with \eqref{eq:Be-eigen} and \eqref{eq:cross-small}, gives
\[
\frac{c_1}{\log n} - \frac{c_3}{n\log n}
\le \bm x'\bm M\bm x = \bm x'\bB_e\bm x - \bm x'\bB_{ec}\bB_c^{-1}\bB_{ec}'\bm x
\le \frac{c_2}{\log n}.
\]
Since $\lambda_{\min}(\bm M)$ and $\lambda_{\max}(\bm M)$ are the minimum and the maximum of
$\bm x'\bm M\bm x$ over $\|\bm x\| = 1$ by (N3), this shows that, for all large $n$,
\begin{equation}\label{eq:M-eigen}
\frac{c_1}{2\log n} \le \lambda_{\min}(\bm M) \le \lambda_{\max}(\bm M) \le \frac{c_2}{\log n}.
\end{equation}
Then \eqref{eq:rayleigh-inv} gives
\begin{equation}\label{eq:extreme-sandwich}
\frac{\log n}{c_2}\,\|\bm u\|^2 \le \bm u'\bm M^{-1}\bm u \le \frac{2\log n}{c_1}\,\|\bm u\|^2 .
\end{equation}

It remains to find the order of $\|\bm u\|^2$, where
$\bm u = \bm t_e - \bB_{ec}\bB_c^{-1}\bm t_c$ by \eqref{eq:block}.
For $\bm t = \ind$ and for $\bm t = \balpha$, the central coordinates $\bm t_c$ are bounded,
since $\balpha_c$ converges by \eqref{eq:central-limits}.
So (N1), \eqref{eq:Bc-inverse} and \eqref{eq:block-bounds} give
\[
\|\bB_{ec}\bB_c^{-1}\bm t_c\| \le \|\bB_{ec}\|\,\|\bB_c^{-1}\|\,\|\bm t_c\|
 = O\{(n\sqrt{\log n})^{-1}\}\cdot O(n)\cdot O(1) = O\{(\log n)^{-1/2}\}.
\]
The triangle inequality, in the form
$|\,\|\bm u\| - \|\bm t_e\|\,| \le \|\bm u - \bm t_e\|$, shows that $\|\bm u\|$ differs
from $\|\bm t_e\|$ by at most $O\{(\log n)^{-1/2}\}$.
For $\hat\mu$ we have $\bm t_e = (1, 1)'$ and $\|\bm t_e\| = \sqrt 2$.
For $\hat\sigma$ we have $\bm t_e = \balpha_e$, and $\|\balpha_e\|^2 \sim 4\log n$ by
\eqref{eq:block-bounds}.
Hence, as $n\to\infty$,
\[
\|\bm u\|^2 \longrightarrow 2 \quad\text{for } \bm t = \ind, \qquad
\|\bm u\|^2 \sim 4\log n \quad\text{for } \bm t = \balpha.
\]
This result and \eqref{eq:extreme-sandwich} together give \eqref{eq:extreme-orders}.

\medskip
\emph{Step 4, the limits.}
This step proves \eqref{eq:blue-limits-s1} and \eqref{eq:blue-limits-s23}.
It combines the split \eqref{eq:block}, the limits \eqref{eq:central-limits} and
\eqref{eq:Bc-inverse}, and the orders \eqref{eq:extreme-orders}.
Write $\bm t_{c,\infty} = \lim_{n \to \infty}\bm t_c$, which is $\ind$ for $\hat\mu$ and
$\balpha_\infty$ for $\hat\sigma$ by \eqref{eq:central-limits}.
Dividing \eqref{eq:block} by $n$, the part of the central order statistics becomes
$\bm t_c'(n\bB_c)^{-1}\bm t_c$, which tends to $\bm t_{c,\infty}'\bm G^{-1}\bm t_{c,\infty}$
by \eqref{eq:central-limits} and \eqref{eq:Bc-inverse}.
The part of the extremes, $\bm u'\bm M^{-1}\bm u/n$, tends to zero by
\eqref{eq:extreme-orders}.
This proves
\begin{equation}\label{eq:blue-precision-limit}
\frac{\bm t'\bB^{-1}\bm t}{n} \longrightarrow \bm t_{c,\infty}'\bm G^{-1}\bm t_{c,\infty}.
\end{equation}
By \eqref{eq:blue-var},
\[
n\,C^2_\mu(n) = \Big(\frac{\ind'\bB^{-1}\ind}{n}\Big)^{-1}, \qquad
n\,C^2_\sigma(n) = \Big(\frac{\balpha'\bB^{-1}\balpha}{n}\Big)^{-1},
\]
so their limits are the reciprocals of the limits in \eqref{eq:blue-precision-limit},
wherever the latter are positive.
Since $\bm G^{-1}$ is positive definite, the limits in \eqref{eq:blue-precision-limit} are
positive unless $\bm t_{c,\infty} = \bm 0$,
which happens only for $\hat\sigma$ under $S_1$, treated below.

For calculating the variance of the imputed mean, with $\bm t = \ind$, the limit in
\eqref{eq:blue-precision-limit} is $\bm t_{c,\infty}'\bm G^{-1}\bm t_{c,\infty} = 2/\pi$
under $S_1$ and $\ind'\bSigma^{-1}\ind = 1/v$ under $S_3$.
Here a straightforward calculation gives
\[
\ind'\bSigma^{-1}\ind = 8\{f^2 + (f_0 - f)^2\},
\]
which is the closed form of $1/v$ in \eqref{eq:vh-main}.
Hence $n\,C^2_{\mu,1}(n) \to \pi/2$ and $n\,C^2_{\mu,3}(n) \to v$.

For calculating the variance of the imputed SD under $S_3$, we have
$\bSigma\balpha_\infty = \balpha_\infty/(8f^2)$ for $\balpha_\infty = (-z, 0, z)'$.
So $\balpha_\infty$ is an eigenvector of $\bSigma$ with the eigenvalue $1/(8f^2)$, and by
(N4) an eigenvector of $\bSigma^{-1}$ with the eigenvalue $8f^2$.
Hence
\[
\balpha_\infty'\bSigma^{-1}\balpha_\infty = 8f^2\,\|\balpha_\infty\|^2 = 16 f^2 z^2 = 1/h,
\]
and $n\,C^2_{\sigma,3}(n) \to h$.

For calculating the variance of the imputed SD under $S_1$, $\balpha_c = \E Z_{(2Q+1)} = 0$
at every $n$, so that $\bm t_c = 0$ and $\bm u = \balpha_e$ in \eqref{eq:block}.
Equations \eqref{eq:blue-var} and \eqref{eq:extreme-orders} give
\[
C^2_{\sigma,1}(n) = \frac{1}{\balpha'\bB^{-1}\balpha}
 = \frac{1}{\balpha_e'\bm M^{-1}\balpha_e} \asymp (\log n)^{-2}.
\]
Therefore, $n\,C^2_{\sigma,1}(n) \to \infty$.

Under $S_2$ every reported value is a quartile, so $\bB$ and $\balpha$ are the blocks
$\bB_c$ and $\balpha_c$ of $S_3$.
Then \eqref{eq:blue-var}, \eqref{eq:central-limits} and \eqref{eq:Bc-inverse} give
$n\,C^2_{\mu,2}(n) \to v$ and $n\,C^2_{\sigma,2}(n) \to h$ directly.

Finally, the inflation factors defined in \eqref{eq:kmu} satisfy
\[
\kappa^2_{\mu,j}(n) = n\,C^2_{\mu,j}(n), \qquad
\kappa^2_{\sigma,j}(n) = \frac{2n\,C^2_{\sigma,j}(n)}{2n\{1 - \bS^2\}},
\]
whose denominator tends to $1$ by Lemma~\ref{lem:bS}.
Taking square roots proves the limits of the inflation factors in
\eqref{eq:blue-limits-s1} and \eqref{eq:blue-limits-s23}.
\end{proof}

\bigskip

\begin{proof}[Proof of Corollary~\ref{cor:more-quantiles}]\label{proof:more-quantiles}
The proof is a direct extension of the proof of Theorem~\ref{thm:blue-limits}, using
the same logic and steps.
In particular, due to the symmetry of the normal distribution and of the reported
quantiles, the BLUE has the weights \eqref{eq:blue-weights}, which give \eqref{eq:blue-var}.
Steps 1 to 3 of the proof of Theorem~\ref{thm:blue-limits} and
the limit \eqref{eq:blue-precision-limit} hold as written, with the given symmetric central
ranks in place of $Q + 1$, $2Q + 1$, $3Q + 1$, $\bm G$ in place of $\bSigma$, and
$\bm\zeta$ in place of $\balpha_\infty$.
With the same asymptotic arguments, we have
\[
\frac{\ind'\bB^{-1}\ind}{n} \longrightarrow \ind'\bm G^{-1}\ind, \qquad
\frac{\balpha'\bB^{-1}\balpha}{n} \longrightarrow \bm\zeta'\bm G^{-1}\bm\zeta,
\]
where the second limit is positive whenever $\bm\zeta \ne \bm 0$, i.e., when some
$p_j \ne 1/2$.
Without the minimum and the maximum, $\bB = \bB_c$ and these limits follow from
\eqref{eq:central-limits} and \eqref{eq:Bc-inverse} directly, as under $S_2$.
The same organization of the formulas as in Step 4 of the proof of
Theorem~\ref{thm:blue-limits} gives \eqref{eq:more-quantiles-limits}.
\end{proof}

\subsection{Proof of Proposition~\ref{prop:limits}}
\label{sec:supp-shortcut-proof}

This subsection proves Proposition~\ref{prop:limits}, stated in \ref{app:limits}, from the
lemmas in \ref{app:lemmas} and the limiting covariance matrix of the quartiles.

For ease of reading, we first outline the idea of the proof.
The SDFs of the Wan--Luo--Shi shortcut estimators take the form \eqref{eq:identity}, with
the weights of the shortcut version in Table~\ref{tab:T1}.
We show that the part of the quartiles converges and that the part of the two
extremes is negligible (similar to the proof of Theorem~\ref{thm:blue-limits}, but
without the need to invert $\bB$).
Each limit is then a quadratic form in the limiting covariance matrix $\bSigma$ of the
quartiles, at the limit of the weights on the quartiles, for example
$\tilde v = \bm w_\infty'\bSigma\bm w_\infty$ in \eqref{eq:v-shortcut} for $\tilde\mu$ under
$S_2$ and $S_3$.
The shortcut imputed SD $\tilde\sigma$ under $S_1$ uses the range alone and is treated separately.

The proof is organized in steps. Step 1 gives the limiting covariance matrix of
the quartiles. Step 2 gives a general condition under which the terms in the extremes are
negligible, so it can be applied to both cases, the imputed mean and the imputed SD.
Step 3 combines the two to prove the limits \eqref{eq:limits-mu} for $\tilde\mu$, and Step 4
does the same for the limits \eqref{eq:limits-sd} for $\tilde\sigma$. Step 5 carries them to the inflation
factors \eqref{eq:limits-kappa}.

\bigskip

\begin{proof}[Proof of Proposition~\ref{prop:limits}]
\emph{Step 1, the limiting covariance matrix of the quartiles.}
Write $\bZ_c = (Z_{(Q+1)}, Z_{(2Q+1)}, Z_{(3Q+1)})'$ and $\bB_c = \Cov(\bZ_c)$.
Lemma~\ref{lem:central} gives
\begin{equation}\label{eq:Bc-limit}
n\bB_c \longrightarrow \bSigma,
\end{equation}
where $\bSigma$ is written out in \eqref{eq:Sigma}.
In the following, we write $\Sigma_{jl}$ for the $(j, l)$ entry of $\bSigma$.

\medskip
\emph{Step 2, a condition for the extremes being negligible.}
Let $(w_a, w_{q_1}, w_{q_2}, w_{q_3}, w_b)$ be the weights of
the estimator on $(a, q_1, q_2, q_3, b)$, with weight zero on a value the scenario does not
report.
Splitting the estimator of the standardized sample into the terms in the extremes and the
terms in the quartiles, we can write $\tilde C^2(n) = \Var(E_n + T_n)$, where
$\tilde C^2(n)$ stands for $\tilde C^2_{\mu,j}(n)$ or $\tilde C^2_{\sigma,j}(n)$, and
\[
E_n = w_a Z_{(1)} + w_b Z_{(n)}, \qquad
T_n = w_{q_1} Z_{(Q+1)} + w_{q_2} Z_{(2Q+1)} + w_{q_3} Z_{(3Q+1)}.
\]

This step shows a condition under which the part of the extremes is negligible.
Specifically, denote $\omega_n = |w_a| + |w_b|$.
When the weights $w_{q_1}$, $w_{q_2}$, and $w_{q_3}$ are $O(1)$,
\begin{equation}\label{eq:drop}
n\Var(E_n + T_n) - n\Var(T_n) \longrightarrow 0
\quad\text{whenever}\quad \omega_n\sqrt{n\log n} \to 0 .
\end{equation}

To show this, note that the Cauchy--Schwarz inequality
$|\Cov(E_n, T_n)| \le \SD(E_n)\,\SD(T_n)$ gives
\begin{equation}\label{eq:drop-bound}
\begin{aligned}
\big|\,n\Var(E_n + T_n) - n\Var(T_n)\big|
&= \big| n\Var(E_n) + 2n\Cov(E_n, T_n) \big| \\
&\le \SD(\sqrt n\,E_n)^2 + 2\,\SD(\sqrt n\,E_n)\,\SD(\sqrt n\,T_n).
\end{aligned}
\end{equation}

For the terms in the quartiles, write $\bm w_q = (w_{q_1}, w_{q_2}, w_{q_3})'$.
Then $n\Var(T_n) = \bm w_q'(n\bB_c)\bm w_q$, which is bounded by \eqref{eq:Bc-limit}, so
$\SD(\sqrt n\,T_n) = O(1)$.

For the terms in the extremes, $|E_n| \le \omega_n\max_i|Z_i|$.
For a nonnegative random variable $Y$, $\E Y = \int_0^\infty \P(Y > s)\,ds$.
With $Y = (\max_i |Z_i|)^2$, the tail $\P(Y > s) = \P(\max_i|Z_i| > \sqrt s)$ is at most one
for $s \le 2\log n$ and at most $ne^{-s/2}$ for $s > 2\log n$ by Lemma~\ref{lem:range}(i),
so that
\[
\E\Big(\max_i |Z_i|\Big)^2
\le \int_0^{2\log n} ds + \int_{2\log n}^\infty n e^{-s/2}\,ds = 2\log n + 2.
\]
We have
\[
\SD(\sqrt n\,E_n)^2 = n\Var(E_n) \le n\,\E E_n^2
\le n\,\omega_n^2\,\E\Big(\max_i |Z_i|\Big)^2 = O(\omega_n^2\,n\log n).
\]
Hence $\SD(\sqrt n\,E_n) = O(\omega_n\sqrt{n\log n})$, and both terms on the right side of the
bound in \eqref{eq:drop-bound} tend to zero when $\omega_n\sqrt{n\log n} \to 0$.
This proves \eqref{eq:drop}.

\medskip
\emph{Step 3, the limits \eqref{eq:limits-mu} for $\tilde\mu$.} This step combines Steps 1 and 2:
\eqref{eq:drop} removes the terms in the extremes, and \eqref{eq:Bc-limit} evaluates the
limit of what remains.
In the notation in Table~\ref{tab:T1}, the shortcut imputed means have the weights
\[
\begin{array}{llll}
S_1: & \omega_n = w = \dfrac{4}{4 + n^{3/4}}, & \bm w_q = (0,\ 1 - w,\ 0)', \\[8pt]
S_2: & \omega_n = 0, & \bm w_q = (w/2,\ 1 - w,\ w/2)', & w = 0.7 + 0.39/n, \\[4pt]
S_3: & \omega_n = w_1 = \dfrac{2.2}{2.2 + n^{3/4}}, & \bm w_q = (w_2/2,\ 1 - w_1 - w_2,\ w_2/2)', &
 w_2 = 0.7 - 0.72\,n^{-0.55}.
\end{array}
\]
In each case $\omega_n \le 4n^{-3/4}$, so that
\[
\omega_n\sqrt{n\log n} \le 4n^{-1/4}\sqrt{\log n} \longrightarrow 0,
\]
and $w_{q_1}$, $w_{q_2}$, and $w_{q_3}$ are $O(1)$, because they converge:
the weights $\bm w_q$ tend to $(0, 1, 0)'$ under $S_1$ and to
$\bm w_\infty = (0.35, 0.30, 0.35)'$ under $S_2$ and $S_3$.
So \eqref{eq:drop} gives $n\,\tilde C^2_{\mu,j}(n) - n\Var(T_n) \to 0$.
Since $n\Var(T_n) = \bm w_q'(n\bB_c)\bm w_q$, \eqref{eq:Bc-limit} gives
\[
n\Var(T_n) \longrightarrow \Sigma_{22} = \frac{\pi}{2} \quad\text{under } S_1, \qquad
n\Var(T_n) \longrightarrow \bm w_\infty'\bSigma\bm w_\infty = \tilde v
\quad\text{under } S_2 \text{ and } S_3,
\]
which are the limits \eqref{eq:limits-mu}.

\medskip
\emph{Step 4, the limits \eqref{eq:limits-sd} for $\tilde\sigma$.} The shortcut imputed SDs use the Blom formulas $\xi_B(n)$ and $\eta_B(n)$ in Table~\ref{tab:T1}:
\[
\xi_B(n) = 2\Phi^{-1}\Big(1 - \frac{0.625}{n + 0.25}\Big), \qquad
\eta_B(n) = 2\Phi^{-1}\Big(\frac{0.75n - 0.125}{n + 0.25}\Big).
\]
By continuity, $\eta_B(n) \to 2\Phi^{-1}(3/4) = 2z$.
Regarding $\xi_B(n)$, because $0.5/n \le 0.625/(n + 0.25) \le 0.625/n$, we have
\[
\Phi^{-1}\Big(1 - \frac{0.625}{n}\Big) \le \frac{\xi_B(n)}{2}
\le \Phi^{-1}\Big(1 - \frac{0.5}{n}\Big),
\]
and Lemma~\ref{lem:range}(ii) applied to both ends gives $\xi_B^2(n) \sim 8\log n$.

Under $S_2$ the estimator is $(q_3 - q_1)/\eta_B(n)$, whose weights on the quartiles
satisfy
\[ 
(-1, 0, 1)'/\eta_B(n) \to \bm d \equiv (-1, 0, 1)'/(2z).
\]

Under $S_3$ the estimator is $w(b - a)/\xi_B(n) + (1 - w)(q_3 - q_1)/\eta_B(n)$, with
the weight $w = (1 + 0.07n^{0.6})^{-1}$ in Table~\ref{tab:T1}.
Its weights on the two extremes give $\omega_n = 2w/\xi_B(n)$, and thus
\[
\omega_n\sqrt{n\log n} = \frac{2w\sqrt{n\log n}}{\xi_B(n)} = O(n^{-0.1}).
\]
So \eqref{eq:drop} applies, since the weights on the quartiles converge,
$(1 - w)(-1, 0, 1)'/\eta_B(n) \to \bm d$.

Therefore, in both scenarios $S_2$ and $S_3$, \eqref{eq:Bc-limit} gives
\[
n\,\tilde C^2_{\sigma,j}(n) \longrightarrow \bm d'\bSigma\bm d
= \frac{\Sigma_{11} + \Sigma_{33} - 2\Sigma_{13}}{4z^2}
= \frac{4/(16f^2)}{4z^2} = \frac{1}{16f^2z^2} = h, \qquad j = 2, 3.
\]

Under $S_1$, direct calculation with Lemma~\ref{lem:range}(iii) gives
\[
\tilde C^2_{\sigma,1}(n) = \frac{\Var(Z_{(n)} - Z_{(1)})}{\xi_B^2(n)}
\asymp \frac{(\log n)^{-1}}{\log n} = (\log n)^{-2}
\text{ and thus }n\,\tilde C^2_{\sigma,1}(n) \to \infty.
\]

\medskip
\emph{Step 5, the inflation factors \eqref{eq:limits-kappa}.} By \eqref{eq:kmu},
\[
\tilde\kappa^2_{\mu,j}(n) = n\,\tilde C^2_{\mu,j}(n), \qquad
\tilde\kappa^2_{\sigma,j}(n) = \frac{2n\,\tilde C^2_{\sigma,j}(n)}{2n\{1 - \bS^2\}},
\]
whose denominator tends to $1$ by Lemma~\ref{lem:bS}. The limits \eqref{eq:limits-mu} and
\eqref{eq:limits-sd} then give \eqref{eq:limits-kappa}.
\end{proof}
\FloatBarrier
\end{document}